\documentclass[11pt,a4paper]{article}
\input{glyphtounicode}\pdfgentounicode=1
\usepackage{jheppub}
\usepackage[T1]{fontenc}
\usepackage{lmodern}
\usepackage{amsthm}
\usepackage[expansion=false]{microtype}
\usepackage{enumitem,booktabs,xcolor,array}
\newcolumntype{L}[1]{>{\raggedright\arraybackslash}p{#1}}
\usepackage{tikz}
\usepackage{orcidlink}
\usepackage{etoolbox}
\makeatletter\patchcmd{\l@section}{1.5em}{2.1em}{}{}\makeatother 
\usetikzlibrary{arrows.meta,positioning,calc}
\definecolor{ink}{HTML}{203C50}
\definecolor{pend}{HTML}{B03A2E}
\hypersetup{pdftitle={Anomaly cancellation and the existence of gauge-invariant Weyl measures on the lattice}}

\newtheorem{theorem}{Theorem}

\newtheorem{proposition}{Proposition}[section]
\newtheorem{lemma}[proposition]{Lemma}
\newtheorem{corollary}[proposition]{Corollary}
\theoremstyle{definition}
\newtheorem{definition}[proposition]{Definition}
\newtheorem{example}[proposition]{Example}
\theoremstyle{remark}
\newtheorem{remark}[proposition]{Remark}
\newtheorem{observation}[proposition]{Numerical observation}

\newcommand{\SU}{\mathrm{SU}}
\newcommand{\Sp}{\mathrm{Sp}}
\newcommand{\Spin}{\mathrm{Spin}}
\newcommand{\Tr}{\operatorname{Tr}}
\newcommand{\tr}{\operatorname{tr}}
\newcommand{\im}{\operatorname{im}}
\newcommand{\sgn}{\operatorname{sign}}
\newcommand{\LL}{\mathfrak L}
\newcommand{\TT}{\mathcal T}
\newcommand{\HH}{\mathbb H}
\newcommand{\CC}{\mathbb C}
\newcommand{\RR}{\mathbb R}
\newcommand{\ZZ}{\mathbb Z}
\newcommand{\Acal}{\mathcal A}
\newcommand{\sym}{\operatorname{Sym}}

\setlist{leftmargin=*,itemsep=2pt,topsep=3pt}
\numberwithin{equation}{section}

\title{Anomaly cancellation and the existence of\\
gauge-invariant Weyl measures on the lattice}
\author{Xing-Bo Yuan\,\orcidlink{0000-0002-5647-2563}}
\affiliation{Institute of Particle Physics and Key Laboratory of Quark and Lepton Physics (MOE), Central China Normal University, Wuhan, Hubei 430079, China}
\emailAdd{y@ccnu.edu.cn} 

\abstract{%
Overlap Weyl fermions define chiral gauge theories on the lattice once a smooth, local and gauge-invariant integration measure is found. L\"uscher constructed such a measure for anomaly-free abelian theories, under an additional odd-charge multiplicity assumption in sectors with magnetic flux. We show that, for every compact connected gauge group, on rectangular lattice four-tori at Wilson parameter and kernel mass one and for sufficiently smooth gauge fields, such a measure exists if and only if two anomalies cancel: the cubic anomaly on the whole Lie algebra, including its mixed terms, and Witten's $\SU(2)$ anomaly on the long-root $\SU(2)$ of every simple factor. The proof constructs the current explicitly, and its key steps do not depend on the representation: ordered colour traces control locality, and a reduction of five-dimensional histories to long-root subgroups controls integrability. Every spectrum that is anomaly-free in the continuum thus admits the lattice measure, but the converse fails: lattice tori do not detect the mixed gauge--gravitational anomaly and, when the torsion of the fundamental group is not cyclic, certain further global anomalies; for example, a trifundamental Weyl fermion admits a lattice measure on every lattice torus but is anomalous on other spacetimes. The result extends Craig's recent construction to every spectrum satisfying the two anomaly-cancellation conditions. In particular, it treats the Standard Model directly and establishes the existence of a local measure for a single $\mathbf{16}$ of $\Spin(10)$.
}

\makeatletter\gdef\@fpheader{\mbox{}}\makeatother 
\begin{document}
\maketitle

\section{Introduction}\label{sec:intro}

A lattice regularization of a chiral gauge theory must specify how the Weyl fermions are integrated. With overlap (Ginsparg--Wilson) fermions \cite{GW,Neuberger} the chiral projector depends on the gauge field, so the fermion measure requires a field-dependent choice of basis, and changing this choice changes the theory. L\"uscher showed that, on admissible gauge fields of a finite periodic lattice, a smooth, local and gauge-invariant measure exists if and only if there is a current $j$ with three properties: it is local, its divergence reproduces the lattice gauge anomaly, and it satisfies a global integrability condition on closed loops \cite{LuscherNA}.

Such a current was constructed in ref.~\cite{LuscherU1} for anomaly-free abelian theories, under an additional odd-charge multiplicity assumption in sectors with nonzero magnetic flux. The construction for nonabelian gauge theories has since been studied extensively. It was carried out to all orders of perturbation theory \cite{LuscherPT} and for real representations \cite{Suzuki}. For the electroweak theory the measure was constructed only in sectors without hypercharge flux \cite{KikukawaNakayama,KikukawaNakayamaSuzuki,KadohKikukawa}. For a single $\mathbf{16}$ of $\Spin(10)$ a gauge-invariant measure was proposed, with the locality of its gauge-field dependence left open \cite{Kikukawa}. Later work recast the integrability condition through lattice $\eta$-invariants and anomaly inflow \cite{AoyamaKikukawa,PedersenKikukawa}. On the other hand, it was recognized early on that anomalies obstruct the construction: a lattice version of Witten's $\SU(2)$ anomaly was found for a single doublet and for higher isospins \cite{BC,Witten82,Bar02}, and the topological obstructions of the continuum were shown to persist for overlap fermions at small spacing, so that cancellation of the cubic anomaly is necessary \cite{Adams00,Adams01}.

This leaves a basic question: \emph{at finite lattice spacing, what is the relation between the cancellation of the continuum anomalies and the existence of the overlap Weyl measure?} In particular, does the lattice impose conditions that the continuum theory does not? This paper answers these questions for all compact connected gauge groups on rectangular lattice four-tori.

The main result of this work is a precise criterion, valid for every compact connected gauge group and every Weyl spectrum, for overlap fermions at Wilson parameter and kernel mass one on periodic rectangular lattice four-tori. The overlap Weyl measure exists on all admissible fields, with one plaquette bound independent of the lattice size, if and only if two anomalies cancel: the cubic gauge anomaly, including all mixed and abelian terms, and Witten's $\SU(2)$ anomaly on the long-root $\SU(2)$ of every simple factor (Theorem~\ref{thm:main}). We call such spectra \emph{anomaly-free on flat tori}. We prove sufficiency by an explicit construction: a single current, obtained by comparing chiral projectors on successively refined auxiliary lattices, satisfies L\"uscher's three conditions whenever both anomalies cancel (Sections~\ref{sec:real}--\ref{abel:section}). The result covers all topological and magnetic flux sectors, including flux that does not lift to the simply connected cover; in particular, it applies to the Standard Model directly, without embedding it in a grand unified group. Each condition is shown to be necessary by an exact test at finite lattice spacing (Section~\ref{sec:necessity}): if the cubic anomaly does not cancel, no current satisfies the Ward identity on a field with magnetic flux; if Witten's anomaly does not cancel, a gauge transformation that fixes a lattice instanton reverses the sign of the fermion measure. Neither test assumes locality or a continuum limit.

Behind the proof are two mechanisms, one local and one global. Each is first established for simply connected gauge groups and then extended to all compact connected groups.
\begin{enumerate}[label=(\roman*)]
\item \emph{Local.} The current is constructed by comparing chiral projectors on successive refinements of an auxiliary lattice, directly in the target representation. Its locality and Ward identity rest on a simple algebraic fact: once the cubic anomaly cancels, a representation and its complex conjugate cannot be distinguished by short colour traces (Lemma~\ref{lem:ordered}). The contribution of each refinement is therefore small, and the first order at which the two characters differ gives an upper bound on the rate of convergence (Proposition~\ref{prop:round-upper}); for self-conjugate spectra the current vanishes. With abelian factors the remaining one-generator trace is removed by a reflection symmetry (Section~\ref{abel:local}). No identity specific to the representation is needed.
\item \emph{Global.} Whether the current integrates around a closed loop of lattice fields is decided on a five-dimensional ``history'' manifold $T^4\times S^1$, the lattice torus times the loop. For simply connected groups the gauge bundle on this history reduces to the long-root $\SU(2)$ subgroups, and the only possible obstruction is a sign given by Witten's $\SU(2)$ anomaly on each of them (Theorem~\ref{thm:real}). With abelian factors or a central quotient the history also carries magnetic flux, including flux that does not lift to the simply connected cover. A second reduction keeps this flux on a torus, whose contribution is computed by a spatial inversion and vanishes once the cubic anomaly cancels (Sections~\ref{abel:history}--\ref{abel:torus}). The global obstruction on the lattice is therefore exactly Witten's $\SU(2)$ anomaly, and nothing more.
\end{enumerate}

The criterion also answers whether the lattice imposes conditions that the continuum theory does not. As is well known, a spectrum is anomaly-free in the continuum if its anomaly vanishes on all closed five-manifolds with an ordinary spin structure \cite{DaiFreed,WittenYonekura,GEM}. We show that every such spectrum admits the lattice measure, so the lattice imposes no further condition (Section~\ref{sec:continuum}). The converse fails. A lattice torus detects exactly the anomalies seen by the five-dimensional histories $T^4\times S^1$ of loops of lattice fields, and two kinds of anomaly are invisible on these histories. The first is the mixed gauge--gravitational anomaly, whose density vanishes for a flat metric. The second consists of further global anomalies, which can occur when the fundamental group of the gauge group has non-cyclic torsion and which no torus history detects (Proposition~\ref{prop:flat-continuum}). When this torsion is cyclic, as for every global form of the Standard Model, only the first kind can be missed (Corollary~\ref{cor:p1e-cyclic}). For example, the abelian spectrum $8(+1)\oplus(-2)$ \cite{LuscherU1} admits a lattice measure on every torus but is anomalous on a K3 surface. As another example, a single Weyl fermion in the trifundamental representation of a central quotient of $\SU(2)^3$ admits a lattice measure on every torus but, as shown in ref.~\cite{LOT2021}, is anomalous on other spacetimes (Example~\ref{ex:p1e-trifundamental}). Lattices on flat spacetimes other than tori can detect this anomaly: on a hypercubic lattice of the flat manifold $G_2\times S^1$ the trifundamental admits no gauge-invariant overlap measure \cite{P1Fcompanion} (Section~\ref{sec:discussion}).

Recently, chiral fermions on the lattice have been studied in several works \cite{Craig,Hsu,Witten26}. Craig constructed a smooth, gauge-invariant, local measure for a class of nonabelian theories that includes one $\SU(5)$ generation; the Standard Model gauge groups are reached from it by restriction \cite{Craig}. Our construction retains his idea of comparing chiral projectors across refinements, but its key steps are independent of the representation: locality uses only the cancellation of the cubic anomaly, through ordered colour traces, and the global step reduces the five-dimensional history to long-root $\SU(2)$ subgroups (Section~\ref{sec:craig}). The current is therefore built directly in the target representation and also covers spectra that are not restrictions of a simply connected parent, such as $8(+1)\oplus(-2)$. In particular, the Standard Model is treated directly in each of its global forms, and the existence of a local measure for a single $\mathbf{16}$ of $\Spin(10)$, which was open \cite{Kikukawa,Craig}, follows (Corollary~\ref{cor:spin10}). Hsu and Witten instead couple the lattice gauge field to continuum Weyl fermions through a gauge-covariant interpolation, with the phase of the fermion determinant given by an $\eta$-invariant \cite{Hsu,Witten26}. Here, by contrast, the fermions, the current and the measure all live on the lattice; a smooth interpolation is used only as a tool in the proof.

The paper is organized as follows. Section~\ref{sec:setup} reviews L\"uscher's conditions and states the anomaly conditions in lattice-checkable form, and Section~\ref{sec:results} states the main theorems and outlines the proof. Sections~\ref{sec:real}--\ref{sec:transfer} prove sufficiency for simply connected gauge groups: Section~\ref{sec:real} treats self-conjugate spectra and contains the global mechanism, Section~\ref{sec:direct} constructs the refinement current in the target representation and proves its locality, and Section~\ref{sec:transfer} proves integrability. Section~\ref{abel:section} extends sufficiency to all compact connected groups, and Section~\ref{sec:necessity} proves necessity. Section~\ref{sec:craig} compares the construction with Craig's, Section~\ref{sec:examples} treats the examples, and Section~\ref{sec:continuum} compares the lattice criterion with the continuum criterion. Section~\ref{sec:discussion} summarizes the results and discusses open questions. Appendices~\ref{app:locality} and~\ref{abel:inversion} contain the proof of locality and the inversion trace on a magnetic torus. Appendices~\ref{app:parent}--\ref{supp:mass} contain further proofs and data: the parent-current construction, finite-level numerical checks, the bordism calculations, the convergence rate of the current, the symmetric current, the reduction for non-liftable flux and the kernel masses. The formal verification is described in the code and data availability statement.

\section{Setup and anomaly conditions}\label{sec:setup}

\subsection{Lattice, admissible fields and overlap projectors}\label{sec:measure}

Let $G$ be a compact Lie group and $\rho:G\to U(b)$ a faithful unitary representation, used only to measure the size of plaquettes. The lattice is a periodic hypercubic four-torus $\Lambda$ with integer periods $L_\mu\ge1$ and spacing $a=1$ unless displayed. A periodic or antiperiodic fermion boundary sign is chosen independently in each direction and is common to all species. For $\epsilon>0$ the admissible gauge fields are
\begin{equation}
 \Acal_\epsilon=\{U:\ \|1-\rho(U_p)\|_{\rm op}<\epsilon\ \text{for every plaquette }p\}.
 \label{eq:admissible}
\end{equation}
$\Acal_\epsilon$ is open and in general has several connected components, labelled for small $\epsilon$ by topological sectors \cite{LuscherTop}. For groups with abelian factors or a central quotient these include magnetic flux sectors (Section~\ref{sec:anomaly}); several components can have the same flux.

The Weyl spectrum is a finite-dimensional unitary representation $R$ of $G$, with every right-handed field written as a left-handed conjugate. The forward shift $T_\mu$ acts by parallel transport from $x+\hat\mu$ to $x$ in $R$ and includes the boundary sign on wrapping. For Hermitian Euclidean $\gamma_\mu$ put
\begin{align}
 W(T)&=\sum_{\mu=1}^4\Big[1-\tfrac12(T_\mu+T_\mu^*)+
                    \tfrac12\gamma_\mu(T_\mu-T_\mu^*)\Big],\nonumber\\
 H_R&=\gamma_5(W(T)-M),\qquad D_R=1+\gamma_5\sgn H_R,\nonumber\\
 P_R&=\tfrac12(1+\sgn H_R),\qquad P_+=\tfrac12(1+\gamma_5).
 \label{eq:projectors}
\end{align}
The Wilson parameter is one, and the main theorems use the kernel mass $M=1$. Thus $P_R$ selects the overlap left-handed fermion and $P_+$ the fixed reference chirality of the antifermion. The relative determinant line is $\mathcal D_R=\det\im P_R\otimes(\det\im P_+)^*$, and a choice of unit vector in it specifies the Weyl measure. By Hern\'andez, Jansen and L\"uscher \cite[(2.15)--(2.16), App.~C]{HJL}, $H_R^2\ge1-30e$ when every represented plaquette satisfies $\|1-R(U_p)\|\le e$. For a fixed finite set of representations one faithful cutoff enforces their individual bounds, by continuity and compactness. All constructions on $\mathcal D_R$ apply also where $D_R$ has a kernel.

\subsection{L\"uscher's conditions}\label{sec:luscher}

Fix orthonormal anti-Hermitian generators $T^b$ of $\mathfrak g$. For a link variation $\delta U=\eta U$ a measure current defines the one-form $\LL_\eta=\sum_{x,\mu,b}\eta_\mu^b(x)j_\mu^b(x)$. A link together with a generator is denoted by $\mathsf I$ or $\mathsf J$, and $\partial_{\mathsf J}$ differentiates along left multiplication of that link.

\begin{definition}[Admissible measure current]\label{def:current}
A smooth, gauge-covariant current $j$ on $\Acal_\epsilon$ is an \emph{admissible measure current} if it satisfies the following three conditions.
\begin{enumerate}[label=(\roman*)]
\item \emph{Locality.} There is a decomposition $j_{\mathsf I}=\sum_{r\ge0}j_{\mathsf I,r}$ in which each term has a smooth extension to independent group-valued links within graph distance $r$ of the output link, and constants $\lambda>0$, $C_\ell$ independent of the lattice periods, such that
\begin{equation}
 \|j\|_{\lambda,\ell}:=
 \sup_{\mathsf I}\sum_{r\ge0}e^{\lambda r}\!
  \sum_{\mathsf J_1,\ldots,\mathsf J_\ell}\ \sup_{\text{independent inputs}}
 |\partial_{\mathsf J_1}\cdots\partial_{\mathsf J_\ell} j_{\mathsf I,r}|\ \le C_\ell,\qquad \ell\ge0 .
 \label{eq:local}
\end{equation}
\item \emph{Ward identity.} At every site,
\begin{equation}
 \sum_\mu(\nabla_\mu^*j_\mu)^b(x)=
 \frac i2\,\tr_{s,c}\big[\gamma_5\,dR(T^b)D_R(x,x)\big].
 \label{eq:ward}
\end{equation}
The backward difference subtracts the preceding current after parallel transport to $x$, and the trace is over spin and colour at $x$.
\item \emph{Integrability.} For every closed piecewise smooth path $\gamma$ in $\Acal_\epsilon$, let $Q$ solve $\dot Q=[\dot P_R,P_R]Q$, $Q(0)=1$ (the Kato, or adiabatic, transport); it is unitary and maps $\im P_R(0)$ onto $\im P_R(t)$. With the \emph{twist}
\begin{equation}
 \TT_R(\gamma)=\det(1-P_R(0)+P_R(0)Q(1)),\qquad\text{require}\qquad
 \exp\!\left(i\oint_\gamma\LL\right)=\TT_R(\gamma).
 \label{eq:loop}
\end{equation}
\end{enumerate}
\end{definition}

We call $\exp(i\oint_\gamma\LL)$ the \emph{Wilson phase} of the current along $\gamma$; condition (iii) equates it with the twist. For a two-parameter family set $\Omega_{ab}(P)=i\Tr P[\partial_aP,\partial_bP]$, with traces over sites, spin and colour. In a unitary frame $E$ of the range, $a_E=\tr E^*dE$ has $da_E=\Tr(P\,dP\wedge dP)=-i\Omega$. The determinant parallel return is $\exp(-\oint a_E)$ in a periodic frame, which exists on a parameter cylinder because a unitary mismatch around a circle can be joined to the identity. Hence the ratio of the returns on the upper and lower circles of a cylinder is $\exp(i\int\Omega)$ for orientation $du\wedge dt$, and \eqref{eq:loop} implies $d\LL=\Omega$.

\begin{proposition}[L\"uscher's reconstruction {\cite[\S6, (6.6)--(6.7), App.~A]{LuscherNA}}]\label{prop:reconstruction}
An admissible measure current determines a smooth, gauge-invariant Weyl measure on each component of $\Acal_\epsilon$, unique up to one constant phase per component.
\end{proposition}
\begin{proof}[Sketch]
Multiplying determinant parallel transport from a base field by $\exp(-i\int\LL)$ gives a path-independent unit section by \eqref{eq:loop}; local smoothness follows by transport along coordinate radii. The infinitesimal site gauge variation of this section is the difference of the two sides of \eqref{eq:ward}, because the lift of a site generator acts on the relative line through the difference of the two projector traces. Integrating along the connected product of site gauge groups gives equivariance, also at fields with stabilizers. Changing the initial unit multiplies the section by a constant on that component.
\end{proof}

\subsection{Anomaly conditions}\label{sec:anomaly}

Write the compact connected gauge group as $G=(G_{\rm sc}\times U(1)^k)/\Gamma$, with $G_{\rm sc}=\prod_{i=1}^sG_i$ compact, simply connected and semisimple, $G_i$ its simple factors, and $\Gamma$ finite and central. The spectrum $R$ is a finite-dimensional unitary representation of $G$ itself. For each $i$ let $I_i\simeq\SU(2)$ be the subgroup of $G_i$ generated by a long root, and compose its inclusion with the projection to $G$; denote the composite by $\iota_i$. Count the weights $m$ of $R\circ\iota_i$ with multiplicity, normalized so that the defining doublet has weights $\pm1$, and set
\begin{equation}
 T_i(R)=\tfrac12\sum_m m^2 .
 \label{eq:rootindex}
\end{equation}
This is the Dynkin index of $R$ on the long-root $\SU(2)$; an isospin-$j$ irreducible contributes $\binom{2j+2}{3}$. Conjugate long roots give the same index. For $\SU(N)$ all roots are long, and a long-root $\SU(2)$ is the subgroup acting on two colours. By the index theorem, $T_i(R)$ is, up to an overall orientation sign, the index of the Weyl operator of $R$, that is, the number of left-handed minus right-handed zero modes, in a one-instanton background embedded in $I_i$. If $\iota_i$ has the central kernel $\{\pm1\}$, all isospins are integral and $T_i(R)$ is even.

\begin{definition}[Anomaly freedom on flat tori]\label{def:anomalyfree}
$R$ is \emph{anomaly-free on flat tori} if
\begin{enumerate}[label=(\alph*)]
\item (cubic) $\tr_R(dR(X)^3)=0$ for all $X\in\mathfrak g$; and
\item (long roots) $T_i(R)$ is even for every simple factor $G_i$ of $G_{\rm sc}$.
\end{enumerate}
\end{definition}

By polarization, (a) includes the pure and mixed cubic coefficients on the entire Lie algebra, in particular the terms with one abelian and two simple generators and those with three possibly distinct abelian generators. For simply connected $G$, (a) is the vanishing of $d^{abc}_R$. The name refers to the lattice torus, whose metric is flat and whose integral cohomology has no torsion; the gauge connection can have curvature and magnetic flux. These two properties hide different anomalies. The mixed gauge--gravitational anomaly vanishes for a flat metric. For non-cyclic torsion in $\pi_1(G)$, further global anomalies may be invisible on every torus history (Section~\ref{sec:continuum}).

\begin{proposition}[Anomaly classification]\label{prop:classification}
Let $G$ be compact, connected and simply connected and let $R$ have vanishing cubic anomaly. Then $\exp(-i\pi\eta_R)=1$ on every closed spin five-manifold with $G$-bundle if and only if $T_i(R)$ is even for every $i$. Thus Definition~\ref{def:anomalyfree} agrees with the general criterion of \cite[\S\S2.2--2.3]{Witten26}, \cite{GEM} for ordinary spin backgrounds.
\end{proposition}
\begin{proof}
Once the local anomaly polynomial vanishes (for semisimple $G$ there is no mixed gravitational term), $\exp(-i\pi\eta_R)$ is a multiplicative character of $\Omega^{\rm Spin}_5(BG)$ \cite[(2.17)--(2.20)]{GEM}.\footnote{Here $\eta_R=\sum_{\lambda\ne0}\operatorname{sign}\lambda+\dim\ker$. Garc\'ia-Etxebarria and Montero write the anomaly as $\exp(2\pi i\eta)$ with their $\eta$ equal to $\eta_R/2$ \cite[(2.13)--(2.14)]{GEM}; the sign of the exponent is a matter of orientation convention.} Let $I=\prod_iI_i$. Since $G_i/I_i$ is 4-connected (Lemma~\ref{lem:connect}; see also \cite[\S2.1]{KM}), a section of the associated $G/I$-bundle over any closed five-manifold can be built cell by cell, so $\Omega^{\rm Spin}_5(BI)\to\Omega^{\rm Spin}_5(BG)$ is onto. In $BI=\prod_i\mathbb{HP}^\infty$ the cells through dimension seven form $\bigvee_iS^4$, and higher cells do not change the degree-five group because $\Omega^{\rm Spin}_{k}(\mathrm{pt})=0$ for $k<0$. Suspension then gives one copy of $\Omega^{\rm Spin}_1(\mathrm{pt})=\ZZ_2$ for each $i$, generated by the charge-one bundle on the $i$th $S^4$ times the circle with periodic spin structure. On this generator four-dimensional chirality pairs the nonzero modes of the five-dimensional Dirac operator, so its spectral asymmetry vanishes and $\eta$ reduces to the dimension of the kernel. That dimension equals the four-dimensional index modulo two, which is $T_i(R)$ by the index theorem. Hence the character takes the value $(-1)^{T_i(R)}$ on the $i$th generator.
\end{proof}

For $\SU(N)$ with $N\ge3$, condition (b) follows from (a), since $T(R)\equiv A(R)\pmod2$ for the cubic index $A$ (Lemma~\ref{lem:TA}). For $\Sp(n)$, including $\SU(2)$, condition (b) is Witten's condition \cite{Witten82}.

\section{Main results}\label{sec:results}

This section states the main results and outlines their proof. Theorem~\ref{thm:main} shows that on lattice tori the overlap Weyl measure exists exactly when two anomalies cancel, the cubic anomaly and Witten's $\SU(2)$ anomaly on the long-root subgroups, so that at finite lattice spacing the measure sees precisely these anomalies and introduces no obstruction of its own. Theorem~\ref{thm:real} makes the global part explicit: for self-conjugate spectra the only possible obstruction is a sign for each long-root $\SU(2)$, raised to the power of its Dynkin index.

To state them, choose a faithful unitary representation $\rho$ of $G$ and use $\Acal_\epsilon$ of \eqref{eq:admissible}. For sufficiently small $\epsilon$ an admissible field determines a principal $G$-bundle on $T^4$ by the exact-edge reconstruction of Section~\ref{sec:edges}. Its primary magnetic flux is the obstruction $m(U)\in H^2(T^4;\pi_1G)$ to lifting this bundle to the universal cover. Its image in $H^2(T^4;\Gamma)$ is the obstruction to lifting to $G_{\rm sc}\times U(1)^k$. A flux sector means the fields of a fixed admitted flux; there may be several connected components at that flux.

\begin{theorem}[Anomaly cancellation and the overlap Weyl measure]\label{thm:main}
Let $G=(G_{\rm sc}\times U(1)^k)/\Gamma$ be compact and connected, $\rho$ a faithful unitary representation of $G$ and $R$ a finite Weyl spectrum of $G$. Take Wilson parameter and kernel mass one in \eqref{eq:projectors} on periodic rectangular four-tori with arbitrary integer periods $L_\mu\ge1$ and any choice of periodic or antiperiodic fermion boundary sign in each direction, common to the spectrum. The following are equivalent.
\begin{enumerate}[label=(\alph*)]
\item $R$ is anomaly-free on flat tori (Definition~\ref{def:anomalyfree}): $\tr_R(dR(X)^3)=0$ for every $X\in\mathfrak g$, and $T_i(R)$ is even on every long root of $G_{\rm sc}$.
\item There is $\epsilon>0$ such that, for all periods and boundary signs, every component of $\Acal_\epsilon$ carries an admissible measure current (Definition~\ref{def:current}), satisfying \eqref{eq:local} with $\lambda$ and the $C_\ell$ independent of the periods, the boundary signs and the components.
\item There is $\epsilon>0$ such that, for all periods and boundary signs, every component of $\Acal_\epsilon$ carries a smooth gauge-invariant Weyl measure.
\end{enumerate}
In case (a) the current in (b) is given explicitly by \eqref{eq:direct}. One cutoff $\epsilon=\epsilon_{G,R,\rho}>0$ and one locality exponent $\lambda>0$ work for all periods, boundary signs, components, flux sectors and derivative orders; the prefactors $C_\ell$ may depend on $\ell$. For this current the reconstructed measure is unique up to one constant phase per component and is defined also in sectors with fermion zero modes.
\end{theorem}

For (a)$\Rightarrow$(b), Sections~\ref{sec:real}--\ref{sec:transfer} give the construction for simply connected $G$, and Section~\ref{abel:section} proves that the same current satisfies the three conditions for every $G$ as above, including on histories whose bundles do not lift to $G_{\rm sc}\times U(1)^k$. The implication (b)$\Rightarrow$(c) is L\"uscher's reconstruction (Proposition~\ref{prop:reconstruction}). The implication (c)$\Rightarrow$(a) is proved in Section~\ref{sec:necessity}: on sufficiently large lattices, for every proposed cutoff, stabilizers act nontrivially on a relative determinant line. The cubic test uses a cocharacter of $G$ itself, and an odd index singles out an embedded root $\SU(2)$. The converse uses Adams's index theorem on sufficiently fine dyadic transcripts of smooth bundles, that is, lattice fields whose links are the exact parallel transports of a smooth connection along the mesh edges \cite[(16)--(18)]{AdamsIndex}. It needs neither locality nor a continuum limit of the current (Section~\ref{sec:necessity}).

\begin{corollary}[Kernel mass]\label{cor:mass}\label{rem:mass}
Let $K\Subset(0,2)$ be a nonempty compact set of kernel masses, at Wilson parameter one. For each $M\in K$ the conditions (a)--(c) of Theorem~\ref{thm:main} are equivalent with the projectors \eqref{eq:projectors} at mass $M$. If (a) holds, one plaquette cutoff, one locality exponent and one set of prefactors $C_\ell$ serve for all $M\in K$, all periods, boundary signs and components; condition (b) is realised by the current at mass one plus the mass strip $\int_1^Mi\Tr P_m[\partial_mP_m,\delta P_m]\,dm$, and, on a smaller cutoff, also by the current \eqref{eq:direct} built at mass $M$. If (a) fails, there is an obstruction at every $M\in K$ for every cutoff.
\end{corollary}
\begin{proof}[Proof in Appendix~\ref{supp:mass}; we sketch the idea]
Put $g=1-\max_{m\in K}|1-m|$. The mass shift is $(1-m)\gamma_5$, so a represented plaquette defect below $g/100$ gives a uniform gap along the segment from $1$ to $M$. An admissible current at mass $M$ is obtained by adding $\int_1^Mi\Tr P_m[\partial_mP_m,\delta P_m]\,dm$ to the current at mass one. Its gauge contraction gives the change of the anomaly, and its exponentiated period gives the ratio of twists. The same strip transports the necessity obstruction. The gap cannot be uniform up to the endpoints, where the free kernel has zero modes.
\end{proof}

For self-conjugate spectra the measure needs no current at all, and the global obstruction can be identified exactly.

\begin{theorem}[Self-conjugate spectra]\label{thm:real}
Under the hypotheses of Theorem~\ref{thm:main}, let $R\simeq\bar R$. On every closed loop $\gamma$ in $\Acal_\epsilon$, for sufficiently small $\epsilon$,
\[
 \TT_R(\gamma)=\prod_i\big((-1)^{w_1(\gamma;\,i)}\big)^{T_i(R)},
\]
where each $w_1(\gamma;i)\in\ZZ/2$ is the first Stiefel--Whitney number of a real index bundle attached to the long-root doublet of the $i$th factor on the history of $\gamma$ (Section~\ref{sec:root}). If $G$ is not simply connected, the doublet bundles are taken from a chosen reduction of the history as in Lemma~\ref{abel:wedge}; the individual $w_1(\gamma;i)$ may depend on that choice, while their product weighted by the $T_i(R)$ does not (Section~\ref{abel:real}). In particular, if every $T_i(R)$ is even, the current $j=0$ is an admissible measure current on every component of $\Acal_\epsilon$. The proof uses only the gap estimate of \cite{HJL} and finite real homotopies; it does not use Craig's estimates or a comparison with a continuum index.
\end{theorem}

Section~\ref{sec:examples} applies the theorem to a single $\mathbf{16}$ of $\Spin(10)$, the $\mathbf{27}$ of $E_6$, the Standard Model and circle spectra, and Section~\ref{sec:craig} shows that for $\SU(N)$, $N\ge3$, the cubic condition implies the long-root condition.

\begin{remark}[Scope]\label{rem:scope}
Every compact connected Lie group has the form $(G_{\rm sc}\times U(1)^k)/\Gamma$, so Theorem~\ref{thm:main} covers all of them, with the plaquette bound in a faithful representation of $G$ itself and with all flux sectors. Disconnected groups, such as $O(n)$, are not treated. The remaining limitations concern the lattice formulation. The Wilson parameter is one, and the kernel mass is one or ranges over a compact subset of $(0,2)$ (Corollary~\ref{cor:mass}), not up to the free critical values $0$ and $2$; other Wilson parameters are not considered. The fermions carry ordinary spin structures, namely a periodic or antiperiodic boundary sign in each direction, common to the spectrum. Structures in which boundary signs are tied to central gauge twists, such as the $\mathrm{Spin}\times_{\ZZ_2}\SU(2)$ structures of \cite{WWW}, add nothing on the torus, under three conditions: (i) $-1\in\SU(2)$ acts as $(-1)^F$ on the whole spectrum; (ii) the histories are $T^4\times S^1$ or mapping tori of orientation-preserving isometries of the torus; (iii) the statement is, at finite spacing, an identity of lattice operators and, in the continuum, the vanishing of the invariant $\int_Yw_2w_3(TY)$ of \cite{WWW}. Indeed, such a structure over a four-manifold $X$ with $SO(3)$ bundle $E$ exists if and only if $w_2(TX)=w_2(E)$. Since $T^4$ is parallelizable, $w_2(E)=0$, and once an ordinary spin structure is fixed every such structure is that spin structure together with an $\SU(2)$ lift of $E$; a simultaneous central sign change of the spin and gauge lifts multiplies every half-integer-isospin fermion transporter by $(-1)(-1)^{2j}=1$, so the Wilson operator, $D_R$ and the Weyl projector are unchanged. On a mapping torus $Y$ of an orientation-preserving isometry of $T^4$ the vertical tangent bundle is pulled back from the bundle over the circle obtained by gluing $\RR^4$ with the linear part of the isometry, which is trivial because $GL^+(4,\RR)$ is connected; hence $w_2(TY)=0$ and $\int_Yw_2w_3(TY)=0$, as on $T^4\times S^1$. On lattice tori these structures are therefore the ordinary backgrounds already covered by Theorem~\ref{thm:main}, and the anomaly of \cite{WWW} is not visible on toroidal histories. The spacetime is a rectangular lattice torus. On other spin spacetimes the continuum criterion adds the linear trace and, when the torsion of $\pi_1(G)$ is not cyclic, possibly further global conditions (Proposition~\ref{prop:flat-continuum}, Example~\ref{ex:p1e-trifundamental}).
\end{remark}

\subsection{Strategy of the proof}\label{sec:strategy}

\begin{figure}[t]\centering
\begin{tikzpicture}[scale=0.92,every node/.style={font=\small},>=Stealth]
 \foreach \i/\n/\lab in {0/1/{$h=1$ (physical)},1/3/{$h=1/3$},2/9/{$h=1/9$}}{
   \pgfmathsetmacro{\y}{-1.25*\i}
   \pgfmathsetmacro{\step}{3/\n}
   \draw[gray!60] (0,\y) -- (3,\y);
   \foreach \k in {0,...,\n}{\fill (\k*\step,\y) circle (1.2pt);}
   \node[anchor=west] at (3.2,\y) {\lab};
 }
 \foreach \i in {0,1}{
   \pgfmathsetmacro{\y}{-1.25*\i}
   \draw[->,ink] (1.5,\y-0.12) -- (1.5,\y-1.13) node[midway,left] {$B_{\i}$};
 }
 \node at (1.5,-3.1) {$\vdots$};
 \node[align=center] at (1.5,-3.75) {$\LL=\sum_n B_n$\\ local current};
 \begin{scope}[xshift=8.4cm,yshift=-1.4cm]
   \draw[thick] (-1.6,1.3) -- (-1.6,-1.3);
   \draw[thick] (1.6,1.3) -- (1.6,-1.3);
   \draw[thick] (0,1.3) ellipse (1.6 and 0.35);
   \draw[thick] (-1.6,-1.3) arc (180:360:1.6 and 0.35);
   \draw[thick,dashed] (1.6,-1.3) arc (0:180:1.6 and 0.35);
   \node at (0,1.3) {$T^4$};
   \node[align=center] at (0,0) {history\\ $X=T^4\times S^1$};
   \node[anchor=west,align=left] at (1.8,0.6) {$G$-bundle with\\ exact link transports};
   \node[anchor=west,align=left] at (1.8,-0.7) {root and torus branches:\\ twist $=\prod_i(\pm1)^{T_i}$};
 \end{scope}
\end{tikzpicture}
\caption{Structure of the construction. Left: projectors on successive auxiliary refinements are compared one direction at a time; the comparison one-forms $B_n$ sum to the local current at the physical spacing (Section~\ref{sec:direct}). Right: integrability on a closed loop of lattice fields is decided on its five-dimensional history, where the bundle reduces to long-root $\SU(2)$ subgroups and, for general $G$, a torus carrying the magnetic flux (Sections~\ref{sec:real}, \ref{sec:transfer}, \ref{abel:section}).}
\label{fig:strategy}
\end{figure}
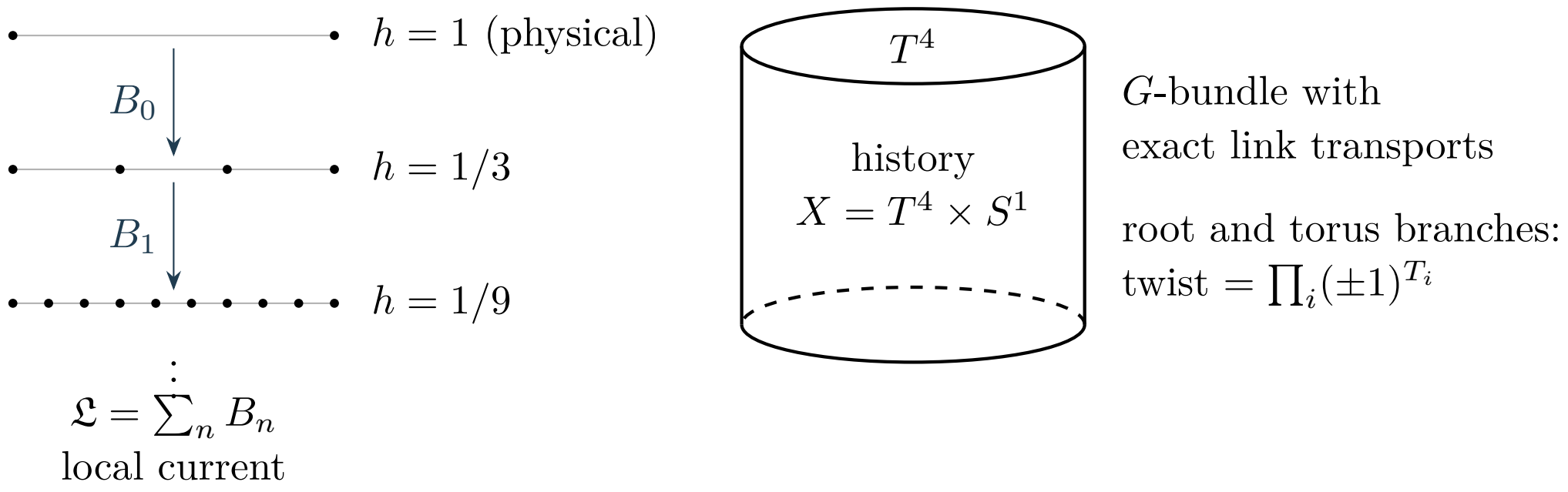

The proof of (a)$\Rightarrow$(b) has two layers, illustrated in Figure~\ref{fig:strategy}. Steps~1--3 prove sufficiency for simply connected $G$; Step~4 extends it to every compact connected $G$.

\emph{Step 1: global obstruction for self-conjugate spectra (Section~\ref{sec:real}).} For $R\simeq\bar R$ an antiunitary symmetry makes the anomaly and the curvature of the determinant bundle vanish identically. The twist is then a sign, equal to the first Stiefel--Whitney class of a real lattice index bundle. To compute this sign we build, from the lattice loop, a smooth $G$-bundle over the history $X=T^4\times S^1$ whose connection reproduces every link exactly. We then compare the lattice projector with projectors on finer auxiliary meshes by a real gapped homotopy. Finally we reduce the history bundle to the product of long-root $\SU(2)$ subgroups and split the quaternionic part into copies of the root doublet. The sign becomes $\prod_i(\pm1)^{T_i(R)}$.

\emph{Step 2: local current for general spectra (Section~\ref{sec:direct}).} On the same reconstructed connection we compare overlap projectors on successive refinements of the auxiliary mesh, splitting one coordinate direction at a time into thirds. The real one-forms of these comparisons sum to a current at the original spacing. Their convergence follows from the ordered-trace lemma: all colour traces of words of length at most four agree in $R$ and $\bar R$ once the cubic anomaly cancels.

\emph{Step 3: integrability for general spectra (Section~\ref{sec:transfer}).} The holonomy of the current around a loop telescopes to the twist on the finest auxiliary mesh. On the history we deform the connection to one with values in $\prod_i I_i$, where $R$ becomes self-conjugate and Step~1 gives twist one. The two corrections from the deformation are a curvature integral and a temporal site moment, of orders $h^2$ and $h^4$ by the same trace cancellations. Hence the twist on the finest mesh tends to one, and \eqref{eq:loop} holds exactly.

\emph{Step 4: general compact connected groups (Section~\ref{abel:section}).} The same current is used. With abelian factors the linear colour trace can be nonzero; its contribution to the refinement current is removed by a reflection at the single differentiated link. On a central quotient the history bundle can carry magnetic flux that does not lift to $G_{\rm sc}\times U(1)^k$. A reduction to the long-root subgroups and a torus keeps this flux and separates the root sign from a torus return. The torus return is evaluated by spatial inversion at sixteen centres and is trivial by the full cubic condition.

\section{Self-conjugate spectra and the global obstruction}\label{sec:real}

This section proves Theorem~\ref{thm:real} for simply connected $G$; Section~\ref{abel:real} treats general $G$. It contains the global mechanism of the paper: the twist of a self-conjugate spectrum is a sign, and the sign is computed by reducing a five-dimensional history bundle to long-root $\SU(2)$ subgroups.

\subsection{The two antiunitary types}
Split $R=R_{\rm r}\oplus V$. Put all irreducibles of real type and all conjugate pairs of complex type in $R_{\rm r}$, with the exchanging conjugation on each pair. The remaining pseudoreal summands form a quaternionic colour module $V$ of rank $r_{\HH}=\dim_{\CC}V/2$. The Euclidean spin representation admits a conjugation $j_s$ of square $-1$ commuting with all $\gamma_\mu$ and $\gamma_5$. For example take $\gamma_k=\sigma_1\otimes\sigma_k$ for $k\le3$, $\gamma_4=\sigma_2\otimes1$, and $j_s=\gamma_2\gamma_4\,\mathrm{conj}$. Compose the spin and colour intertwining matrices with one complex conjugation on spin-colour. The resulting $J$ commutes with shifts, gauge transformations and both projectors, also across a real boundary sign.

For any skew site generator $X$, $\Tr((P_R-P_+)dR(X))$ is imaginary by adjunction and real by antiunitary invariance, so it vanishes. In \eqref{eq:ward} the $\gamma_5$ term has zero spin trace and the remaining site trace is proportional to that same trace. The trace of $P_R[\partial_aP_R,\partial_bP_R]$ vanishes by the same argument. Thus $j=0$ solves both local equations. On $R_{\rm r}$ one has $J^2=-1$. In an orthonormal frame of pairs $(e,Je)$ the trace of the connection is zero, and unitary quaternionic changes of frame have complex determinant one (conjugate eigenvalue pairs and even real eigenspaces). This gives Suzuki's global unit in any gapped sector.

On $V$, $J^2=+1$. A Kato return on the real fixed subspace is orthogonal, and its determinant can be negative. On a loop define the virtual real bundle
\begin{equation}
 k_a(V)=[(\im P_+)^J]-[(\im P_V)^J]\ \in KO^0(S^1).
 \qquad
 \TT_V(\gamma)=(-1)^{\langle w_1(k_a(V)),[S^1]\rangle}.
 \label{eq:orientation}
\end{equation}
Indeed its sign compares an initial real frame to the returned one. The reference is oriented even when site frames are glued by a gauge transformation because the site group is connected. This proves the formula with the displayed reference subtraction. When $r_{\HH}=0$ the proof is complete. For $r_{\HH}>0$ we transport this particular real lattice class, at its given spacing, to a mesh on which a bundle comparison can be made.

\subsection{A bundle with the prescribed edge transports}\label{sec:edges}

Fix a smooth closed loop and let $X=T^4\times S^1$, with $S^1$ parametrizing the loop. Work first with periods at least three. Apply the following construction separately to $\rho$ and $V$. Write $e$ for the larger represented plaquette defect. On a unit cube use real weights $\phi_i$ at its corners with $\sum_i\phi_i^2=1$, $\sum_i|\partial_\mu\phi_i|^2\le\pi^2$. For example in one coordinate use $\cos(\pi\beta/2),\sin(\pi\beta/2)$ with $\beta$ increasing smoothly from zero to one, constant near the ends and $|\beta'|\le2$ (smooth a height-two unit-integral box supported inside $(0,1)$). Take products in four dimensions. Let $u_{ij}$ be the unitary polar part of the average of all coordinate-shortest transports from $j$ to $i$. Adjacent swaps cost at most $e$ each. Thus each average differs from each path by at most $6e$, and its polar part by at most a further $6e$. Sorting a concatenation of two paths costs at most $24e$ (at most two steps per coordinate, stable ordering within a coordinate), after which reversals cancel. Consequently
\[
 u_{ji}=u_{ij}^*,\qquad \|u_{ij}u_{jk}-u_{ik}\|\le 60e=:\delta .
\]
All operations preserve a given quaternionic intertwiner.

On the sum of site fibres form $K_{ij}=\phi_i\phi_j u_{ij}$, taking inactive entries zero, and $p=\mathbf1_{(1/2,\infty)}(K)$. For a corner $o$ the isometry $v_i=\phi_i u_{io}$ gives $p_0=vv^*$ with $\|K-p_0\|\le\delta$ by Cauchy--Schwarz. For $e\le1/240$, $p$ is smooth of the required rank. The connection $p\,d_x$ has the \emph{exact} prescribed edge transports. On an edge only two weights $c,s$ remain and $v=(c,sU^*)^t$. Here $K=vv^*$ and $v^*\dot v=c\dot c+s\dot s=0$, so transport back from the forward endpoint is $U$.

Here are quantitative bounds for the comparison. In a cube $\|\partial_\mu(K-p_0)\|\le2\pi\delta$, $\|\partial_\mu p_0\|\le2\pi$ and $v^*d_xv=0$. On $|z-1|=1/2$ the resolvents of $K,p_0$ have norms at most $4,2$, with difference at most $8\delta$. The contour formulas for $p$ and $\partial p$ give $\|p-p_0\|\le4\delta$, $\|\partial(p-p_0)\|\le64\pi\delta$, and $\|\partial p\|\le18\pi$. Subtract the flat expression at $p_0$ from $p[\partial_\mu p,\partial_\nu p]p$. Bounding its two outside-factor differences and the two differentiated factors gives, on restoring physical units,
\begin{equation}
 a^2\max_{\mu<\nu}\|F_{\mu\nu}\|\le C_B e,\qquad C_B=5184\cdot60\pi^2 .
 \label{eq:spatial}
\end{equation}
These estimates are in operator norm and independent of rank and volume. The vanishing weights at faces give the same projected bundle on adjacent cubes. Construction over periods $3L_\mu$ at the same spacing, using repeated site fibres and links, commutes with deck translations and time gluing. Descend the bundle and connection, then impose the original fermion signs on the base torus. A wrapping edge has the specified transport under the deck identification, including for $L_\mu=1,2$.

The two represented bundles must come from the \emph{same} principal $G$ bundle. In their product frame bundle with group $K_0=U(\dim\rho)\times\Sp(r_{\HH})$ the physical frames give a coset modulo $H_0=(\rho,V)(G)\simeq G$ at each vertex. Exact edges carry these cosets into one another. Transport the corner cosets to $x$ along straight segments. Comparing two such segments by an edge word encloses at most four triangles of area $\le a^2$ each. Integrating parallel translates of the curvature over the triangles bounds the transport error by $4\sqrt6\,C_Be$ in each representation, using \eqref{eq:spatial} on arbitrary planes. The distances in $K_0/H_0$ are therefore $\le cC_Be$ with a fixed metric constant. For sufficiently small $e$ there is a unique weighted minimum of the squared distances to these cosets, with weights $\phi_i^2$. Indeed if the points lie within $\delta'$ of one of them a minimizer lies within $2\delta'$ by the triangle inequality; choose the ball so the Hessian of half squared distance is positive there. This minimum varies smoothly in each cube and agrees on faces and across identifications by uniqueness. It defines a section of the coset bundle over all of $X$, hence a principal $G$ reduction $Q$. The construction uses only that this coset mean is smooth, given by the same rule in every cell, determined on each face by the corners of that face, equal to the common coset along exact edges, covariant under gauge transformations, and smooth with bounded derivatives on a fixed neighbourhood of the diagonal; the weighted squared-distance minimum is one such choice. Its associated $V$ bundle is the reconstructed quaternionic bundle with its specified fibre identifications. The exact-edge connection on this latter bundle supplies the shifts in the next step. Its holonomy need not preserve the chosen $G$ reduction.

\begin{remark}[Constants]\label{rem:constants}
The numerical constants of the reconstruction and of the gap estimates enter the proofs only through the following conditions. None of them depends on the lattice periods.
\begin{center}\small
\begin{tabular}{@{}L{0.33\textwidth}L{0.6\textwidth}@{}}\toprule
Condition & Where it is used\\\midrule
$e\le1/240$ (represented plaquette defect) & the corner mean $p$ is smooth of the required rank (this section)\\
$a^2\max\|F_{\mu\nu}\|\le C_Be$, $C_B=5184\cdot60\pi^2$ & curvature of the reconstructed connection \eqref{eq:spatial}\\
$C_Be<1/100$, hence $\vartheta<1/100$ for the exact-edge connection of Section~\ref{sec:edges} & gap along trisections, Lemma~\ref{lem:split}; choice of the cutoff in the proof of Theorem~\ref{thm:real}\\
$H^2\ge1-30e$ (HJL) & gap of every Wilson operator with represented plaquette defect $e$ (Section~\ref{sec:measure}); defects below $1/30$ on fine meshes of a fixed history (proof of Theorem~\ref{thm:real}); below $1/60$ for the necessity fields (Section~\ref{sec:necessity})\\
$\max_p\|1-S(U_p)\|<10^{-11}$ & explicit cutoff for one $\mathbf{16}$ of $\Spin(10)$ (Corollary~\ref{cor:spin10}, Appendix~\ref{supp:spin10})\\
\bottomrule\end{tabular}
\end{center}
The bound $\vartheta$ refers to the connection on which the trisection is performed. At the same plaquette cutoff the coset-projected connection of Section~\ref{sec:reconstructed} has a larger curvature than the exact-edge connection: for one $\mathbf{16}$ of $\Spin(10)$ with represented plaquette defect $e<10^{-11}$ one has $C_Be\approx3.1\cdot10^{-5}$, while the projected connection satisfies only $\vartheta<3.24\cdot10^{-4}$ (Appendix~\ref{proofs:signed-periods}). Section~\ref{sec:direct} uses only that $\vartheta$ is sufficiently small.
\end{remark}

\subsection{A real homotopy from coarse to fine shifts}\label{sec:split}

\begin{lemma}[Directional trisection; gap estimate]\label{lem:split}
For a family of quaternionic colour connections with $\vartheta=a^2\sup\|F_{\mu\nu}\|<1/100$, sampling exact edges at steps $\le a$ preserves $k(V)$ under trisection of any one coordinate. Four successive trisections compare isotropic mass-one Wilson operators.
\end{lemma}
\begin{proof}
Use the dimensionless polynomial $H$ of \eqref{eq:projectors} on all intermediate rectangular meshes. Identify the three child fibres with the parent by transport along the split coordinate $\mu$. Its fine shift is $P_{\rm cyc}\operatorname{diag}(T_\mu,1,1)$, where $P_{\rm cyc}(v_0,v_1,v_2)=(v_1,v_2,v_0)$. A transverse shift on child $k$ differs from the copied shift $\operatorname{diag}(T_\nu,T_\nu,T_\nu)$ by transport around a rectangle of area at most $2a^2/3$. Sweeping this rectangle and integrating its curvature gives shift norm difference $\le2\vartheta/3$. Replacing all three transverse shifts therefore changes the Hermitian Wilson operator by at most $4\vartheta$.

For arbitrary unitaries $S_\mu$ commuting with spin, the HJL polynomial estimate reads
\[
 \max_{\mu\ne\nu}\|[S_\mu,S_\nu]\|\le \vartheta
 \quad\Longrightarrow\quad H(S)^2\ge1-30\vartheta .
\]
In the expansion of $(1-W)^*(1-W)$ in \cite[App.~C, (C.1)--(C.8)]{HJL}, the commutators of distinct forward and backward differences have this same bound, since commuting an inverse costs the same. The two explicit commutator terms per ordered pair cost $2\vartheta$ and $4\vartheta$. Moving a difference past the other direction to form a positive square costs another $4\vartheta$, using $\|S_\mu-1\|\le2$. The twelve pairs have coefficient $1/4$. Thus the estimate applies also to shifts mixing the three child slots.

The copied tuple has commutators $\le \vartheta$ by the original rectangle estimate. Its gap $\sqrt{1-30\vartheta}>4\vartheta$ protects the straight line from the exact fine operator. Rotate $P_{\rm cyc}$ along $SO(3)$ to $\operatorname{diag}(1,-1,-1)$, keeping the other shifts copied. These rotations commute with transverse shifts and with the real structure $J$; every commutator still has norm $\le \vartheta$. The first slot at the end is the original coarse operator. In the other two slots the axial shift is $-1$, so their kernel is $\gamma_5(1+W_\perp)$ with three transverse Wilson terms. Since $\operatorname{Re}W_\perp\ge0$, $\gamma_5(1+sW_\perp)$ has least singular value at least one for $0\le s\le1$. This deforms each slot to $\gamma_5$. Thus the real positive spectral bundle of the fine kernel is isomorphic to the coarse positive bundle plus two reference bundles. Indeed a real gapped homotopy gives isomorphisms by successively projecting between ranges at distance less than one. Subtracting references gives the asserted equality in integral $KO^0(S^1)$. The fibre identifications intertwine all endpoint gluing maps. The largest step never increases, so the same $\vartheta$ works at every stage.
\end{proof}

\subsection{Long-root reduction on a five-dimensional history}\label{sec:root}

Write $G=\prod_{i=1}^s G_i$ as a product of simply connected simple groups, and let $I_i\simeq\SU(2)$ be a long-root subgroup of $G_i$ and $I=\prod_iI_i$.

\begin{lemma}[Connectivity of $G_i/I_i$]\label{lem:connect}
For every compact simply connected simple group $G_i$ the long-root homomorphism $I_i\to G_i$ is injective, induces an isomorphism on $\pi_3$ and a surjection on $\pi_4$. Consequently $G_i/I_i$ is 4-connected.
\end{lemma}
\begin{proof}
The coroot of a long root is conjugate to a simple coroot and hence primitive in the coroot lattice, so its circle detects $-1$ and the root homomorphism is injective for simply connected $G_i$. The root induces an isomorphism on $\pi_3$, and $\pi_2(G_i)=0$ \cite[Rem.~B.8]{NW}. Consider the loop-space pair $(\Omega G_i,\Omega I_i)$, with a mapping cylinder understood. It is simply connected and 2-connected as a pair, and the absolute Hurewicz maps identify its map on $H_2$ with the isomorphism on $\pi_2$ of loop spaces. Bott's Theorem~A gives $H_3(\Omega G_i;\ZZ)=0$ \cite{Bott}. The homology sequence therefore kills relative $H_3$, and the relative Hurewicz theorem kills relative $\pi_3$. This proves $\pi_4(I_i)\twoheadrightarrow\pi_4(G_i)$, and the fibre sequence $I_i\to G_i\to G_i/I_i$ gives the claimed connectivity \cite[\S2.1]{KM}. Concretely, for $\Sp(n)$ the long root acts on one quaternionic coordinate and induces an isomorphism $\ZZ_2\to\ZZ_2$ on $\pi_4$, by $\Sp(k+1)/\Sp(k)=S^{4k+3}$; in the other simple types of rank at least two, $\pi_4(G_i)=0$. All long-root embeddings have Dynkin index one.
\end{proof}

\begin{corollary}[Reduction of the history bundle]\label{cor:reduction}
Every principal $G$-bundle $Q$ over a CW complex of dimension at most five, in particular over the history $X=T^4\times S^1$ including its temporal clutching, admits a reduction to $I$.
\end{corollary}
\begin{proof}
A section of $Q/I$ extends over a $k$-cell because its attaching map lands in a fibre with $\pi_{k-1}=0$ for $k\le5$. The reduction concerns the bundle, not the connection; the latter is replaced below by a connection of the reduced group.
\end{proof}

Let $E_i$ be the quaternionic line bundle associated with the defining doublet of $I_i$, and let $V$ be the quaternionic part of $R$, of quaternionic rank $r_{\HH}=\dim_\CC V/2$. Put $T(V)=\sum_iT_i(V)$ and $b=\max(r_{\HH},T(V))$; the $T_i(V)$ are nonnegative integers by weight symmetry.

\begin{lemma}[Quaternionic splitting]\label{lem:split-quat}
On $X$ there is a quaternionic unitary isomorphism
\begin{equation}
 V(Q)\oplus\underline{\HH}^{\,b-r_{\HH}}\ \simeq\
 \bigoplus_i E_i^{\oplus T_i(V)}\oplus\underline{\HH}^{\,b-T(V)}.
 \label{eq:wedge}
\end{equation}
\end{lemma}
\begin{proof}
Compress the classifying map of the tuple of root bundles, by cellular approximation, into the five-skeleton of $BI=(\mathbb{HP}^\infty)^s$. Each factor has one cell in each of the dimensions $0,4,8,\ldots$, and the first mixed cells have dimension eight, so the five-skeleton is $\bigvee_i S^4$. On the $i$th sphere a torus calculation gives $c_2(V)=-\tfrac12\sum_m m^2 u^2=T_i\, c_2(E_i)$, where $u=c_1$ of the charge-one circle line. The restriction from $H^4(B\SU(2);\ZZ)$ is injective since $c_2(E_i)$ maps to $-u^2$. At equal quaternionic rank $b\ge1$ the clutching group on $S^4$ is $\pi_3\Sp(b)=\ZZ$, generated by the Hopf line and detected by $c_2$; this follows from $\Sp(k+1)/\Sp(k)=S^{4k+3}$ and the Hopf fibration for $k=1$. Choose the isomorphisms on the spheres to agree at the wedge point, by changing a frame in a ball along a path in $\Sp(b)$. Then pull back the resulting isomorphism on the wedge along the \emph{actual} compressed map.

The order of these steps matters. The compressed map $X\to\bigvee_iS^4$ can carry a class in $\pi_5(S^4)=\ZZ_2$ that $c_2$ does not detect; this class carries Witten's anomaly on the mapping torus of the generator of $\pi_4(\SU(2))$. Because the isomorphism is constructed over the wedge and pulled back, both sides of \eqref{eq:wedge} inherit the same class.
\end{proof}

\begin{proof}[Proof of Theorem~\ref{thm:real}]
For isospin $j$ the index $T(j)=\binom{2j+2}{3}$ is obtained by summing the squares of $-2j,-2j+2,\ldots,2j$. A real colour module has even index on each $I_i$: integral isospins have $T(j)=4\sum_{l=1}^j l^2$, and each half-integral isospin occurs in a real module with even multiplicity. Hence $T_i(V)\equiv T_i(R)\pmod 2$.

Choose the faithful cutoff so that $e\le1/240$, the coset construction of Section~\ref{sec:edges} applies, and $C_Be<1/100$; impose also the ordinary gap on $R_{\rm r}$. These are fixed neighbourhoods of the identity in a compact group, so one positive cutoff works uniformly. By Lemma~\ref{lem:split}, the class $k_a(V)$ on the left of \eqref{eq:orientation} can be evaluated on any auxiliary mesh $h=a/3^N$. Smooth the reduction of Corollary~\ref{cor:reduction} and the isomorphism \eqref{eq:wedge}, if necessary, by approximation and fibrewise retraction (using the quaternionic polar part for isometries). Transport the exact-edge connection plus flat spectators by this isomorphism, and join it affinely to a sum of arbitrary smooth root connections, using the same connection on all copies of each $E_i$. On this compact history cylinder the spatial curvatures are bounded. One sufficiently fine mesh therefore has represented plaquette defects below $1/30$ throughout, and the HJL bound gives a gapped real homotopy on the cylinder. The neutral summands are constant, oriented families. Consequently
\begin{equation}
 \langle w_1(k_a(V)),[S^1]\rangle=
 \sum_i T_i(V)\,\langle w_1(k_h(E_i)),[S^1]\rangle \pmod 2 ,
 \label{eq:sign}
\end{equation}
which together with \eqref{eq:orientation} and $\TT=1$ on $R_{\rm r}$ gives the formula of Theorem~\ref{thm:real}, with $w_1(\gamma;i)=\langle w_1(k_h(E_i)),[S^1]\rangle$. Each sign on the right concerns the actual root bundle, with all other factors allowed to vary. As a check, a generator $g$ of $\pi_4(\SU(2))$ supported in a four-ball clutches a history with $c_2=0$; on a sufficiently fine transcript B\"ar and Campos find $\langle w_1(k_h(E)),[S^1]\rangle=1$ \cite[(4.29)]{BC}. Equation~\eqref{eq:sign} then gives $-1$ for one doublet and $+1$ for the quartet ($T=10$). If every $T_i(R)$ is even the twist is one, whatever the individual signs, and $j=0$ satisfies \eqref{eq:local}--\eqref{eq:loop} with $C_\ell=0$ and any $\lambda>0$. A piecewise smooth loop can be reparametrized to be flat at its joins. The trivial group has a constant projector. The argument ends on a finite mesh and requires no identification with a continuum families index; for the latter in the overlap setting see \cite{Adams01}.
\end{proof}

\begin{remark}[Examples]\label{rem:selfdual-examples}
For a single isospin-$\frac32$ quartet of $\SU(2)$, anomalous only on backgrounds without a choice of spin structure \cite{WWW}, \eqref{eq:wedge} reads $\sym^3 E\oplus8\underline{\HH}\simeq10E$. Starting from the exact doublet connection also gives the exact links of the quartet by $\sym^3$, with a curvature bound three times \eqref{eq:spatial}. Thus $e<1/(300C_B)$ in the doublet norm suffices directly, including in components with odd doublet index. For an example with joint charge, $(\mathbf2,\mathbf3)\oplus(\mathbf2,\mathbf1)$ of $\SU(2)^2$ has $(T_1,T_2)=(4,8)$, and its twist is $+1$ on simultaneous loops. Removing the final doublet leaves three doublets when the second field is trivial, and the detecting loop then has twist $-1$.
\end{remark}
\section{The refinement current in the target representation}\label{sec:direct}

In this section and in Section~\ref{sec:transfer}, $R$ is an arbitrary finite Weyl spectrum of a compact, connected, simply connected group $G$. Section~\ref{abel:section} proves the local estimate and the terminal comparison for the same current on general $G$. This section constructs a current at the original spacing and proves its locality and Ward identity. Integrability is proved in Section~\ref{sec:transfer}.

\subsection{Ordered traces and the character degree}\label{sec:ordered}

For $X_j\in\mathfrak g$ define the multilinear difference of ordered colour traces in $R$ and in its conjugate,
\begin{equation}
 \Delta_k(X_1,\ldots,X_k)=
 \tr_R\big(dR(X_1)\cdots dR(X_k)\big)-
 \tr_{\bar R}\big(d\bar R(X_1)\cdots d\bar R(X_k)\big).
 \label{eq:Dk}
\end{equation}
Since $d\bar R(X)=\overline{dR(X)}=-dR(X)^{t}$, the second trace equals $(-1)^k\tr_R(dR(X_k)\cdots dR(X_1))$.

\begin{lemma}[Ordered-trace lemma]\label{lem:ordered}
If $R$ has vanishing cubic anomaly, then $\Delta_k=0$ for $k\le4$, for all ordered lists of Lie-algebra elements, including generators of different simple factors.
\end{lemma}
\begin{proof}
Interchanging two adjacent slots changes $\Delta_k$ by $\Delta_{k-1}$ evaluated with their bracket in place of the pair. Starting from $\Delta_0=0$, assume $\Delta_{k-1}=0$; then $\Delta_k$ is symmetric. On the diagonal, anti-Hermiticity gives $\Delta_k(X,\ldots,X)=(1-(-1)^k)\tr_R(dR(X)^k)$. This vanishes at $k=1$ by semisimplicity, at $k=3$ by the cubic condition, and at even $k$ because of the prefactor. Polarization of a symmetric form gives $\Delta_k=0$, and induction proves the claim through $k=4$. For $k=4$ one can also write the identity explicitly:
\[
 \tr(ABCD)-\tr(DCBA)=\tfrac12\big[\tr([A,B]\{C,D\})+\tr(\{A,B\}[C,D])\big],
\]
and each term is the symmetric cubic tensor contracted with a structure constant.
\end{proof}

\begin{definition}[Character degree]\label{def:degree}
The \emph{character degree} $d(R)$ is the degree of the first nonzero homogeneous Taylor term at $X=0$ of
\begin{equation}
 \Delta\chi_R(e^X)=\chi_R(e^X)-\chi_R(e^{-X}),
 \label{eq:character-degree}
\end{equation}
and $d(R)=\infty$ if $\Delta\chi_R\equiv0$.
\end{definition}

If $dR(H)$ has eigenvalues $i\nu(H)$ with multiplicities $m_\nu$ on a Cartan algebra, then $d$ is the least odd $j$ for which $\sum_\nu m_\nu\nu(H)^j$ is a nonzero polynomial in $H$. The character is evaluated on the \emph{total} spectrum, so cancellations between species and mixed terms of product groups are taken into account. Equivalently, $d$ is the least length of an ordered word with $\Delta_d\ne0$: the induction in Lemma~\ref{lem:ordered} kills all shorter differences and makes the first surviving one symmetric. By Lemma~\ref{lem:ordered}, $d\ge5$ for every spectrum with vanishing cubic anomaly. If every term vanishes, analyticity and conjugacy into the torus give $\chi_R=\chi_{\bar R}$, hence $R\simeq\bar R$ by character orthogonality. Thus $d=\infty$ exactly for self-conjugate spectra. With abelian factors, where the linear term may be nonzero, the corresponding statement for $\delta=\infty$ needs a Vandermonde argument (Appendix~\ref{sec:rate}). Examples are collected in Table~\ref{tab:degree} of Appendix~\ref{sec:rate}. For groups with abelian factors the linear term can be nonzero; Appendix~\ref{sec:rate} then uses the first odd degree $\delta\ge3$ at which $\Delta\chi_R$ is nonzero.

\subsection{The reconstructed connection}\label{sec:reconstructed}

Choose a faithful $\rho:G\hookrightarrow U(b)$ once, even if $R$ has a kernel. Apply the exact-edge construction of Section~\ref{sec:edges} to $\rho$ and use the weighted coset mean in $U(b)/\rho(G)$ to reduce its frames to $\rho(G)$. Then project the full connection orthogonally onto the reduced Lie algebra. Along each original edge the two transported cosets coincide, because the exact edge already connects the physical vertex cosets. A parallel frame therefore remains adapted there, its tangential potential stays zero under projection, and the reduced connection still transports by the prescribed link. Near a cube face only the face corners contribute; the weights, projector and transports from these corners are pulled back from the face throughout its collar, which gives smooth gluing. In a bounded enlarged cube a coordinate-tree gauge makes the links $O(\epsilon)$ from the identity by a bounded number of plaquette swaps. On this fixed finite collection of inputs the projection, polar factor, coset minimum and transport equations are smooth on a slightly larger uniform domain. The curvature vanishes at flat data, hence is $O(\epsilon)$, and its spatial and original-link derivatives of each fixed order are bounded. Identify the group of this connection with $G$ and apply $R$ to its transports. This produces exactly $R(U_e)$ on the physical edges. All summands of the spectrum, including those compared through conjugate colour, use the \emph{same} connection, frames, cutoffs and Lie-algebra labels. This matters when two individually anomalous summands cancel.

\subsection{The directional refinement current}\label{sec:current}

At refinement level $n$ the auxiliary mesh has spacing $h=3^{-n}$ in physical units. Fix an order of the four directions. Passing from level $n$ to level $n+1$ splits each direction into three children, one direction at a time. Each split is compared by the real gapped homotopy of Lemma~\ref{lem:split}: a straight line from the fine Wilson operator to the copied coarse operator, followed by a rotation of the three child slots that leaves the coarse operator in one slot, and a contraction of the other two to a constant chirality. Child frames are obtained by parallel transport of the parent frame (``inherited frames''); the chain of parent cells of an auxiliary site is its \emph{ancestry}, whose total length is bounded. We call the gapped path of one split a \emph{strip}, and the four splits from level $n$ to level $n+1$ a \emph{complete round}. Denote by $\Pi_{n,\mu,s}$ the positive projector along this path for the split in direction $\mu$, with $s$ running from fine to coarse. The \emph{direct current} is
\begin{equation}
 \LL_\eta=\sum_{n\ge0}B_n(\eta),\qquad
 B_n=\sum_{\mu=1}^4B_{n,\mu},\qquad
 B_{n,\mu}(\eta)=\int_0^1
 i\Tr \Pi_{n,\mu,s}[\partial_s\Pi_{n,\mu,s},\delta_\eta\Pi_{n,\mu,s}]\,ds ,
 \label{eq:direct}
\end{equation}
where $\delta_\eta$ is the variation induced by the physical link variation $\eta$, including that of the reconstructed connection and of the inherited frames. Lemma~\ref{lem:split} supplies a uniform gap for every $n$, $\mu$ and $s$, since only unitarity and the Clifford relations enter it. The order of directions, the interpolation profile and the slot path are part of the prescription; see Section~\ref{sec:symmetries}. These choices, and the recursive inheritance of frames, are fixed once, before the field, the periods and the boundary signs, as in the formalization \cite{P1ACode}.

\subsection{Locality}\label{sec:locality}

\begin{proposition}[Locality of the direct current]\label{prop:locality}
Let $R$ have vanishing cubic anomaly. For a sufficiently small $\epsilon>0$ there is $\lambda>0$ such that for every $\ell\ge0$
\[
 \|B_{n,\mu}\|_{\lambda,\ell}\le K_{R,\ell}\,3^{-4n},
\]
uniformly in $n$, $\mu$, the lattice periods, the boundary signs and the component. On a fixed smooth compact family of connections, with ordinary Wilson projectors $P_{R,h}$ on the auxiliary mesh $h$, bounded link insertions in two parameter directions and a bounded skew site field $\xi$, one has for sufficiently fine $h$
\begin{equation}
 |\Omega_h^R|\le C_\gamma h^2,\qquad
 |i\Tr(P_{R,h}-P_+)dR(\xi)|\le C'_\gamma h^4\|\xi\|_\infty .
 \label{eq:fixed}
\end{equation}
\end{proposition}

\begin{proof}[Outline; the complete proof is in Appendix~\ref{app:locality}]
\emph{Pairing of conjugate traces.} For the exact projector $\Pi$ each Hermitian variation is off-diagonal in the splitting by $\Pi$ and $1-\Pi$. Their commutator is skew-Hermitian and commutes with $\Pi$, so every site compression of $\Pi[\partial_s\Pi,\delta_\eta\Pi]$ has imaginary trace; the same holds for the ordinary two-variation curvature. An individual term of a polynomial expansion of the projector factors can have real diagonal entries. If its site traces in the two colours $R$ and $\bar R$ are $z$ and $\bar z$, its contribution to the real density is $\operatorname{Re}(iz)=i(z-\bar z)/2$, because spin conjugation relates the two colours for these real slot paths. We estimate this paired contribution. A varied link brings one Lie generator, while the derivative in $s$ acts on spin and slot coefficients. By Lemma~\ref{lem:ordered}, the paired contribution vanishes unless at least four background factors are present. Likewise the ordinary curvature, with two variations, needs three background factors, and a temporal site insertion needs four.

\emph{Polynomial expansion.} The sign of every gapped strip operator has the expansion
\[
 \sgn H=\frac{H}{c}\sum_{m\ge0}4^{-m}\binom{2m}{m}(1-H^2/c^2)^m,
 \qquad c>\sup\|H\|,
\]
and the gap gives $\|1-H^2/c^2\|\le q<1$ uniformly. At total polynomial order $k$ a trace anchored at one site sees paths in a patch of radius $O((k+1)h)$.

\emph{Small patches.} For small physical patches choose radial frames common to the three child slots at each anchor. A short-hop logarithm $Y$ and each fixed ordered original-link derivative obey $\|\partial_{\mathsf J}^{\,\ell} Y\|\le C_\ell\,{\rm poly}_\ell(k+1)h^2$: the radial potential integrates the curvature times the distance to the centre, and the hop has length $O(h)$. Differentiating the transport formula preserves both factors of length, because the differentiated curvature and the local frame changes are bounded. The ancestry of each child frame has bounded length, so the physical tangent, conjugated \emph{after} differentiation, is a bounded Lie insertion. If $v_e=G_x^{-1}g_eG_y$ is the radial representative of a hop, the physical mark on that hop is $Z_e=(\partial_{\mathsf I}v_e)v_e^{-1}+G_x^{-1}\partial_{\mathsf I}G_x-\operatorname{Ad}_{v_e}(G_y^{-1}\partial_{\mathsf I}G_y)$. The endpoint terms can be of order one, for instance at a flat wrapping link, so no factor $h^2$ is assigned to the mark. In each polynomial retain the complete hopping neighbourhood of every factor $H^2$ before completing its exterior. Scale each radial logarithm to $uY$ with these insertions fixed. At $u=0$ the first four one-insertion Taylor coefficients vanish by the pairing above. Extending the small logarithms by zero beyond the polynomial support gives a uniformly small operator perturbation of the free directional strip, hence a contraction also for this Taylor family. Four Taylor derivatives supply $h^8$. Each additional original derivative removes at most a fixed number of contraction factors and costs a polynomial in $k+1$, while every differentiated logarithm retains $h^2$.

\emph{Large patches.} When $k+1\gtrsim1/h$, weakening $q$ to $q_1\in(q,1)$ absorbs the same $h^8$ and the fixed losses by exponential decay.

\emph{Anchor sum and independent extensions.} One sum over the anchors that can see the output link costs at most $O(h^{-4}(1+(k+1)h)^4)$. To realize the supremum over independent inputs in \eqref{eq:local}, pad the rectangular support by the fixed reconstruction radius and multiply by smooth plaquette cutoffs, equal to one on the inner admissible domain and supported inside the outer gap domain. In a cut coordinate, reflect the interval of links onto a doubled periodic interval, using inverse links on the return; keep wrapped directions whole with their original spin signs. Each plaquette of the fold is conjugate to an input plaquette or its inverse, which gives a gapped completion throughout the support of the cutoff. Padding preserves the local polynomial; on cut intervals a spin seam can be moved outside it by a fixed site sign. Extend the masked expression by zero. The extension is thus constructed on a doubled rectangular box and retains the prescribed spin signs on every uncut circle. The number of input links, plaquettes and ordered cutoff derivatives costs only powers of $1+(k+1)h$. With support radius $r_0+C(k+1)h$, one common $\lambda>0$ with $q_1e^{\lambda C}<1$ makes the sum over $k$ converge at every fixed order. The level norm is therefore at most $K_\ell h^4$, which is summable in $n$.

\emph{Fixed cylinders.} The corresponding three- and four-factor counts for ordinary Wilson projectors on a fixed smooth family give \eqref{eq:fixed}. Their constants and the entry mesh may depend on the family.
\end{proof}

\subsection{Ward identity}\label{sec:ward}

Each directional endpoint is the preceding coarse projector plus two constant chirality projectors. In inherited coordinates a site gauge generator $\Xi_h$ is copied from its physical ancestor, hence bounded uniformly in $h$. The off-diagonal identity $\Tr\Pi[\partial_s\Pi,[\Xi,\Pi]]=\Tr((\partial_s\Pi)\Xi)$ shows that the gauge contraction of each strip form equals the difference of the coarse and fine relative site moments $m_h(\Xi)=i\Tr[(P_{R,h}-P_+)dR(\Xi)]$. Summing over directions and levels telescopes to the physical moment minus the moment on the finest mesh, which is $O(h^4)\|\Xi\|_\infty$ by \eqref{eq:fixed}. Hence the direct current satisfies the Ward identity \eqref{eq:ward} at the physical spacing.
\section{Integrability for general spectra}\label{sec:transfer}

We now prove the implication (a)$\Rightarrow$(b) of Theorem~\ref{thm:main}. The cutoff $\epsilon$, the exponent $\lambda$ and the current \eqref{eq:direct} are fixed before any loop is chosen. Only the auxiliary mesh used to evaluate the phase below may depend on the loop.

\subsection{Telescoping the holonomy}\label{sec:telescope}

Fix a closed piecewise smooth loop $\gamma$ in $\Acal_\epsilon$ and let $h=3^{-N}$. The determinant connection of Section~\ref{sec:luscher} applied to each strip gives $\exp(i\oint_\gamma B_{n,\mu})=\TT_{\rm coarse}/\TT_{\rm fine}$, with the twists of the two endpoint projectors of the strip. Since each endpoint is the preceding projector plus constant chirality projectors, the product over all splits with $n<N$ telescopes:
\begin{equation}
 \exp\Big(i\oint_\gamma\sum_{n<N}B_n\Big)=\frac{\TT_R(\gamma)}{\TT_R(F_h\gamma)},
 \label{eq:telescope}
\end{equation}
where $F_h\gamma$ is the loop of auxiliary fields at spacing $h$, sampled from the reconstructed connection in inherited frames. By Proposition~\ref{prop:locality} the left side converges to $\exp(i\oint_\gamma\LL)$. It remains to show $\TT_R(F_h\gamma)\to1$.

\subsection{The auxiliary return}\label{sec:unwind}

Let $X=T^4\times S^1$ be the history of $\gamma$, carrying the reconstructed $G$-bundle and connection. By Corollary~\ref{cor:reduction} the same bundle reduces to $I=\prod_iI_i$. Join the reconstructed connection affinely, by a parameter $v\in[0,1]$, to an arbitrary smooth $I$-connection on the reduction. Keep the periodic auxiliary frames of the endpoint $v=0$ fixed in $v$. This deformation lives on a fixed compact family and needs only an ordinary fine Wilson gap, which follows from bounded spatial curvature for sufficiently small $h$. Define, in these common frames,
\begin{align}
 C_h &=\int_{[0,1]\times S^1} i\Tr P_{R,h}
       [\partial_vP_{R,h},\partial_tP_{R,h}]\,dv\,dt,\nonumber\\
 \mathcal M_h &= \int_{S^1} i\Tr\big[(P_{R,h}-P_+)\,dR(A_t)\big]_{v=1}\,dt ,
 \label{eq:moment}
\end{align}
where $A_t$ is the temporal component of the connection at $v=1$, identified with an element of $\mathfrak g$.

\begin{lemma}[Auxiliary return]\label{lem:unwind}
With $\widehat\TT_{\rm aux}$ the relative \emph{covariant} return at $v=1$,
\begin{equation}
 \TT_R(F_h\gamma)=\widehat{\TT}_{\rm aux}\exp[-i(C_h+\mathcal M_h)] .
 \label{eq:unwind}
\end{equation}
\end{lemma}
\begin{proof}
Set $\mathsf A=dR(A_t)$ and $\nabla_t=\partial_t+\mathsf A$. Covariant transport of an allowed vector satisfies $P_{R,h}\nabla_tv=0$; equivalently its Kato generator is $[\nabla_tP_{R,h},P_{R,h}]-\mathsf A$, with $\nabla_tP=\dot P+[\mathsf A,P]$. Passing from $\partial_t$ to $\nabla_t$ adds $\Tr((P_{R,h}-P_+)\mathsf A)\,dt$ to the relative frame connection. Since the parallel determinant is the exponential of the \emph{negative} integral of the frame connection, the covariant return at $v=1$ divided by the ordinary return at $v=1$ is $\exp(iM_h)$. By Section~\ref{sec:luscher}, with the orientation $dv\wedge dt$, the ordinary return at $v=1$ divided by that at $v=0$ is $\exp(iC_h)$. Combining the two gives \eqref{eq:unwind}. In particular a time-dependent real structure in the inherited frames causes no omission of the reference or temporal contribution.
\end{proof}

\begin{proof}[Proof of Theorem~\ref{thm:main}, (a)$\Rightarrow$(b)]
Locality and the Ward identity were proved in Section~\ref{sec:direct}. For integrability, consider the endpoint $v=1$. Each irreducible representation of $I$ is a tensor product of isospins, hence self-conjugate, so $R|_I$ is self-conjugate. Anomaly freedom of $R$ restricts to anomaly freedom of $R|_{I}$, because extending a test bundle along $I_i\hookrightarrow G$ leaves the fermion operator unchanged; thus each total index $T_i(R)$, including all spectator dimensions, is even. At each fine site choose a smooth periodic $I$-frame around the time circle, which is possible since $I$ is connected. The reduced spatial plaquettes tend uniformly to the identity in a faithful $I$-norm, by bounded curvature on this fixed history. Theorem~\ref{thm:real}, applied to the joint loop and to $R|_I$, gives twist one in these frames at all sufficiently fine levels, and the temporal moment vanishes there by self-conjugacy and because the temporal generator lies in the Lie algebra of $I$. Hence $\widehat{\TT}_{\rm aux}=1$. Individual pseudoreal summands may have negative signs; only the total matters, and no spatial regularity of the choice of site frames is needed.

A periodic frame change conjugates covariant transports and preserves their relative determinant. Return to the inherited $G$-frames, whose derivatives are bounded by the initial frame derivative and the mixed curvature integrated over the total ancestral length, which is at most four. By \eqref{eq:fixed}, $|C_h|\le C_\gamma h^2$ and $|\mathcal M_h|\le C'_\gamma h^4$. Hence $\TT_R(F_h\gamma)\to1$ by \eqref{eq:unwind}, and \eqref{eq:telescope} gives $\exp(i\oint_\gamma\LL)=\TT_R(\gamma)$ exactly, on every closed loop and every component. Proposition~\ref{prop:reconstruction} completes the proof.
\end{proof}

\subsection{Lattice symmetries}\label{sec:symmetries}

The current \eqref{eq:direct} is gauge covariant by construction. It is also exactly covariant under lattice translations. The corner weights depend only on the position within a cell, and the shortest-path averages, polar parts, spectral projections and coset means commute with translation. The coset mean is given by the same rule in every cell, and child frames are transported along segments with the same offsets within their cells. Hence every Wilson operator of the construction is mapped to its translate, also for boundary signs implemented by quasiperiodic functions on the cover. Averaging over the signed permutations of the axes gives a current that is also covariant under proper hypercubic transformations and, up to a constant phase per component, under CP (Appendix~\ref{supp:symmetries}).

\section{Groups with abelian factors and central quotients}\label{abel:section}

We prove Theorem~\ref{thm:main} for
$G=(G_{\rm sc}\times U(1)^k)/\Gamma$ using the same directional
current \eqref{eq:direct} as in the simply connected case.
A possibly nonzero one-generator trace requires an additional
cancellation in the locality proof. The bundle of a loop can now carry
flux in $\pi_1G$, including winding in the time direction. We retain this
flux on a torus branch of the history, separate its determinant return
from the long-root return, and evaluate it by full spatial inversion.
The hypothesis on the cubic is used on the whole Lie algebra, including
its mixed terms.

\subsection{The one-generator coefficient of the refinement current}\label{abel:local}

The exact-edge reconstruction of Section~\ref{sec:reconstructed} uses a
local convex ball in $U(b)/\rho(G)$ and orthogonal projection onto the
reduced algebra. Compactness and faithfulness suffice. In particular all
summands of $R$ have common transports before their colour traces are
added. Choose the faithful plaquette cutoff so that the reconstructed
curvature and the gaps of Lemma~\ref{lem:split} obey the bounds of
Section~\ref{sec:locality}. This fixes the directional current
\eqref{eq:direct} before any history is chosen.

For the differences of ordered traces \eqref{eq:Dk}, $\Delta_1(X)=2\tr_R dR(X)$
can be nonzero. Nevertheless $\Delta_2=0$ by cyclicity and the reversed-word
formula in Section~\ref{sec:ordered}. An adjacent interchange in $\Delta_3$
therefore has zero difference, since it inserts a bracket into $\Delta_2$.
Its diagonal vanishes by the cubic hypothesis, so polarization gives
$\Delta_3=0$. Likewise $\Delta_4$ is symmetric, and its diagonal is zero by reversal.
It remains to treat the coefficient of $\Delta_1$ in the strip.

Write $Q=\sgn H$ on a strip, so that $\Pi=(1+Q)/2$. In the full trace,
\[
 i\Tr\Pi[\partial_s\Pi,\delta\Pi]
       =\tfrac{i}{8}\Tr Q[\partial_sQ,\delta Q].
\]
The omitted term is the trace of a commutator. Expand the three factors
in the odd polynomials $a_j H(1-H^2/B^2)^j$ of
Appendix~\ref{app:locality}. Expand the physical derivative by the product
rule, and resolve its one $\delta H$ into elementary varied transports.
Centre the trace at that transport. Equivalently, cyclically permute the
complete finite trace to put the marked factor first. It is supported on
the adjacent endpoint slots and has bounded rank. Taking a diagonal at a
previously chosen site would invalidate the commutator cancellation.

In the frozen radial frames of Section~\ref{sec:locality}, replace a short
transport with logarithm $Y$ by $e^{uY}$ and leave the varied Lie-algebra
insertion $Z$ fixed. A forward mark has the form $Ze^{uY}$ and its reversed
partner is $-e^{-uY}Z$. Here $Z$ includes the two endpoint velocities from
varying the inherited frames. Its norm need only be bounded. The constant Taylor
coefficient at $u=0$ has precisely this one colour generator. We show that
its spin and site coefficient vanishes for each mark separately.

Let $\mu$ be the splitting direction and $\nu$ the coordinate of the
marked hop (or its spin label for a slot-local mark). The two endpoint
slots and the copied route are in the $(\mu,\nu)$ plane. Choose
$\kappa\notin\{\mu,\nu\}$. Reflect the free grid in the $\kappa$ layer
through the mark and act on spin by $\gamma_5\gamma_\kappa$. Denote the
combined unitary by $\Sigma$. This fixes the mark and its orientation, exchanges
the forward and backward $\kappa$ shifts, changes the signs of
$\gamma_\kappa$ and $\gamma_5$, and preserves the other $\gamma$ matrices.
The free stencil inside the leading $\gamma_5$ is consequently invariant.
This holds separately on the straight fine-to-copied interpolation, the
rotation of slots in direction $\mu$, and the contraction of the spectator
slots. The slot matrices act only in the splitting direction. The spin
factor of the varied transport inside the leading $\gamma_5$ uses only
the identity and the gamma matrices in the indicated plane. Thus
\[
 JH_0\Sigma^{-1}=-H_0,\qquad
 \Sigma(\partial_s H_0)\Sigma^{-1}=-\partial_sH_0,\qquad
 \Sigma(\delta H_{e,0})\Sigma^{-1}=-\delta H_{e,0}.
\]
Each odd polynomial and each of its differentiated placements changes
sign. Both triple products in the full trace have zero trace under this
conjugation. For a short propagation patch one evaluates the free
coefficient on a larger grid with the seams outside the patch. Finite
propagation makes its marked trace identical. The cancellation is valid
for every $Z$ and survives differentiation of the physical inputs. It is
a property of this free coefficient and uses no reflection symmetry of an
interacting background or of the prescribed ordering of splits.

The Taylor coefficients of orders one through three contain colour words
of lengths two through four, respectively. Spin conjugation takes the
strip form to the negative of the form in $\bar R$, as in
Section~\ref{sec:locality}. Their colour differences thus vanish by
$\Delta_2=\Delta_3=\Delta_4=0$. In each short patch, four Taylor derivatives therefore
supply $h^8$, since each radial logarithm and its physical link derivatives
carry $h^2$. Centre the finite-rank insertion at its two incident slots.
At total polynomial order $m$, the marks that can see a given physical
link contribute one sum over at most $C h^{-4}(1+(m+1)h)^4$ parent sites.
There is no independent sum over a trace anchor. The long-path bound,
the folded independent-input extensions and the derivative estimates of
Appendix~\ref{app:locality} now apply with this marked support. For
$h=3^{-n}$ they give one $\lambda>0$ such that, for every fixed $\ell$,
\begin{equation}
        \|B_{n,\mu}\|_{\lambda,\ell}\le C_\ell 3^{-4n}.
 \label{abel:strip-bound}
\end{equation}

On a fixed comparison cylinder the ordinary two-variation curvature has
two colour insertions from the start. The first three word lengths
$2,3,4$ vanish, giving $h^6$ before the site sum and $O(h^2)$ afterwards.
For the site moment $P-P_+=(Q-\gamma_5)/2$, reflect the free kernel
through the insertion site. The reflection fixes the site generator and
reverses each free odd polynomial. The spin trace of $\gamma_5$ also
vanishes. The next three coefficients vanish by the same ordered traces,
giving $O(h^4)\|\Xi\|_\infty$ after the site sum. These are
\eqref{eq:fixed} for the present groups. The bounded ancestor generator
and the endpoint identities of Section~\ref{sec:ward} therefore give
the Ward identity at the physical spacing. The corresponding endpoint
identity for curvature gives $d\LL=\Omega$. To establish (iii) it remains
to evaluate the limit in \eqref{eq:telescope} on an arbitrary closed loop.

\subsection{Reduction of the history with its flux}\label{abel:history}

Let $X=T^4\times S^1$ carry the reconstructed bundle of a closed loop $\gamma$, including its identification at the ends of the time interval. Write $I=\prod_i I_i$ for the product of the long-root $\SU(2)$ groups in $G_{\rm sc}$. The map $I\to G$ can have a central kernel. Choose a torus $T$ with a homomorphism to $G$ such that $\Lambda=\pi_1T\to A=\pi_1G$ is onto. A maximal torus has this property because its cocharacters lift to paths in the universal cover $G_{\rm sc}\times\RR^k$, and every central deck element is the endpoint of such a path in a lifted maximal torus.

\begin{lemma}\label{abel:wedge}
The classifying map of this bundle lifts up to homotopy through the map
\[
         f: BI\vee BT\longrightarrow BG
\]
induced by the two group homomorphisms. The torus bundle can be chosen with any prescribed lift to $H^2(X;\Lambda)$ of the primary class in $H^2(X;A)$.
\end{lemma}
\begin{proof}[Proof in Appendix~\ref{supp:history}; we sketch the idea]
Lemma~\ref{lem:connect} makes $f$ an isomorphism on $\pi_4$ and onto on $\pi_5$, and all cells of $BI\times BT$ outside the wedge have dimension at least six; the homotopy fibre of $f$ therefore has $\pi_2=\ker(\Lambda\to A)$ and $\pi_3=\pi_4=0$. Since $H_1(X;\ZZ)$ and $H_2(X;\ZZ)$ are free, the ten periods of the primary class lift from $A$ to $\Lambda$; a torus bundle with the lifted class agrees with the given bundle on the three-skeleton, and the obstructions over the four- and five-cells lie in $\pi_3$ and $\pi_4$ of the fibre, which vanish.
\end{proof}

The six spatial and four space-time periods include fluxes whose expression in the covering-group coordinates is fractional. In particular the reduction requires no lift to $G_{\rm sc}\times U(1)^k$. For a split product one may take $T=U(1)^k$ and the subgroup $I\times T$. More generally, choose a maximal torus relative to which the roots are defined. It normalizes each root image, and the wedge map factors through $BH$ for the closed subgroup $H=(\im I)T$. Equivalently, $H$ is a finite central quotient of $I\times T_0$, where $T_0$ is the identity component of the common kernel in $T$ of the chosen root characters. Indeed $T_0$ centralizes $I$, and its Lie algebra together with those of the root circles spans $\operatorname{Lie}(T)$ with zero intersection. The wedge description keeps track of the torus connection even when the two arms have noncommuting images.

\subsection{Separation of the two contributions to the return}\label{abel:separation}

Appendix~\ref{supp:history}, makes the reduction smooth: the two arms become smooth branch bundles with connections that are product-flat outside disjoint closed sets $K_I,K_T$, with a collar of positive width between them, and they define a separated connection on the original bundle.

Write $W_h(E)$ for the covariant determinant return in colour bundle $E$ on the fine spatial mesh, divided by the reference determinant return. Both use the same temporal site connection and endpoint identification, as in Lemma~\ref{lem:unwind}. First join the physical and separated connections affinely on the actual $G$-bundle. The ordinary fine Wilson kernels are gapped on this fixed compact family once $h$ is sufficiently small, by its bounded spatial curvature. Keeping the inherited frames fixed in the interpolation parameter, \eqref{eq:unwind} gives
\begin{equation}
 \TT_R(F_h\gamma)=W_h(E_{\rm sep})\exp[-i(C_h+\mathcal M_h)] ,
 \qquad C_h=O_\gamma(h^2),\quad \mathcal M_h=O_\gamma(h^4).
 \label{abel:first-cylinder}
\end{equation}
Here $E_{\rm sep}$ denotes the associated colour bundle with the separated connection. The time derivatives of the inherited site frames are bounded independently of $h$ because their ancestral paths have bounded total length, as in Section~\ref{sec:unwind}. Differentiating a sampled edge then gives bounded endpoint velocities and an $O(h)$ curvature integral. The estimates follow from \eqref{eq:fixed} with the one-insertion cancellation above. They use the whole cubic tensor on this cylinder since the interpolating connection need not lie in either subgroup.

\begin{lemma}\label{abel:branch-returns}
Let $E_I,E_T$ be the two branch colour bundles, each extended over the rest of $X$ by its trivialization. For some $c_\gamma>0$,
\[
      W_h(E_{\rm sep})=W_h(E_I)W_h(E_T)
                        \bigl(1+O_\gamma(e^{-c_\gamma/h})\bigr).
\]
\end{lemma}
\begin{proof}[Proof in Appendix~\ref{supp:history}; we sketch the idea]
Add a trivial product bundle of rank $n_R=\dim R$ and rotate it into the two branches across the flat collar by a one-parameter family of constant rotations; at one end the bundle is $E_{\rm sep}\oplus\CC^{n_R}$, at the other $E_I\oplus E_T$. On the resulting $(v,t)$ cylinder the relative determinant curvature is
\begin{equation}
 \Tr P[[\nabla_v,P],[\nabla_t,P]]+\Tr\bigl((P-P_+)F_{vt}^{\rm sites}\bigr).
 \label{abel:covariant-curvature}
\end{equation}
The mixed curvatures in the $v$ direction live in the collar, the spatial-temporal ones in $K_I\cup K_T$. The first trace needs a path visiting both sets at once, and the second has zero free spin trace on short paths in the flat collar, so after truncating the gapped sign series at range below the collar width both traces vanish exactly; the tails are $O_\gamma(e^{-c_\gamma/h})$. Stokes's theorem compares the two boundary returns.
\end{proof}

\subsection{The torus windings and the physical Wilson line}\label{abel:torus}

On the root branch $R|_I$ is self-conjugate, since each tensor factor of every irreducible of $I$ is an isospin representation. Theorem~\ref{thm:real} therefore applies to this pullback. Its return is the product of the fundamental root signs to the powers $T_i(R)$ from \eqref{eq:sign}. One may use periodic $I$-frames on the individual site time circles, where the relative temporal moment vanishes by self-conjugacy. Under the parity hypothesis $W_h(E_I)=1$ for all sufficiently fine meshes of this history.

On the torus branch make a second change of connection. Choose a basis of $\Lambda$ and let $m^a_{ij}$ be the six spatial fluxes of its $a$th circle. Take a constant magnetic field realizing these fluxes and start with all spatial Wilson angles zero. Concatenate elementary $2\pi$ windings and their inverses with the multiplicities given by the four space-time periods of each circle. The temporal gauge identifications compose, and all ten Chern periods agree with those of the given torus bundle. Since $BT=K(\Lambda,2)$ this canonical representative is on the same bundle. Join the separated torus connection to it affinely, smoothing the parametrization of the windings at their joins. The two covariant link insertions in \eqref{abel:covariant-curvature} are $O_\gamma(h)$, by integrating the mixed curvature along each sampled edge, and $F_{vt}^{\rm sites}$ is a bounded torus-algebra insertion. Equation~\eqref{eq:fixed}, applied to $R|_T$, bounds the two traces by $O_\gamma(h^2)$ and $O_\gamma(h^4)$, respectively. Hence the ratio of the covariant returns tends to one.

It remains to compute the canonical return. Write $q_\alpha=(q_{\alpha j})$ for the integral torus weights with multiplicity, and $s\in\{0,1\}^4$ for the spin bits. For a winding in factor $a$ and spatial direction $\nu$, the represented endpoint Wilson angles in units of $\pi$ are $0$ and $q_{\alpha a}e_\nu$. They are invariant under inversion modulo $2\pi$. Put
\[
 u_j(b)=\sum_{r<l}m^j_{rl}b_rb_l\pmod 2,\qquad b\in\{0,1\}^4 .
\]
By \eqref{abel:trace-formula} and \eqref{abel:sewn-sign} of Appendix~\ref{abel:inversion}, the relative return of this winding is $(-1)^E$ on sufficiently fine meshes, where
\begin{equation}
 E=-\frac14\sum_{b_\nu=1}(-1)^{s\cdot b}
           \sum_{\alpha:\ q_{\alpha a}\ {\rm odd}}
                 (-1)^{\sum_j q_{\alpha j}u_j(b)} .
 \label{abel:sign-exponent}
\end{equation}
The outer sum is over the eight centres with the indicated bit. We show that its signed numerator is divisible by eight. Lift each bit $u_j$ and $Q_{\alpha j}=q_{\alpha j}\bmod2$ to $0$ or $1$ and expand the last sign as $\prod_j(1-2Q_{\alpha j}u_j)$. The constant term has signed sum $0$ or $\pm8$ over the three free bits. In a linear term, the signed sum of $u_j$ is even because modulo two each monomial has degree at most two and therefore sums to zero on the three-bit cube. The multiplicity factor $\sum_\alpha Q_{\alpha a}Q_{\alpha j}$ is even by $\sum_\alpha q_{\alpha a}q_{\alpha j}^2=0$. Together with the factor $2$ these give a multiple of eight. The quadratic terms have a factor $4$ and even coefficient $\sum_\alpha Q_{\alpha a}Q_{\alpha j}Q_{\alpha l}$ by cubic cancellation. All higher terms are divisible by eight. Hence $E$ is even, for every spin choice, every primitive winding and every magnetic sector. Multiplication of the clutched relative returns gives one for the prescribed sequence of windings.

The second change of connection, Lemma~\ref{abel:branch-returns} and
\eqref{abel:first-cylinder} give $\lim_{h\to0}\TT_R(F_h\gamma)=1$.
The finite identity for the prescribed strips thus gives
\[
 \exp\!\left(i\oint_\gamma\LL\right)
 =\lim_{N\to\infty}\exp\!\left(i\oint_\gamma\sum_{n<N}B_n\right)
 =\lim_{N\to\infty}\frac{\TT_R(\gamma)}{\TT_R(F_{3^{-N}}\gamma)}
 =\TT_R(\gamma).
\]
The first equality uses \eqref{abel:strip-bound} on the fixed physical
loop. The raw Kato twist of that loop may be complex. Inversion evaluates the covariant return on each canonical terminal winding.
Consequently the fixed directional current satisfies all three
requirements of Definition~\ref{def:current}. The physical cutoff and
locality exponent were chosen before the loop. The depth needed to enter
the comparison-cylinder estimates may depend on it.
Proposition~\ref{prop:reconstruction} supplies the measure and its
componentwise phase freedom for this current.

In determinant-connection language, the connection with holonomy
$\TT_R(\gamma)\exp(-i\oint_\gamma\LL)$ is the relative Kato connection
plus $i\LL$. Its trivial holonomy is the equality just proved.
For a pure torus one may alternatively start from a local gauge-invariant
primitive $\ell$ of the curvature with the Ward contraction and average it with its pullback
under full inversion. That construction uses the invariant connection
with the averaged one-form to compute the holonomies on the toron
generators (flat fields with constant, mutually commuting links). Here inversion acts on the canonical \emph{Kato} transport
at the auxiliary endpoint. The one-form on the physical links throughout
the proof is \eqref{eq:direct}, with its original order, frame
inheritance and slot paths.

\subsection{Self-conjugate spectra on general groups}\label{abel:real}

For $R\simeq\bar R$ the strip currents vanish exactly, as in Section~\ref{sec:real}, and the twist is a sign. Complex irreducibles paired with their conjugates and irreducibles of real type give quaternionic occupied spaces and unit determinant return; the sign comes from the pseudoreal summands $V$, of quaternionic rank $r_{\HH}$. Choose a reduction of the clutched history as in Lemma~\ref{abel:wedge}. On the wedge the associated quaternionic bundles satisfy $V(P)\oplus\underline{\HH}^{r_{\HH}}\simeq V(P_I)\oplus V(P_T)$, where $P_I$ and $P_T$ are pulled back along the two collapse maps. The isomorphism is the identity on the root arm and the interchange of the two blocks on the torus arm, joined near the base point in the connected group $\Sp(2r_{\HH})$. On this fixed stabilized bundle the fine samplings of the two connections are joined by quaternionic connections whose sampled Wilson operators are gapped at sufficiently fine mesh, so their relative real signs agree, including the time clutching. On the torus branch the weights pair as $(q,-q)$ and admit a real colour structure, so its sign is $+1$. On the root branch Lemma~\ref{lem:split-quat} gives $\prod_i(-1)^{T_i(R)w_1(\gamma;i)}$, with $w_1(\gamma;i)$ the doublet numbers of the chosen root bundles. The individual numbers can change with the choice of reduction, for example by changing the central gluing of a lifted unit instanton, but the weighted product equals the physical twist for every choice. This proves Theorem~\ref{thm:real} for every compact connected $G$; in particular the zero current is admissible when every $T_i(R)$ is even.

\section{Necessity}\label{sec:necessity}

We prove (c)$\Rightarrow$(a) of Theorem~\ref{thm:main} for every compact connected $G$; the adaptations for groups that are not simply connected follow the two proofs. Both tests below use sufficiently fine lattice transcripts of fixed smooth bundles on cubic tori, extended to arbitrary large periods by inserting slices. A volume-independent cutoff therefore puts them in $\Acal_\epsilon$ once every period is large enough. The tests need no locality of the current and no continuum limit of an unknown current: they show that no smooth gauge-invariant measure exists on the components they meet.

\begin{proposition}[Necessity]\label{prop:necessity}
Let $G$, $\rho$ and $R$ be as in Theorem~\ref{thm:main} and fix any $\epsilon>0$. There is an integer $N$ such that the following holds on every periodic torus with $L_\mu\ge N$ for all $\mu$, whatever the ratios of the periods. In each case below, one field serves for all sixteen choices of fermion boundary signs, and the kernel $H_R$ is invertible at that field for each of them.
\begin{enumerate}[label=(\roman*)]
\item If $\tr_R(dR(X)^3)\ne0$ for some $X\in\mathfrak g$, then $\Acal_\epsilon$ contains a field at which the Ward identity \eqref{eq:ward} has no solution, for any current.
\item If $T_i(R)$ is odd for some $i$, then $\Acal_\epsilon$ contains a field whose stabilizer acts by $-1$ on the relative determinant line, so that no gauge-equivariant nonzero section exists. In particular, a closed gauge-orbit loop through it has twist $-1$, while the Ward identity forces the Wilson phase of any current along it to be $+1$.
\end{enumerate}
\end{proposition}

A smooth gauge-invariant measure on a component defines a measure term whose gauge variation is the anomaly, that is, a current satisfying \eqref{eq:ward} \cite[\S\S4--5, (4.4), (5.4)]{LuscherNA}. Hence the proposition proves (c)$\Rightarrow$(a).

\begin{proof}[Proof of (i): two units of magnetic flux]
Conjugate into a maximal torus. The cubic $\tr_R(dR(X)^3)$ is a homogeneous polynomial on the torus Lie algebra. If it vanished on the lattice of generators of circle homomorphisms it would vanish identically. Hence there is an integral $X$ such that $dR(X)$ has eigenvalues $iq$, $q\in\ZZ$, with multiplicities $m_q$ and $\sum_qm_qq^3\ne0$.

On the unit four-torus take the circle bundle with curvature $2\pi i\,\omega$, $\omega=dx_1\wedge dx_2+dx_3\wedge dx_4$, embedded in $G$ by $X$. On the mesh $a=1/L$ the exact transports are lattice links, and every plaquette in the $12$ or $34$ planes has circle angle $\pm2\pi/L^2$, the others being trivial. For large $L$ the faithful defect is below $\epsilon$ and every represented defect is below $1/60$, so the HJL bound gives a gap. The constant generator $X$ stabilizes every link, so its covariant difference vanishes. Pair the Ward identity with $X$ and sum over sites. By summation by parts the left side vanishes for any current. On the right the $\gamma_5$ term has zero spin trace, which leaves $\tfrac i2\Tr(dR(X)\sgn H)$.

Decompose $R$ into charge-$q$ lines $L^q$. Adams's index theorem for exact transcripts of smooth connections \cite[(16)--(18)]{AdamsIndex}, applied to the determinant-one pair $L^q\oplus L^{-q}$, gives total index $2q^2$ on every sufficiently fine mesh of the dyadic sequence $L=2^k$. An antiunitary built from $\gamma_2\gamma_4$ and complex conjugation intertwines the charge-$q$ and charge-$(-q)$ Wilson kernels, so the two indices coincide and $\nu_q=s\,q^2$, with a sign $s$ fixed by orientation conventions and common to all $q$. Since $-\tfrac12\Tr\sgn H=\nu$ on each block, the integrated Ward identity reads
\[
 0=\tfrac i2\sum_qm_q(iq)(-2\nu_q)=s\sum_qm_qq^3,
\]
a contradiction. Changing boundary signs by flat seam phases changes no plaquette and preserves the gap and the integer ranks.
\end{proof}

\begin{proof}[Proof of (ii): an instanton and its stabilizer]
Fix a long-root subgroup $I_i\simeq\SU(2)$ and set the other factors to the identity. Choose a smooth connection on the $I_i$-bundle of charge one over the unit four-torus. Its exact transports on a sufficiently fine mesh are admissible, and Adams's theorem gives the index $\nu_j=s\,T(j)$ on each isospin-$j$ block of $R|_{I_i}=\bigoplus_jm_jV_j$. The element $-1\in I_i$ commutes with all links, which are $I_i$-valued, and acts on $V_j$ by $(-1)^{2j}$. On the relative line $\det\im P\otimes(\det\im P_+)^*$ it therefore acts by $\prod_j(-1)^{2j\,m_j\nu_j}=(-1)^{T_i(R)}$, since integer isospins have even $T(j)$. A nonzero gauge-equivariant section at this field must be fixed by its stabilizer, which is impossible when $T_i(R)$ is odd. This holds also in sectors with zero modes.

For the loop formulation, set $g_t=\exp(\pi it\sigma_3)$, $0\le t\le1$, acting identically at every site. The path $U(t)=g_tUg_t^{-1}$ is admissible and closes, since $g_1=-1$ stabilizes $U$. With $S_t=R(g_t)$ and $B=S_t^{-1}\dot S_t$, the Kato transport satisfies $\frac d{dt}(S_t^{-1}Q)=-[P_0BP_0+(1-P_0)B(1-P_0)]S_t^{-1}Q$. Since the field is $I_i$-valued, $P_0$ is block diagonal in the decomposition $R|_{I_i}=\bigoplus_jm_jV_j$; write $P_{0,j}$ for its block on $m_jV_j$. Hence the return determinant on $\im P_0$ is $\prod_j(-1)^{2j\operatorname{rank}P_{0,j}}\exp[-\Tr(P_0B)]$. An antiunitary commuting with $P_0$ and $B$ shows that $\Tr(P_0B)$ is real; it is also purely imaginary, so it vanishes. The twist is thus $(-1)^{T_i(R)}$. By the same antiunitary the site anomaly paired with the root generator vanishes, so by summation by parts the Ward identity forces the current's contraction along $U(t)$ to vanish, and the Wilson phase is $+1$.
\end{proof}

\paragraph{General compact connected groups.}\label{abel:necessity}

Both stabilizer tests apply when $G$ is not simply connected.
For the cubic, choose a maximal torus of the physical group $G$. Every
element of $\mathfrak g$ is conjugate into its Lie algebra, and a polynomial
vanishing on its full cocharacter lattice vanishes identically, by
successive one-variable interpolation. Thus a failed cubic, including a
purely mixed one, gives an integral circle of $G$ with
$\sum_q m_q q^3\ne0$. Take unit flux in each of the $12$ and $34$ planes.
Adams's theorem on the determinant-one pair $L^q\oplus L^{-q}$ and charge
conjugacy give the two indices $\nu_q=\nu_{-q}=\pm q^2$ on sufficiently fine
dyadic transcripts, with one choice of orientation throughout
\cite[(16)--(18)]{AdamsIndex}. The constant circle stabilizes the field and
acts on the relative determinant line with weight $\pm\sum_q m_q q^3$.
Its nontrivial action precludes an equivariant measure. The plaquette
defect tends to zero for any fixed faithful representation.
The flux--index formula for a general principal-angle abelian
field is derived in Appendix~\ref{supp:general-flux}.

The kernel of an individual long-root homomorphism is trivial or is
$\{1,-1\}$. In the latter case all isospins $j$ are integral and
$T(j)=4\sum_{m=1}^j m^2$ is even. An odd $T_i(R)$ therefore singles out
an embedded root $\SU(2)$, whether or not the whole product embeds. On a
unit-instanton transcript for this subgroup, the same Adams indices as in
Proposition~\ref{prop:necessity} make its central element act by
$(-1)^{T_i(R)}=-1$ on the relative line. The element need only stabilize
this field. Both tests work for any proposed positive cutoff on sufficiently
fine dyadic cubic transcripts, and the gapped deformation of flat seam phases
allows every boundary sign. The slice insertion below gives witnesses on all sufficiently large
rectangles. This proves (c)$\Rightarrow$(a) for every compact connected $G$.

\paragraph{All sufficiently large tori.} Adams's theorem is stated for a nested sequence of cubic meshes \cite{AdamsIndex}, so the proofs above give the obstructing field on the tori $L^4$, $L=2^k$, for all sufficiently large $k$. Every torus with $\min_\mu L_\mu\ge2^k$ is reached by inserting slices. Duplicate the slice $x_\mu=0$ after the last slice in direction $\mu$, give the new transverse links their values on the copied slice, and give the new links in direction $\mu$ the identity. Every plaquette of the enlarged field is a plaquette of the old field or trivial, so the field stays in $\Acal_\epsilon$ and keeps the gap given by the HJL bound, and the gauge transformation that agrees on duplicated sites stabilizes it. On the old sites plus the new slice, the shift in direction $\mu$ is $(T_\mu\oplus1)P$, where $P$ exchanges the new slice with the slice $x_\mu=0$. A unitary path from $P$ to the identity on these two slices commutes with the transverse shifts and with the stabilizer, and keeps the commutator bound of the shifts. The gap estimate in the form used for Lemma~\ref{lem:split} then gives a continuous family of occupied projectors commuting with the stabilizer, so its character on the relative line is constant along the path. At the end the new slice is decoupled, and on it the occupied and reference characters agree. Hence each insertion preserves the cutoff and the character of every stabilizing element, in particular of $-1\in I_i$ in (ii) and of $\exp(tX)$ in (i), whose derivative at $t=0$ is the integrated anomaly. The boundary signs are then set by flat seam phases, so one field serves for all of them.

For jointly charged matter of a product group both tests use the full restricted multiplicities. Every irreducible is an external tensor product, so each restricted weight is counted $\prod_{l\ne i}\dim R_l$ times. For semisimple $G$, traces involving a generator of a factor that occurs only once vanish, so a nonzero cubic tensor is detected by the cubic restricted to some simple factor. With abelian factors this fails: a purely mixed cubic coefficient can be nonzero while the cubic restricted to every factor vanishes. The cubic test then uses an integral cocharacter of $G$, as in the paragraph on general compact connected groups above.

\begin{remark}
B\"ar and Campos detect the doublet anomaly on a different, vacuum-sector loop, by comparing the classical behaviour of the current with the twist \cite[\S4.4]{BC}. Adams established a finite-spacing obstruction for a nonvanishing cubic anomaly on fine transcripts of smooth families \cite{Adams00}. The stabilizer argument above is exact at finite spacing. It is a refinement of the centre-curve argument for pseudoreal spectra, in which a constant gauge rotation ending at a central element is used. The converse in Theorem~\ref{thm:main} is witnessed on sufficiently large lattices for every fixed cutoff. It does not assert an obstruction on the vacuum component alone, or on a prescribed coarse lattice.
\end{remark}

\section{Relation to Craig's construction}\label{sec:craig}

\subsection{Craig's theorem}

Craig's Theorem~4.1 constructs, for $\SU(5)$ with left-handed $\mathbf{10}\oplus\bar{\mathbf5}$, a smooth gauge-covariant current on $\Acal_\epsilon$ satisfying the Ward identity, all-order exponential locality and full integrability, and hence L\"uscher's measure \cite[Thm.~4.1]{Craig}. His Proposition~11.1 extends this to a finite representation $R$ of $\SU(N)$ under two conditions:
\begin{enumerate}[label=(C\arabic*)]
\item the cubic anomaly cancels, $\tr_R X\{Y,Z\}=0$ \cite[(11.1)]{Craig};
\item under the $\SU(2)$ acting on two colours, $R|_{\SU(2)}=\bigoplus_jm_jV_j$ with $m_j$ even for every half-integer $j$ \cite[(11.2)]{Craig}.
\end{enumerate}
Restriction along homomorphisms \cite[\S\S10 and 11.3]{Craig} yields the Standard Model in its four global forms and further theories. Craig states that (C2) is not claimed to be necessary \cite[\S11.1]{Craig}.

His proof has four parts:
\begin{itemize}
\item A smooth connection is reconstructed from the links and sampled on auxiliary lattices of spacing $3^{-n}$, all four directions being refined at once.
\item Coarse and fine Wilson operators are compared along gapped affine strips. The resulting real one-forms $B_n$ sum to the current.
\item Locality uses an exact colour-trace identity, which follows from (C1) and gives $h^8$ per trace and $h^4$ per level after the site sum \cite[(7.4)--(7.5), App.~C]{Craig}.
\item Integrability on noncontractible loops uses an auxiliary connection under which the charged fermions occur in conjugate pairs; for $\SU(5)$ this is an $\SU(3)$-connection with $(\mathbf{10}\oplus\bar{\mathbf5})|_{\SU(3)}=2\cdot\mathbf3\oplus2\cdot\bar{\mathbf3}\oplus3\cdot\mathbf1$ \cite[(9.3)]{Craig}. The pairing gives an antiunitary $J$ with $J^2=-1$ that commutes with the projectors, so the auxiliary return determinant is one \cite[(9.14)--(9.15)]{Craig}. For general $R$ the pairing of two copies of a half-integer isospin \cite[(11.4)]{Craig} is exactly where (C2) is used.
\end{itemize}
The corrections between the physical and auxiliary connections are $O(h^2)$ and $O(h^4)$ \cite[Lemma~9.1]{Craig}.

\subsection{What is kept and what is replaced}

Table~\ref{tab:craig} compares the two constructions step by step.

\begin{table}[htbp]\centering\small
\caption{Comparison with Craig's construction \cite{Craig}.}\label{tab:craig}
\begin{tabular}{@{}L{0.19\textwidth}L{0.37\textwidth}L{0.37\textwidth}@{}}\toprule
Step & Craig, Thm.~4.1 and Prop.~11.1 & This paper\\\midrule
Representation in which the current is built & an $\SU(N)$ multiplet; other theories by restriction & the target representation $R$ of $G$ itself (Section~\ref{sec:current})\\
Refinement & four directions at once, $81$ children per site & one direction at a time, with a slot rotation (Lemma~\ref{lem:split})\\
Local cancellation & colour-trace identity from (C1) & ordered-trace lemma (Lemma~\ref{lem:ordered}) and, with abelian factors, reflection at the marked link (Section~\ref{abel:local}); rate bound set by $\delta(R)$ (Appendix~\ref{sec:rate})\\
Global step & auxiliary $\SU(3)$ or two-colour pairing, requires (C2) & reduction of the history bundle to long-root $\SU(2)$s and, with flux, a torus; requires $T_i(R)$ even (Sections~\ref{sec:root}, \ref{sec:transfer}, \ref{abel:separation})\\
Corrections at the auxiliary end & $O(h^2)$ curvature, $O(h^4)$ site moment & same structure, in the target representation (Lemma~\ref{lem:unwind}); exponentially small separation error (Section~\ref{abel:separation})\\
Gap estimate, reconstruction & HJL; L\"uscher & HJL extended to slot rotations; L\"uscher\\
Scope & $\SU(N)$ with (C1), (C2) and their restrictions & all compact connected $G$, all $R$ anomaly-free on flat tori, and pullbacks\\
\bottomrule\end{tabular}
\end{table}

The construction thus retains Craig's central idea: comparing chiral projectors across refinements and telescoping the comparisons into a current. Its key steps, however, are independent of the representation. Locality uses only the cancellation of the cubic anomaly, through the ordered-trace lemma, and the global step reduces the five-dimensional history to long-root $\SU(2)$ subgroups, together with a torus that carries any magnetic flux, where the only possible obstruction is Witten's anomaly. The current is therefore built directly in the target representation, and the theorem becomes a statement about anomalies rather than about particular multiplets: it needs neither an even-multiplicity condition nor a special-unitary parent.

\subsection{The even-multiplicity condition}

Condition (C2) makes the auxiliary antiunitary quaternionic. Without it, the auxiliary return in Craig's argument is not forced to be one. In our construction the corresponding sign is computed by Theorem~\ref{thm:real}: on the long-root $\SU(2)$ it equals $(-1)^{T(R)\,w_1}$, which is trivial for every loop if and only if the Dynkin index $T(R)$ is even, i.e.\ if and only if $\sum_{j\in\ZZ+1/2}m_j\binom{2j+2}{3}$ is even. This condition is strictly weaker than (C2). For $\SU(N)$, $N\ge3$, it is implied by (C1):

\begin{lemma}\label{lem:TA}
For every finite representation $R$ of $\SU(N)$, $N\ge3$, the Dynkin index $T(R)$ on the two-colour $\SU(2)$ and the cubic index $A(R)$, defined by $\tr_RX^3=A(R)\tr_FX^3$, satisfy $T(R)\equiv A(R)\pmod2$.
\end{lemma}
\begin{proof}
Both indices are additive and satisfy the same product rule, $T(X\otimes Y)=\dim Y\,T(X)+\dim X\,T(Y)$ and likewise for $A$. The exterior powers $E_k=\Lambda^kF$, $1\le k<N$, generate the representation ring. For them $A(E_k)=\binom{N-3}{k-1}-\binom{N-3}{k-2}$, while $E_k$ restricts to doublets and singlets with $T(E_k)=\binom{N-2}{k-1}$ doublets. Pascal's identity gives $T(E_k)\equiv A(E_k)\pmod 2$.
\end{proof}

\begin{corollary}[Special unitary groups]\label{cor:su}
For $\SU(N)$, $N\ge3$, every spectrum with vanishing cubic trace admits a smooth, gauge-invariant, local overlap measure. No condition on the multiplicities of isospins under a two-colour $\SU(2)$ is needed; for example $\mathbf{10}\oplus27\,\bar{\mathbf3}$ of $\SU(3)$ is covered.
\end{corollary}

For example, Craig's own example of a spectrum failing (C2), $\mathbf{10}\oplus27\,\bar{\mathbf3}$ of $\SU(3)$ \cite[\S11.3]{Craig}, restricts to $V_{3/2}\oplus V_1\oplus28\,V_{1/2}\oplus28\,V_0$. It has $m_{3/2}=1$ odd, but $T=10+4+28=42$ is even, and Corollary~\ref{cor:su} applies.

\subsection{Why restriction is not enough}\label{sec:twelve}

One might try to obtain further spectra from Craig's theorem by restriction and by subtracting measured real representations. For $\Spin(10)$ this route has an intrinsic limitation.

\begin{proposition}[Twelve-fold obstruction]\label{prop:twelve}
Consider the additive subgroup of the representation ring of $\Spin(10)$ generated by restrictions of cubic-anomaly-free $\SU(n)$ multiplets along arbitrary homomorphisms, $n\ge3$, together with real representations. Its intersection with the multiples of a half-spin representation $S$ is exactly $12\ZZ\,S$.
\end{proposition}
\begin{proof}
For a virtual character define $q(V)=2[x_1x_2x_3x_4x_5]\chi_V(e^x)=2\sum_\nu m_\nu\prod_i\nu_i$. Weights with all coordinates nonzero form orbits of size 16 under even sign changes, on which the product is constant, so $q$ is integer-valued, with $q(S)=1$ for one chirality and $q=0$ for real representations. Odd terms of degrees one and three vanish in every character of $\Spin(10)$, so $q(X\otimes Y)=\dim Y\,q(X)+\dim X\,q(Y)$. For a homomorphism $\phi:\Spin(10)\to\SU(N)$ with $V=\phi^*F$, the exterior-power generating function gives $q(\phi^*E_k)=b_{5,k}(N)\,q(V)$ and $A(E_k)=b_{3,k}(N)$, where $b_{s,k}(N)=[t^k](1+t)^N\sum_{l\ge1}(-1)^{l-1}l^{s-1}t^l$. Since $12\mid l^4-l^2$ for every integer $l$, $b_{5,k}\equiv b_{3,k}\pmod{12}$. Additivity and the product rule extend $q(\phi^*R)\equiv A(R)\,q(V)\pmod{12}$ to every parent $R$, so $q$ vanishes modulo $12$ on the subgroup. Conversely, if $F$ restricts to the other half-spin representation $S^*$ (for which $q(S^*)=-1$), the $\SU(16)$ multiplet $\Lambda^2F\oplus12F^*$ restricts to $\mathbf{120}\oplus12S$, with $\mathbf{120}=\Lambda^3\CC^{10}$ real \cite{Yamatsu}; if $F$ restricts to $S$ it gives $\mathbf{120}\oplus12S^*$.
\end{proof}

At the level of currents the obstruction appears as a phase ambiguity. Dividing the restricted parent current by twelve gives the correct divergence and curvature for one $\mathbf{16}$, but its holonomy is determined by the parent only up to a twelfth root of unity. A flat character with $\chi^{12}=1$ can be nontrivial, as a rank-one example in Appendix~\ref{app:parent} shows; that section also resolves this ambiguity by comparing real periods before exponentiation. The direct construction of Section~\ref{sec:direct} avoids it altogether. The parent route of Appendix~\ref{app:parent} is, moreover, restricted to simply connected $G$ and conditional on Craig's analytic estimates.
\section{Examples}\label{sec:examples}

\subsection{One \texorpdfstring{$\mathbf{16}$}{16} of \texorpdfstring{$\Spin(10)$}{Spin(10)}}\label{sec:spin10}

The $\mathbf{16}$ contains one generation of the Standard Model together with a right-handed neutrino, and is the matter content of the $\Spin(10)$ grand unified theory. A single $\mathbf{16}$ is anomaly-free. The Weyl group of $D_5$ admits no cubic invariant, since even sign changes force an odd invariant monomial to contain all five coordinates. Moreover $\Omega^{\rm Spin}_5(B\Spin(10))=0$ \cite[\S3.6.3]{GEM}. On a long-root $\SU(2)$, generated by a root $e_1-e_2$, the sixteen weights $(\pm\tfrac12,\ldots,\pm\tfrac12)$ of fixed parity give four doublets and eight singlets, so $T=4$.

A gauge-invariant measure for this spectrum, built with 't~Hooft vertices, was proposed in \cite{Kikukawa}, with the locality of its gauge-field dependence left open. Theorem~\ref{thm:main} shows that a local measure exists; it does not decide the locality of that measure. By Proposition~\ref{prop:twelve}, restrictions of the multiplets covered by Craig's Proposition~11.1, combined with real representations, cannot reach a single $\mathbf{16}$; Theorem~\ref{thm:main} gives its measure directly.

For the direct construction, the two chiral colour modules $S^\pm$ of the ten-dimensional Clifford algebra satisfy, for $k<5$ and any ordered list of Lie generators,
\[
 \tr_{S^+}(X_1\cdots X_k)-\tr_{S^-}(X_1\cdots X_k)=\Tr_{32}(\Gamma_*X_1\cdots X_k)=0 .
\]
Each represented $X_i$ is a sum of bivectors. A product of fewer than five factors has no term containing all ten Clifford indices, and only such a term can have a nonzero trace after multiplication by the colour chirality $\Gamma_*$. This is a direct check of Lemma~\ref{lem:ordered}. On the Cartan circle that rotates each of the five vector planes, the half-spin charges are $5,1,-3$ with multiplicities $1,10,5$; their linear and cubic sums vanish and their fifth-power sum is $1920$. Hence $d=5$.

\begin{corollary}[One $\mathbf{16}$ of $\Spin(10)$]\label{cor:spin10}
A single left-handed Weyl fermion in the half-spin representation $\mathbf{16}$ of $\Spin(10)$ admits a smooth, gauge-invariant, local overlap measure on every component of the admissible fields, for all lattice periods and boundary signs. An explicit sufficient plaquette bound is
\[
 \max_p\|1-S(U_p)\|_{\rm op}<10^{-11},
\]
where $S:\Spin(10)\to U(16)$ is the half-spin representation (Appendix~\ref{supp:spin10}). A complete refinement round of its current (Section~\ref{sec:current}) is $O(h^6)$ in the norm \eqref{eq:local} (Proposition~\ref{prop:round-upper}).
\end{corollary}

Corollary~\ref{cor:spin10} gives an explicit plaquette bound. The bound $10^{-11}$ is far from optimal and far smaller than what simulations would use. It is included to show that the cutoff in Theorem~\ref{thm:main}, which is only shown to exist in general, can be made explicit. The same bound also suffices for the symmetric current \eqref{eq:Lsym}: it gives $\vartheta<3.24\cdot10^{-4}$ for the curvature bound of Lemma~\ref{lem:split}, which satisfies the hypotheses (D1) and (D2) of Proposition~\ref{prop:symmetric}.

The proof of Corollary~\ref{cor:spin10}, which makes the general estimates quantitative for this representation, is given in Appendix~\ref{supp:spin10}.

\subsection{One \texorpdfstring{$\mathbf{27}$}{27} of \texorpdfstring{$E_6$}{E6}}\label{sec:e6worked}

\begin{corollary}[One $\mathbf{27}$ of $E_6$]\label{cor:e6}
A single left-handed Weyl fermion in the $\mathbf{27}$ of compact simply connected $E_6$ admits a smooth, gauge-invariant, local overlap measure for a sufficiently small plaquette bound.
\end{corollary}

Take \(V=\mathbf{27}\) of simply connected \(E_6\). The ordinary-spin bordism group \(\Omega^{\rm Spin}_5(BE_6)\) vanishes \cite[\S3.7, (3.72)]{GEM}. For the local anomaly one can see the cancellation on all six Cartan generators at once. Under \((\SU(6)\times\SU(2))/\mathbb Z_2\) one has \(V=(\Lambda^2\mathbf6,\mathbf1)\oplus(\bar{\mathbf6},\mathbf2)\) \cite[Thm.~3.11.4 and its proof]{Yokota}. At a Cartan element with defining eigenvalues \(ix_i\), \(\sum_i x_i=0\), and \(\pm i y\), the two blocks have charges \(x_i+x_j\) for \(i<j\) and \(-x_i\pm y\). Their cubic sums are
\[
 \sum_{i<j}(x_i+x_j)^3
 =5\sum_i x_i^3+3\sum_{i\ne j}x_i^2x_j=2\sum_i x_i^3,
 \qquad
 \sum_{i,\pm}(-x_i\pm y)^3=-2\sum_i x_i^3.
\]
Every Lie-algebra element is conjugate to this Cartan. By Lemma~\ref{lem:ordered} the diagonal cancellation gives \(\Delta_k=0\) for every ordered word through degree four. The fifth-order difference survives. For \(x=(1,1,1,1,1,-5)\), \(y=0\), the charges \(2,-4,-1,5\) have multiplicities \(10,5,10,2\) and fifth-power sum \(1440\). Thus this complex colour supplies the four background factors in the direct strip form by cancellation of low orders alone. It has $d=5$ in \eqref{eq:character-degree}.

For the phase, reduce the exact-edge \(E_6\) history itself to \(F_4\) using the cell structure of the compact symmetric space $E_6/F_4$, which has cells only in dimensions $0,9,17,26$ \cite[Thm.~1.1 and the cell display after (1.12)]{Conlon}, so that a section over the five-dimensional history exists. The real Albert algebra gives a real form of \(V|_{F_4}=\mathbf1\oplus\mathbf{26}\), the identity and traceless parts. A full \(F_4\) connection preserves this real form around the time circle. Spin conjugation times this real colour structure squares to \(-1\), so both covariant return determinants equal \(+1\). In the inherited frames the ordinary fine twist is \(\exp[-i(C_h+\mathcal M_h)]\) by \eqref{eq:unwind}. Here \(C_h\) is the integrated curvature from the reconstructed connection to the reduced one, and \(\mathcal M_h\) is the relative temporal site moment at the upper end. Proposition~\ref{prop:locality} bounds them by \(O_\gamma(h^2)\) and \(O_\gamma(h^4)\) directly in the \(27\). The fine twist tends to one, and the strip telescope gives the physical single-copy phase. This calculation uses one cylinder. The long-root reduction of Section~\ref{sec:transfer} gives an alternative proof; the $F_4$ route is recorded because it uses a single real structure.

\subsection{The Standard Model and circle spectra}\label{abel:examples}

\begin{corollary}[Pullback and non-simply-connected groups]\label{cor:pullback}
Let $\psi:H\to G$ be a homomorphism of compact Lie groups with $G$ as in Theorem~\ref{thm:main} and $R$ anomaly-free on flat tori. Then $R\circ\psi$ admits a measure on the lattice fields $U$ of $H$ for which $\psi(U)\in\Acal_{\epsilon_{G,R,\rho}}$. In particular this applies to the four global forms $[\SU(3)\times\SU(2)\times U(1)]/\Gamma$, $\Gamma\in\{1,\ZZ_2,\ZZ_3,\ZZ_6\}$, of the Standard Model gauge group with any number of generations, through $\SU(5)$ or $\Spin(10)$.
\end{corollary}
Theorem~\ref{thm:main} gives an intrinsic criterion for these groups, with the plaquette bound in a faithful representation of the physical group; Corollary~\ref{cor:pullback} gives the measure on the possibly smaller domain of fields whose image is admissible.

\paragraph{One Standard Model generation.}
Write $G_n=(\SU(3)\times\SU(2)\times U(1))/\langle c^{6/n}\rangle$,
where $c=(e^{2\pi i/3}1_3,-1_2,e^{\pi i/3})$ and $n=1,2,3,6$.
In units $q=6Y$ the left-handed multiplets are
\[
 (\mathbf3,\mathbf2)_1\oplus(\bar{\mathbf3},\mathbf1)_{-4}
 \oplus(\bar{\mathbf3},\mathbf1)_2\oplus(\mathbf1,\mathbf2)_{-3}
 \oplus(\mathbf1,\mathbf1)_6 .
\]
For colour triality $a$ and weak centre parity $w$, each row satisfies
$2a+3w+q=0\bmod 6$ and hence descends to every $G_n$. The colour
cubic and the two mixed anomalies are proportional to $2-1-1$, $2-4+2$
and $3-3$. The hypercharge cubic is $6-192+24-54+216=0$, the linear
(gauge--gravitational) trace is $6-12+6-6+6=0$, and both
long-root indices are four. The theorem therefore gives the measure
directly in each physical group, including histories with primary flux
that does not lift to the covering product. With the matched reconstruction
and slot paths specified in Appendix~\ref{supp:general-matching}, this
direct measure agrees with the restriction of the $\SU(5)$ measure up to
one constant phase per component.

Kikukawa and Nakayama established the local electroweak anomaly
cancellation at finite spacing \cite[(4.1)--(4.10)]{KikukawaNakayama},
and Kikukawa, Nakayama and Suzuki proved the integrability condition
for non-gauge loops on classical $\SU(2)$ instanton backgrounds \cite{KikukawaNakayamaSuzuki}.
At zero hypercharge flux Kadoh and Kikukawa constructed the electroweak
measure in all weak sectors on sufficiently large periodic cubes
\cite{KadohKikukawa,KadohKikukawaPoS}; the erratum listed with
\cite{KadohKikukawa} completes the proof of global integrability for non-gauge ($U(1)$ Wilson-line) loops, and the main result is unchanged. All-sector existence for the
physical electroweak family, with the quark colour multiplicities retained,
also follows from Craig's Theorem~4.1 by restriction along
$(g,z)\mapsto\operatorname{diag}(z^{-2}1_3,z^3g)$, $\SU(2)\times U(1)\to\SU(5)$, on fields whose image in $\SU(5)$ is admissible, including sectors with nonzero hypercharge flux; this is our observation.

\paragraph{A circle spectrum without a simply connected parent.}
L\"uscher's $8(+1)\oplus(-2)$ has zero cubic and linear trace six
\cite[(2.14)]{LuscherU1}.
A determinant character has zero differential
on a semisimple Lie algebra, so this spectrum cannot be the restriction of
a spectrum of a compact connected simply connected group, even after
adjoining vector-like pairs. Its direct current satisfies \eqref{eq:loop}
on every admissible flat torus. Its continuum anomaly on other spin manifolds is
given in Section~\ref{sec:continuum}.
The same determinant test gives a second nonrestriction example:
$27(+1)\oplus(-3)$ has cubic $27-27=0$ and linear trace $24$.

\begin{corollary}[Circle spectra without L\"uscher's multiplicity condition]\label{cor:circle-multiplicity}\label{abel:multiplicity}
At kernel mass one, every $U(1)^k$ spectrum with vanishing cubic admits an admissible measure current on every component of $\Acal_\epsilon$, for all rectangular periods and boundary signs; no condition on the multiplicities of odd charges is needed. For example, the charges $(3,4,5,-6)$ have $27+64+125-216=0$, with a single occurrence each of $|q|=3$ and $|q|=5$.
\end{corollary}
This is Theorem~\ref{thm:main} for a torus, where condition (b) is empty.

\begin{remark}[L\"uscher's multiplicity condition]
L\"uscher's all-sector abelian reconstruction assumes even multiplicity at
each odd absolute charge, in addition to the vanishing cubic
\cite[(5.1), Theorems~5.1 and~5.4]{LuscherU1}; L\"uscher notes that it is not clear whether this condition reflects a fundamental limitation in finite volume or a technical difficulty. The abelian construction
of Kadoh and Kikukawa retains this hypothesis
\cite[Section~2.4]{KadohKikukawaU1}.
L\"uscher's Theorem~5.1 also imposes axial-vector covariance as an additional hypothesis
on its input current. Conditional on Craig's Theorem~4.1, L\"uscher's theorems already give a measure for such spectra on sufficiently large periodic cubes: adding suitable restricted $\SU(5)$ generations makes every odd multiplicity even, L\"uscher's Theorem~5.4 applies to the sum, and the added generations are divided out again (Appendix~\ref{supp:general-multiplicity}). Theorem~\ref{thm:main} gives the measure directly, without Craig's theorem, on all rectangular tori and for all boundary signs, with one volume-independent cutoff. A winding calculation for the charges $(3,4,5,-6)$ is also given in Appendix~\ref{supp:general-winding}.
\end{remark}

\subsection{Further checks}\label{sec:checks}

\emph{One $\SU(2)$ doublet.} The local traces vanish but $T=1$. Proposition~\ref{prop:necessity}(ii) shows that no measure exists on the charge-one component. On the admissible vacuum-sector loop of B\"ar and Campos the twist equals $-1$ on sufficiently fine lattices \cite[\S\S4.3--4.4, (4.26)--(4.30)]{BC}, while zero current gives $+1$. Two doublets admit the exchanging real structure, and their twists multiply to one. More generally, for $A\oplus\bar A$ the same real colour construction gives the vector-like measure directly. On sectors without zero modes one may pair phases to obtain the usual squared modulus of the Weyl determinant.

\emph{One isospin-$\frac32$ multiplet of $\SU(2)$.} It is anomaly-free on ordinary spin manifolds ($T=10$) and outside Craig's class, since it is a single half-integer isospin. It is the standard example of the anomaly of Wang, Wen and Witten, which appears when the theory is formulated without a choice of spin structure, with $-1\in\SU(2)$ acting as $(-1)^F$ \cite{WWW}; on lattice tori such backgrounds reduce to ordinary spin backgrounds, and the anomaly is not visible on toroidal histories (Remark~\ref{rem:scope}). Theorem~\ref{thm:real} gives a measure with $j=0$ on every component (Remark~\ref{rem:selfdual-examples}).

\emph{One $\SU(5)$ generation.} For $N=5$ and $k=2$ the cubic index of $\Lambda^2F$ is $1$, so $\mathbf{10}\oplus\bar{\mathbf5}$ is Craig's original multiplet, with $d=5$. One $\Spin(10)$ half-spinor restricts on $\SU(5)$ to $\mathbf1\oplus\mathbf{10}\oplus\bar{\mathbf5}$, so its twist restricts to that of a generation.

\emph{Abelian limit.} Restrict the $\SU(5)$ generation to the circle with defining charges $(1,1,1,1,-4)$. Its charges with multiplicities are $6(+2)$, $4(-3)$, $4(-1)$, $1(+4)$. Their sum and the sum of their cubes vanish, and each odd absolute charge occurs with even multiplicity. Since $\|1-\phi(z)\|\le4|1-z|$ on this subgroup, the pullback satisfies L\"uscher's conditions on a fixed small abelian domain. L\"uscher's Theorem~5.4 assumes that the lattice size is large compared with the localization range of the Dirac operator, and his Theorem~5.1(b) imposes an axial-vector transformation law \cite[\S5]{LuscherU1}. We compare the two existence results only where their hypotheses overlap, and the two constructions may select different currents. Independently of this restriction, Theorem~\ref{thm:main} applies directly to every cubic-free circle spectrum at kernel mass one.
\section{Comparison with the continuum criterion}\label{sec:continuum}

This section compares Definition~\ref{def:anomalyfree} with Witten's criterion $\exp(-i\pi\eta_R)=1$ on closed five-manifolds with an ordinary spin structure \cite[\S\S2.2--2.3]{Witten26}, \cite{GEM}. For simply connected $G$ the two agree once the cubic anomaly cancels (Proposition~\ref{prop:classification}). In general the comparison is decided on torus histories.

\begin{proposition}[Visibility on torus histories]\label{prop:flat-continuum}
Let $G$ be a compact connected Lie group, $A=\pi_1(G)$ and $G_{\rm sc}$ the simply
connected cover of $[G,G]$. Write $\mathcal H_G\subset\Omega^{\Spin}_5(BG)$
for the subgroup generated by $T^4\times S^1$ with any spin structure and
any principal $G$-bundle. The obstruction $b:BG\to K(A,2)$ to lifting a
bundle to the universal cover induces the exact sequence
\begin{equation}
 0\longrightarrow\mathcal H_G\longrightarrow\Omega^{\Spin}_5(BG)
  \xrightarrow{\,b_*\,}\widetilde\Omega^{\Spin}_5(K(A,2))
  \longrightarrow0 .
 \label{eq:p1e-history}
\end{equation}
Here $\mathcal H_G=\im[\Omega^{\Spin}_5(BG_{\rm sc})\to\Omega^{\Spin}_5(BG)]$ is
generated by the long-root unit instantons times a periodic spin circle.
For $A=\ZZ^r\oplus\bigoplus_{i=1}^s\ZZ/n_i$, the quotient is
\begin{equation}
 Q_G:=\Omega^{\Spin}_5(BG)/\mathcal H_G
 \ \cong\ \bigoplus_{1\le i<j\le s}\ZZ/\gcd(n_i,n_j).
 \label{eq:p1e-quotient}
\end{equation}
For a Weyl spectrum satisfying Definition~\ref{def:anomalyfree} and
$\tr_R dR(Y)=0$ for every abelian generator, the phase
$\chi_R=\exp(-i\pi\eta_R)$ descends to a character of $Q_G$.
The unrestricted spin criterion holds precisely when that character is trivial.
\end{proposition}
\begin{proof}[Proof in Appendices~\ref{subsec:p1e-histories}--\ref{subsec:p1e-quotient}; we sketch the idea]
On $T^5$ the primary flux lifts to the integral cocharacter lattice of a
maximal torus. The history reduction of Section~\ref{abel:history} puts
this flux on a torus branch and the remaining data on long-root branches.
The torus branch has zero fifth spin bordism. Conversely, pulling a unit
instanton back along a degree-one map $T^4\to S^4$ realizes its periodic-circle
generator on a torus history. For $BG_{\rm sc}\to BG\to K(A,2)$, the relative
comparison identifies $\Omega^{\Spin}_5(BG,BG_{\rm sc})$ with the reduced group
of the base. A single cyclic factor has zero reduced fifth group. A pair
contributes its integral $\operatorname{Tor}_1$ in degree five, and smashes
of three factors start in degree six. Appendix~\ref{sec:p1e-visibility} gives the integral
calculation and explicit generators.
The local index polynomial, with $Z=F/(2\pi i)$, is
\[
 [\widehat A\,\mathrm{ch}_R]_6
 =\tfrac16\tr_R(dR(Z)^3)-\tfrac1{24}p_1(T)\tr_R dR(Z).
\]
Witten's criterion on arbitrary spin backgrounds requires both coefficients
to vanish. Once they do, $\chi_R$ is a bordism character
\cite[\S2.2]{Witten26}, \cite[(2.17)--(2.20)]{GEM}.
On the $i$th instanton generator the nonzero Dirac modes pair and the parity
of the kernel equals the four-dimensional index $T_i(R)$. The value is
therefore $(-1)^{T_i(R)}$. This determines the character on $\mathcal H_G$
and gives the stated criterion on its quotient.
\end{proof}

\begin{corollary}[Cyclic torsion]\label{cor:p1e-cyclic}
If the torsion subgroup of $\pi_1(G)$ is cyclic, a genuine Weyl spectrum,
that is, a representation of $G$ itself rather than of a covering group,
satisfies Witten's criterion on all closed spin five-manifolds if and only if
it is anomaly-free on flat tori and its linear trace vanishes.
\end{corollary}
\begin{proof}
An invariant-factor decomposition then has at most one finite factor, so
$Q_G=0$. This includes simply connected $[G,G]$, since the homotopy
sequence of $[G,G]\to G\to G/[G,G]$ then identifies $\pi_1(G)$ with the
free lattice of the quotient torus. For $PSU(n)$ the fundamental group
is $\ZZ/n$ and the linear trace vanishes. In fact the full fifth group is
zero. For $n\ge3$ the cover $\SU(n)$ already has zero fifth group
\cite[(3.25)]{GEM}. For $PSU(2)=SO(3)$ the root map factors through
$U(2)\to PU(2)=SO(3)$ and $\Omega^{\Spin}_5(BU(2))=0$
by the unitary calculation in Appendix~\ref{subsec:p1e-quotient}. The $SO(3)$ result also
follows directly from \cite[(3.56)]{GEM}. This includes bundles that do not lift.
\end{proof}

\begin{proposition}[Groups with simple Lie algebra]\label{prop:p1e-simple}\label{rem:p1e-simple}
Let $G$ be a compact connected group with simple Lie algebra. A Weyl spectrum of $G$ satisfies Witten's criterion on all closed five-manifolds with an ordinary spin structure if and only if it is anomaly-free on flat tori. Thus, for these groups, the lattice-torus condition detects every Weyl anomaly on ordinary spin backgrounds.
\end{proposition}
\begin{proof}
The Lie algebra is semisimple, so the linear trace vanishes. If the torsion of $\pi_1(G)$ is cyclic, Corollary~\ref{cor:p1e-cyclic} applies. Otherwise $G$ is an adjoint group $PSO(4k)=\Spin(4k)/(\ZZ/2)^2$, $k\ge2$, the only global forms with noncyclic fundamental group \cite[\S5.2 and \S6.1, before (6.6)--(6.7) and (6.13)]{ASTLines}, and $Q_G=\ZZ/2$. Every genuine irreducible representation of $PSO(4k)$ has real type and factors through the vector representation of some $SO(M)$, with $M\ge8$ after adding neutral summands, whose fifth spin bordism vanishes \cite[(3.68)]{GEM}. Hence every Weyl phase is $+1$ on $Q_G$ (Appendix~\ref{supp:pso}).
\end{proof}
The low-rank product $PSO(4)=SO(3)\times SO(3)$, whose Lie algebra is not simple, also has $Q_G=\ZZ/2$ and only real representations.

For $8(+1)\oplus(-2)$ the cubic vanishes but the linear trace is six; on $K3$, whose untwisted Dirac index is two, a constant gauge rotation through $\pi/12$ acts on its determinant line by $-1$, so the gravitational term separates the lattice and continuum criteria already for $U(1)$.

\begin{example}[A Weyl anomaly invisible on every lattice torus]\label{ex:p1e-trifundamental}
Let $H=\SU(2)^3/K$, where $K=\{(s_1,s_2,s_3)\in\{\pm1\}^3:s_1s_2s_3=1\}$.
A single left-handed trifundamental $V=\mathbf2\boxtimes\mathbf2\boxtimes\mathbf2$
descends to $H$. Its weights occur in opposite pairs, so both the linear and
cubic traces vanish. Each long root sees four doublets, giving indices
$(4,4,4)$. Theorem~\ref{thm:main} therefore gives a gauge-invariant overlap
measure on every admissible component of every rectangular lattice
four-torus, with one plaquette bound including the non-liftable flux sectors.

Dividing the last two factors first by their common sign identifies
$H=(\mathrm{SO}(4)\times\Sp(1))/\ZZ_2$, with the remaining diagonal
central identification. For this group and fermion, Lee, Ohmori and
Tachikawa found the entire continuum anomaly
\begin{equation}
 \exp(-i\pi\eta_V(Y,P))
  =(-1)^{\langle x\,\mathrm{Sq}^1y,[Y]\rangle},\qquad
 x=w_2(E_2),\quad y=w_2(E_3),
 \label{eq:p1e-trifund-phase}
\end{equation}
where $E_i$ is the oriented three-plane bundle of the $i$th adjoint
projection of $P$ \cite[\S4.2 and App.~B.3, (B.29)]{LOT2021}; this is their invariant $a\beta b$, written in our notation.
Every degree-two mod-two class on $T^4\times S^1$ lifts integrally,
so $\mathrm{Sq}^1y=0$ and the phase is $+1$ on every torus history.

The phase is $-1$ on a mapping torus of complex conjugation on $\mathbb{CP}^1\times\mathbb{CP}^1$ with suitable monopole bundles, and on an explicit bundle over $\mathbb{RP}^3\times T^2$; Appendices~\ref{subsec:p1e-witnesses} and~\ref{supp:trifund-mt} give both calculations. For $H\times U(1)$, five trifundamentals of charges $(1,5,-7,-8,9)$ give genuinely complex chiral matter with the same sign on a trivial circle bundle.
\end{example}

\section{Conclusions}\label{sec:discussion}

We have shown that, for every compact connected gauge group, the overlap Weyl measure exists at finite lattice spacing on rectangular lattice tori, for sufficiently smooth gauge fields, exactly when two anomalies cancel: the cubic anomaly on the whole Lie algebra and Witten's $\SU(2)$ anomaly on every long-root subgroup. Within this domain the lattice adds no obstruction of its own. The two anomalies enter in different places. The cubic anomaly controls the Ward identity of the refinement current and an upper bound on its rate of convergence, through ordered colour traces. Witten's anomaly controls integrability, through the parity of long-root Dynkin indices on the five-dimensional history; the magnetic flux of abelian factors and central quotients contributes no further sign. Because these steps do not depend on the representation, the current is built directly in the target representation. This extends Craig's recent construction \cite{Craig} to every spectrum satisfying the two anomaly-cancellation conditions; in particular, the Standard Model is treated directly in each of its global forms. A local measure also exists for a single $\mathbf{16}$ of $\Spin(10)$, a case that was previously open \cite{Kikukawa,Craig}.

On lattice tori the measure sees exactly the anomalies detected by torus histories. Compared with the continuum criterion for ordinary spin structures, it misses the mixed gauge--gravitational anomaly and, when the torsion of $\pi_1(G)$ is not cyclic, possibly further global anomalies; Proposition~\ref{prop:flat-continuum} and the decision procedure of Appendix~\ref{subsec:p1e-decision} determine whether a given spectrum carries one. The trifundamental of Example~\ref{ex:p1e-trifundamental} shows that such an anomaly is physical: on $\mathbb{CP}^1\times\mathbb{CP}^1$, complex conjugation combined with a gauge transformation defines a closed loop of backgrounds with fixed metric, and around this loop the fermion partition function changes sign (Appendices~\ref{subsec:p1e-witnesses} and~\ref{supp:trifund-mt}). In Witten's interpolated construction the fermion phase is defined through fillings of the history, and independence of the filling tests every closed spin five-manifold, even on a fixed four-torus \cite{Witten26}; the lattice measure on a torus sees only torus histories. Lattices on flat spacetimes other than tori can detect such an anomaly. Let $G_2$ be the half-turn manifold, the quotient of a rectangular three-torus by a half-turn screw motion. On the hypercubic lattice of the flat four-manifold $G_2\times S^1$, at Wilson parameter and kernel mass one, a single Weyl trifundamental of $\SU(2)^3/K$ admits no gauge-invariant overlap measure on all admissible fields: for every positive admissibility cutoff, on every sufficiently large compatible lattice some admissible field is fixed by a gauge transformation that acts by $-1$ on the relative Weyl line, for all sixteen spin structures \cite{P1Fcompanion}. The argument is the stabilizer test of Section~\ref{sec:necessity}, applied on the quotient lattice. The torus misses this anomaly because of its topology, not because the lattice cannot see it. Flat non-toroidal lattices are treated in a companion paper \cite{P1Fcompanion}. Such spaces have been used before in lower dimensions, with staggered fermions on spatial Klein bottles to diagnose crystalline parity and time-reversal anomalies \cite{SeibergZhang}, and with massive Wilson--Dirac operators on surfaces including the Klein bottle and $\mathbb{RP}^2$ to compute the Arf--Brown--Kervaire invariant \cite{ArakiFukayaOnogiYamaguchi}.

Several questions remain open. The admissible domain is small: the cutoff is only shown to exist in general, and the explicit value $10^{-11}$ for $\Spin(10)$ lies far below the plaquette sizes used in simulations. Outside this domain the lattice can produce obstructions that the continuum does not have: along a branch of discretized instantons the overlap index of the isospin-$\frac32$ multiplet of $\SU(2)$ becomes odd at plaquette defects of order one, so that no gauge-invariant measure exists there (Appendix~\ref{app:bench}; numerical, not certified). Where between such fields and the domain of Theorem~\ref{thm:main} lattice-only obstructions disappear is open, and it bears on any attempt to relax admissibility. For a fixed current the measure is determined up to one constant phase per component; these phases include the $\theta$-parameters, whose choice is a physical input. The results concern the fermion measure in a fixed gauge background; reflection positivity, the continuum limit of the dynamical theory and the complex fermion weight, which prevents standard Monte Carlo sampling, are not addressed. Finally, it is natural to ask whether the measure constructed here and the $\eta$-invariant weight of the continuum-fermion formulation \cite{Hsu,Witten26} define the same theory, up to local counterterms, for all spectra that are anomaly-free in the continuum sense; this was shown for one $\SU(5)$ generation in the continuum limit along smooth paths in ref.~\cite{Liu}.

\section*{Code and data availability}
The finite-lattice content of Theorem~\ref{thm:main} has been formalized in the proof assistant \texttt{Lean}~4, with three mathematical inputs entering as explicit hypotheses: the reduction of bundles over five-manifolds to long-root subgroups (Corollary~\ref{cor:reduction}), the reduction of histories with flux to long-root subgroups and a torus (Lemma~\ref{abel:wedge}), and the index values of Adams's theorem used in the converse (Section~\ref{sec:necessity}). The formalization proves the first two for $\SU(N)$, $\Sp(n)$ and $\Spin(n)$, their products with tori, and the Standard Model group $S(U(3)\times U(2))$; for these groups sufficiency is formalized without further hypotheses and the equivalence under the third. A \texttt{Lean} development of Craig's construction is available in ref.~\cite{CraigLean}. The \texttt{Lean} project, with a detailed account of what is and is not formalized, the build and audit receipts, the numerical scripts and the numerical data are available at Zenodo \cite{P1ACode}.

\section*{Acknowledgements}
The author thanks Ming-xing Luo for his encouragement on this subject. This work is supported by the National Natural Science Foundation of China under Grant Nos.~12575099, 12635005 and 12135006, and by the Fundamental Research Funds for the Central Universities under Grant No.~CCNU26IA32. The derivations in this paper and the editing of the manuscript were assisted by AI tools. The author takes full responsibility for the content.

\appendix
\addtocontents{toc}{\protect\setcounter{tocdepth}{1}}

\section{Proof of Proposition~\ref{prop:locality}}\label{app:locality}

Set the original spacing to one and fix $G$, the faithful representation $\rho$ of dimension $b$, and a spectrum $R$ with $\tr_R(dR(X)^3)=0$. The cube weights, the order of directions and a piecewise smooth slot rotation of bounded speed are fixed once, and all species use the same reconstructed connection and the same spin boundary signs. Write $I,J$ for an oriented positive original link together with a generator in a fixed unit basis of $\mathfrak g$, and $B_r(\mathsf I)$ for the links whose least endpoint distance from $I$ is at most $r$. We prove that for sufficiently small $\epsilon>0$, independent of the periods, the round $B_n$ has an extension decomposition $B_{n,I}=\sum_r b_{n,\mathsf I,r}$ with
\[
 \sup_{\mathsf I}\sum_r e^{\lambda r}\sum_{\mathsf J_1,\ldots,\mathsf J_\ell}\sup_{G^{B_r(\mathsf I)}}|\partial_{\mathsf J_1}\cdots\partial_{\mathsf J_\ell}b_{n,\mathsf I,r}|\le K_\ell h^4 .
\]
The constants depend on the group, norms, representations, profile and interpolation; only $K_\ell$ depends on $\ell$. No global anomaly hypothesis is used here.
\subsection*{Geometric coefficients and their derivatives}

\paragraph{Local geometry.} The following construction gives the uniform
coefficient bounds used below. In a lifted unit cube let \(\phi_i\) be
smooth nonnegative corner weights, with \(\sum_i\phi_i^2=1\), built from
products of sines and cosines of a smooth coordinate profile constant
near each endpoint. In a neighborhood of a face only its corner weights
survive and are constant in the normal coordinate. Average the matrices
of all shortest edge words from \(j\) to \(i\) and take their unitary
polar part \(u_{ij}\). Neighboring interchanges of perpendicular
elementary steps change a word in norm by at most the plaquette defect.
In any enclosing original box of bounded diameter, use a tree of
coordinate-ordered paths to a fixed base vertex to gauge its tree links
to one. Every remaining link in that box then differs from one by at
most \(C\epsilon_{\rm out}\), since sorting its tree loop by adjacent
interchanges and deleting inverse pairs uses a bounded number of
plaquettes. The box size here is fixed independently of \(h,n\) and the
volume. Calculations on boxes of this size can be made on the cover even
if links repeat in the physical torus.

On the sum of corner fibres define \(K_{ij}=\phi_i\phi_j u_{ij}\) and
project to eigenvalues above \(1/2\) to get \(p\). At tree-gauged flat
data the average is the identity and \(K\) is exactly \(EE^*\) with
\(E_i=\phi_i1_b\). In a sufficiently small uniform neighborhood the
polar argument is nonsingular, \(K\) has spectrum disjoint from a
neighborhood of \(1/2\), and \(p\) has its flat rank. The Riesz formula
on \(|z-1|=1/2\) proves smoothness and uniform bounds for each fixed
number of spatial and original-link derivatives. Embed all corners in
the enclosing box, extending zero components. \(E\) then changes
smoothly across cell faces by the weight rule. The polar map
\(pE(E^*pE)^{-1/2}\) supplies a smooth frame close to \(E\) on the whole
bounded patch. The preliminary connection is \(p\,d_x\). On an edge its
parallel frame is \((c1_b,s\rho(U_e)^*)^t\), since \(c\,dc+s\,ds=0\), so
it transports by the input edge.

In that connection transport the vertex frames to a point of the cube
along straight segments and take their right \(\rho(G)\) cosets. In the
preceding frame all active cosets converge uniformly to a common coset
as the tree-gauged inputs tend to one. Use a unitary-invariant metric on
\(U(b)/\rho(G)\). In a sufficiently small ball, half the squared
distance to any point in the ball has positive definite Hessian, by
continuity from the identity quadratic form on the diagonal. A minimum
of the weighted squared distances, weights \(\phi_i^2\), lies within
twice the cluster diameter from an active centre by the triangle
inequality and comparison with that centre. Shrink the cluster so this
larger ball is convex and has the Hessian bound. Strict convexity and
the implicit function theorem give a unique smooth minimum and bounds at
every fixed derivative order on the closure of a smaller neighborhood.
At a face, paths from the active face corners stay in the
constant-normal neighborhood and project to the face paths there. Thus
the section glues smoothly. Lift it in the preceding frame by the local
normal exponential perpendicular to \(\rho(\mathfrak g)\). Orthogonally
project the preliminary connection form in this adapted frame onto
\(\rho(\mathfrak g)\). Frame changes between adapted frames are in
\(\rho(G)\), so this is a \(G\) connection. On original edges the
transported cosets coincide and stay parallel, hence projection
preserves the original edge transports. At tree-gauged flat inputs the
adapted connection is zero. The formulas use smooth maps of finitely
many inputs and smooth transport ODEs over segments of bounded length.
Consequently in this patch every component of the represented curvature
is \(O(\epsilon_{\rm out})\), and each fixed ordered mixed derivative of
the local connection and curvature is bounded. Indeed all fixed-order
derivatives are bounded on a compact smaller input neighborhood, with a
uniform margin in the spectral and Hessian gaps. Integrating the first
derivative along the short tree-gauged link logarithms gives the
zeroth-order estimate from the flat value. Undoing the bounded tree
words costs a finite fixed-order factor. Translation repeats the same
chart construction, so the constants are uniform. On short tori use
lifted formulas followed by the original deck identifications. Take
\(\epsilon_{\rm out}>0\) small enough for these requirements and
\(\max_{\mu\ne\nu}\|dR(F_{\mu\nu})\|\le1/100\) on its closure. The same
bound holds in \(\bar R\).

\paragraph{Physical variation.} A child frame is the frame at its immediately
preceding parent, parallel transported along their common coordinate
segment. Each step from an original site advances in one positive
coordinate to its chosen ternary digit. The sum of advances in any one
coordinate is less than one, even as \(n\) increases. The entire path to
any descendant has length at most four. Group the three children of the
current split in the frame of their parent. The Hermitian path matrix
\(H_s\) has a bounded number of terms in each row and column, products
of a spin/three-slot matrix and \(R(g_e)\) or its inverse. The label
\(g_e\) is the transport between parent frames on a path of at most
three coordinate segments, each of length at most \(h\), obtained by
going out along a child arm, traversing an edge and returning on an arm;
the copied-parent term has one segment. Slot rotations act on the three
indices alone. Their \(s\) derivatives, and coefficients on both
straight portions of the interpolation, are bounded. Including both full
descendant frame paths gives bounded total length for the numerical
matrix \(g_e\), e.g.~at most \(11\). In a fixed enlarged original box
the transport equation \(T'=-A(\dot x)T\) and unitarity give uniform
bounds on every fixed ordered link derivative. After differentiating
this ODE the source terms have at least one derivative on \(A\) and
fewer derivatives on \(T\). Variation of constants and induction bound
the result by a polynomial in length with fixed coefficient bounds. This
estimate is independent of the number of ternary digits. All inputs
involved lie within a bounded original distance of the hop.

\subsection*{The polynomial and its contraction}

Write \(\vartheta\le1/100\) for the represented curvature bound times the
squared maximum spacing. Parallel transport around a coordinate
rectangle differs from one by at most its area times the curvature
bound, by differentiating the swept-edge transport and integrating the
unitary-conjugated curvature. In the three-slot space the transverse
child shift differs from the copied transverse parent shift by at most
\(2\vartheta/3\). The straight replacement for the three such shifts changes the
Wilson matrix by at most \(4\vartheta\), using the triangle inequality on its
forward and backward parts. The copied tuple has commutators of norm at
most \(\vartheta\), also under any of the real rotations multiplying the axial
shift, since all transverse shifts are identical across slots. The
published HJL identities (C.1)--(C.8) apply to any four unitaries
commuting with spin: commuting an inverse costs the same as commuting
its forward shift, each difference has norm at most two, the two
explicit commutator terms cost \(2\vartheta,4\vartheta\) and the error in forming the
positive square costs \(4\vartheta\), with twelve ordered pairs and prefactor
\(1/4\). Thus the copied/rotated gap is at least \(\sqrt{1-30\vartheta}\). The
interpolating straight path has gap at least \(\sqrt{1-30\vartheta}-4\vartheta>3/4\).
After rotating to \(\operatorname{diag}(1,-1,-1)\), each extra slot
contracts through \(\gamma_5(1+tW_\perp)\) for \(0\le t\le1\): the
Hermitian part of \(W_\perp\) is a sum of \((1-S)^*(1-S)/2\) and gives
singular value at least one. The free gap on all portions is at least
one. Every Wilson tuple has norm at most seven, since \(H\) is
\(\gamma_5\) times three times the identity minus four sums
\(P_-S+P_+S^*\) of norm one with \(P_\pm=(1\pm\gamma_\mu)/2\) for that
direction. Straight segments are convex combinations, and the extra-slot
contraction has norm at most seven as well \cite[(2.16), App.~C]{HJL}.

Choose \(\Lambda=16\), \(A=1-H_s^2/\Lambda^2\) and
\(\tau=1-[(3/4)/\Lambda]^2\). Then \(0\le A\le \tau<1\). The positive spectral
projector is \[
 P=\tfrac12+\sum_{m\ge0}\frac{\binom{2m}m}{2\,4^m\Lambda}H_s A^m .
\] This follows by applying the binomial series to \(1-A\); all scalar
coefficients are bounded. In \(i\operatorname{Tr}P[\partial_sP,\partial_{\mathsf I}P]\)
discard the constant in the first slot before localization, by the
vanishing full trace of a commutator. Expand the remaining three factors
by indices \(m_1,m_2,m_3\) with \(\mathfrak m=\sum m_i\). The diagonal block at a
site \(x\) of the parent mesh, called its trace anchor, has fixed
spin-slot-colour rank. Each summand sees only hops within \(C_s(\mathfrak m+1)\)
parent steps from \(x\), including every intermediate output of each
\(H_s^2\). The number of triples is \(\binom{\mathfrak m+2}{2}\). For norm
estimates retain the \(A\) powers as operators: a fixed number \(k\) of
derivatives marks at most \(k\) factors and has at most \(C_k(\mathfrak m+1)^k\)
placements, leaving at least \(\mathfrak m-k\) contractions when \(\mathfrak m\ge k\). The
bound \(\tau^{\mathfrak m-k}\) remains valid for \(\mathfrak m<k\) as an overestimate. Finite
row and column bounds turn uniform block-jet bounds into operator
bounds. Consequently the series and the two prescribed derivatives, and
all subsequent ordered derivatives, converge absolutely at each fixed
lattice and mesh.

\subsection*{Small patches and four small factors}

Lift the sites needed by one such polynomial, including all intermediate
paths, to a star-shaped ball of radius \(L=C_s(\mathfrak m+1)h<r_*\). Enlarge
\(C_s\) for the path steps and take \(r_*<1/4\), so there is an
injective lift for every set of periods. Choose a frame at the centre
from the bounded-box construction and parallel transport it along
straight rays. The potential in this radial frame obeys \[
 A_\mu^{\rm rad}(x+v)=\int_0^1 t v^\nu F^{\rm rad}_{\nu\mu}(x+tv)\,dt .
\] Indeed \(v^\nu A^{\rm rad}_\nu=0\); differentiating
\(tA_\mu^{\rm rad}(x+tv)\) gives \(tv^\nu F^{\rm rad}_{\nu\mu}(x+tv)\).
Curvature in this frame is the chart curvature conjugated by a
bounded-length transport. Differentiating it in any ordered link list
uses the ODE bounds just established. Both the radial potential and
every fixed-order link derivative therefore have norm at most
\(C_\ell L\). Change all three slot frames by the same radial frame at
their parent site. The \emph{background} hop \(v_e\) is now the radial
transport on a path of length at most \(3h\). Its Volterra equation
bounds \(v_e-1\) and each positive-order derivative by \(C_\ell hL\). To
see that the factor persists after differentiation, expand the ordered
exponential series. Every nonconstant term has at least one integrated
coefficient or one of its fixed-order jets, and the remaining
exponential is bounded since the sum of path lengths is bounded. The
analytic logarithm on \(\|v_e-1\|<1/2\) gives the same estimate for
\(Y_e=\log v_e\in\mathfrak g\), with the neighborhood chosen in the
faithful embedding. Repeated differentiation of the convergent logarithm
series retains at least one such small factor. In every representation
in this proof,
\begin{equation}
 \|\partial_{\mathsf J_1}\cdots\partial_{\mathsf J_k} dR(Y_e)\|\le C_k(\mathfrak m+1)h^2,\quad k\ge0. \label{eq:A-ybound}
\end{equation} Shrink \(r_*\), if necessary, uniformly for \(R\) and \(\bar R\).

Write the radial representative as \(v_e=G_x^{-1}g_eG_y\) and
\(L_x=G_x^{-1}\partial_{\mathsf I} G_x\). The physical, already differentiated mark (the
single Lie algebra insertion on the positive hop) is
\begin{equation}
 Z_e=\operatorname{Ad}_{G_x^{-1}}[(\partial_{\mathsf I}g_e)g_e^{-1}]
      =(\partial_{\mathsf I}v_e)v_e^{-1}+L_x-\operatorname{Ad}_{v_e}L_y. \label{eq:A-mark}
\end{equation} The endpoint changes \(G\) include the transported frames of
descendants. The earlier bounded-length argument bounds \(Z_e\) and all
its additional original-link derivatives. No \(h^2\) factor is assigned
to \(Z_e\). In the polynomial introduce a real auxiliary \(u\in[0,1]\):
replace each positive label by \(V_e(u)=\exp(u\,dR(Y_e))\), each
negative by its inverse, and use \(dR(Z_e)V_e(u)\) and
\(-V_e(u)^{-1}dR(Z_e)\) for the respective marked variations. They
reproduce the physical differentiated polynomial at \(u=1\). The mark is
fixed in \(u\), but all its original-link dependence is kept. Assign
identity labels and zero marks to unused edges of the same stencil on
the full cover. If one geometric path has repeated occurrences use the
same label and consistent adjoints. Take the whole finite propagation
neighborhood, including the middle sites in every square, before making
this completion. A local spin sign can be removed on this lifted ball by
site signs. At \(u=0\) the resulting \(H_s\) is free. Uniform row and
column counts and \eqref{eq:A-ybound} give \(\|H_s(u)-H_s(0)\|\le C(\mathfrak m+1)h^2\) throughout
the interval. Reduce \(r_*\) until this is \(<1/4\), and the artificial
operator has gap \(\ge3/4\), norm \(<8\), hence the same \(\tau\). This
full operator is used solely to bound the finite polynomial.

Let \(\Delta_k\) be the difference of traces of an ordered product of \(k\)
represented Lie-algebra elements between \(R\) and its complex
conjugate. \(\Delta_0=0\). Interchanging adjacent elements changes \(\Delta_k\) by
\(\Delta_{k-1}\) with their bracket. If \(\Delta_{k-1}=0\) the tensor is
symmetric. On the diagonal it is
\((1-(-1)^k)\operatorname{tr}(dR(X)^k)\), by anti-Hermiticity. This
vanishes in degrees one through four by semisimplicity (degree one), the
stated cubic hypothesis and even parity. Polarization and induction then
give zero for every \emph{ordered} word of length at most four. This
uses the trace on the entire representation, including jointly charged
summands. For the Spin(10) half-spinor, conjugating swaps half-spins and
their trace difference is a full spinor trace with the ten-generator
Clifford volume element. Products of at most four bivectors have
Clifford grades at most eight. Orthogonality of Clifford monomials gives
the same vanishing directly.

With Hermitian Euclidean gamma matrices
\(\gamma_j=\sigma_1\otimes\sigma_j\) for \(1\le j\le3\),
\(\gamma_4=\sigma_2\otimes1\), their product \(\gamma_2\gamma_4\)
followed by complex conjugation intertwines all four gammas with
themselves. Thus the conjugate representation sends a site trace \(z\)
of the differentiated product before multiplication by \(i\) to
\(\bar z\); slot coefficients and spin signs are real. Localize its
contribution as \(f= i(z-\bar z)/2\). This equals
\(\operatorname{Re}(iz)\), and its full sum is the actual real one-form
by trace cyclicity and Hermiticity. At \(u=0\) a term in
\(\partial_u^k f\) has one mark and at most \(k\) background generators,
in a fixed order, with the same spin and slot coefficient for \(R\) and
\(\bar R\). This follows by differentiating the finite polynomial in
\(\exp(\pm uY_e)\); an \(s\) derivative touches only numerical spin-slot
coefficients. Thus \(\partial_u^k f(0)=0\) for \(0\le k\le3\). These
identities hold as functions on the open admissible inputs. All ordered
original-link derivatives of each identity vanish there.

For \(a\le4\), \(\partial_u^a\exp(u dR(Y))=dR(Y)^a\exp(u dR(Y))\). An
ordered link derivative landing on any of these \(a\) generators
preserves \eqref{eq:A-ybound}; one landing on the exponential is controlled by the
differentiated exponential series. The same argument applies to the
inverse, and any derivatives on the extra \(dR(Z)\) have bounded norm.
As a result \(\partial_{\mathsf J}^{\,j}\partial_u^a\) applied to any stencil matrix, its \(s\)
derivative or its marked variation costs at most
\(C_{a,j}[(\mathfrak m+1)h^2]^a\). The product rule gives the analogous estimate
for \(A=1-H_s^2/\Lambda^2\). In \(\partial_{\mathsf J}^{\,\ell}\partial_u^4 f\) there are
\(\ell+6\) total differential operations including the two prescribed
ones. At most this many \(A\) factors lose their contraction. The total
of four \(u\) derivatives gives \(h^8\) times a polynomial in \(\mathfrak m+1\).
The diagonal trace costs only its fixed rank. Taylor's integral
remainder, after \(\partial_{\mathsf J}^{\,\ell}\), now gives the pointwise estimate
\begin{equation}
 |\partial_{\mathsf J}^{\,\ell} f(1)|\le C_\ell (\mathfrak m+1)^{a_\ell}\tau^\mathfrak m h^8 . \label{eq:A-fbound}
\end{equation} Estimating the exponentially many expanded paths separately here
would destroy the contraction. Their expansion was needed only for the
exact zero coefficients.

\subsection*{Long patches, unrestricted inputs and the radius sum}

For \(C_s(\mathfrak m+1)h\ge r_*\) use the actual gapped operator and the bounded
marked and unmarked jets of the first part. The undifferentiated-background
estimate is \(C_\ell(\mathfrak m+1)^{a_\ell}\tau^\mathfrak m\). Since
\(1\le [(C_s/r_*)(\mathfrak m+1)h]^8\), this implies \eqref{eq:A-fbound} with a further polynomial
of degree eight. This includes winding terms, flat nontrivial holonomies
and all coarse meshes. No radial gauge is used around a periodic cycle.

For each indexed site contribution take a padded rectangular
original-link box containing all needed paths and original variables in
the first three parts, with room for the fixed-size reconstruction neighborhood. The
box has side lengths at most \(C(1+(\mathfrak m+1)h)\) and can be fixed from the
index and geometry alone. If padding covers a whole periodic coordinate,
retain the full circle with its identifications. Otherwise retain an
interval of at least one edge with endpoints. Use its contained
plaquettes and define \[
 t_p=\|1-\rho(U_p)\|_{\rm HS}^2,\qquad
 m=\prod_{p\ {\rm in\ box}}\chi(t_p),\quad
 \chi=1\ \text{on }[0,\epsilon_{\rm out}^2/16],\quad
 \chi=0\ \text{on }[\epsilon_{\rm out}^2/4,\infty).
\] Choose smooth \(0\le\chi\le1\) between the endpoints. For
\(\epsilon=\epsilon_{\rm out}/(4\sqrt b)\) the mask is identically one
on the physical domain. Everywhere on its closed support
\(\|1-\rho(U_p)\|_{\rm op}\le\epsilon_{\rm out}/2\). Construct a
periodic field on the product of the retained circles and the doubles of
the retained intervals. The doubled \(d\)-edge interval maps
successively \(0,1,\ldots,d,d-1,\ldots,0\) to the original box. Pull
back a positive link as the input link when the map increases and the
inverse at the preceding site when it decreases. For a square the two
coordinate orientations each stay fixed on its two parallel sides. Its
image is the boundary of the corresponding input square read from a
possibly different corner in one of its two orientations. Thus its
product is conjugate to that plaquette or its inverse, including double
edges and whole retained length-one cycles. The entire doubled field
satisfies the outer bound on the mask's support. This yields a
\textbf{gapped periodic completion} even if extendibility on the
original volume is unknown.

Whole coordinates keep the original spin sign. On cut coordinates put
the new seam outside the padded polynomial neighborhood. Any original
seam in the interval can be moved away by a site sign: carry the sign
from its first vertex by successive edge signs. The product of these
changes intertwines every shift and leaves the diagonal trace invariant.
Identical trisection offsets and deck-descended local geometry on the
interior now give the same value and jets of the original polynomial on
the inner domain. A periodic variable repeated in the box is a single
independent variable. Its derivative may hit many rows, but each stencil
row is built out of a bounded-length path in a bounded original box,
with bounded original derivatives, also after inversion of reflected
variables. On such an original box the total number of original edge
occurrences is bounded; on the many fine edges the ODE estimate depends
only on path length. Thus the previous row/column operator bounds apply
directly to the folded evaluation, with common constants. Define the
extension as the product of this polynomial and \(m\) on the open outer
box domain, zero outside. Each plaquette has a fixed positive margin
from the outer boundary on the support, so this extension is smooth
everywhere. With \(N\le C(1+(\mathfrak m+1)h)^4\) the number of plaquettes and
links, applying \(j\) derivatives to \(m\) costs at most \(C_j(1+N)^j\)
by Leibniz, since undifferentiated factors have norm at most one. The
additional sum over \(\ell\) ordered original indices costs at most
\((\dim\mathfrak g\,N)^\ell\). Both are polynomial losses, including
when input orders repeat.

For fixed \(\mathsf I\) the polynomial vanishes unless its physical input
neighborhood contains \(\mathsf I\). Its anchor is thus within \(C_0+C_1(\mathfrak m+1)h\)
of \(\mathsf I\). Each mesh step is between \(h/3\) and \(h\), hence at most
\(C h^{-4}(1+(\mathfrak m+1)h)^4\) such anchors occur, including periodic
identifications. There is just one sum with density \(h^{-4}\): the
marked hops already enter through a bounded-row operator norm. The
required original support radius about \(\mathsf I\), rounded up, is at most
\(r_0+C_r(\mathfrak m+1)h\) for fixed \(r_0,C_r>0\). Group by this integer radius
and integrate the fixed, piecewise smooth parameter paths. Combining \eqref{eq:A-fbound}
with the triple count, four directions, finite path lengths, ordered
index and mask counts proves Proposition~\ref{prop:locality}, with the explicit choice \[
 \lambda=\log(1/\tau)/(2C_r),\qquad
 K_\ell=C'_\ell e^{\lambda(r_0+C_r)}\sum_{\mathfrak m\ge0}(\mathfrak m+1)^{p_\ell}(\sqrt \tau)^\mathfrak m.
\] Here \(C'_\ell\) is any majorant of the finite stencil, geometry,
mask and path prefactors above and \(p_\ell\) is any majorant of the sum
of their polynomial degrees. Neither depends on the mesh, signs,
component or volume. The series converges for every fixed \(\ell\).
Grouping equal radii across levels gives smooth extended coefficients by
uniform convergence at every fixed order, since
\(\sum_{n\ge N}3^{-4n}=(81/80)3^{-4N}\). All choices here precede any
loop. Only the mesh used to test a particular determinant phase may
depend on its loop.

\section{The inversion trace on a magnetic torus}\label{abel:inversion}

L\"uscher reduced the Wilson-line sign to two determinants of involutions
\cite[Section~10.4, (10.26)--(10.30)]{LuscherU1}. We evaluate them for the
mass-one projector \eqref{eq:projectors} by lifting its kernel to the
magnetic cover.

Work in mesh units, with $N_j\ge1$ sites in direction $j$, and write
$nN=(n_jN_j)_j$. For a weight $q=(q_a)$ of a torus, let $m^a_{ij}$ be
the magnetic fluxes of the coordinate circles. The constant magnetic field on
the weight line has plaquette angles
\[
 \Phi_{ij}=\sum_a q_a m^a_{ij},\qquad F_{ij}=\frac{2\pi \Phi_{ij}}{N_iN_j}
 \quad(i<j).
\]
Write $(-1)^{s_j}$ for the spin signs. At an endpoint fixed by inversion,
the flat Wilson angles of the \emph{represented line} are
$\pi\kappa_j\bmod 2\pi$, $\kappa_j\in\{0,1\}$.
On the cover choose forward links $U_j(x)=\exp(iA_j(x))$ with
$A_j(x)=\sum_{i<j}F_{ij}x_i$. The boundary condition is
\begin{equation}
 \psi(x+nN)=u_n(x)\psi(x),\qquad
 u_n(x)=(-1)^{(s+\kappa)\cdot n}
 \exp\!\left(-i\sum_{i<j}F_{ij}n_iN_i x_j\right).
 \label{abel:deck}
\end{equation}
Integrality of $\Phi_{ij}$ gives the cocycle law, and
$u_n(x+\hat{\jmath})/u_n(x)=U_j(x)/U_j(x+nN)$ makes the forward
shifts of Section~\ref{sec:measure} well defined. Full inversion acts by
$\mathcal I\psi(x)=\gamma_5\psi(-x)$. Indeed $u_{-n}(-x)=u_n(x)$, and coordinate
inversion takes each forward shift to its adjoint in this magnetic gauge ($A_j$ is independent of $x_j$). Conjugation by $\gamma_5$
reverses each $\gamma_j$, so $\mathcal I^2=1$ and $\mathcal I$ commutes with $H$, $P$ and
$P_+$. Here $H$ and $P$ denote the operators on this weight line. At general flat
Wilson angles inversion relates different backgrounds. For a fixed
background the endpoint involution requires the represented holonomies
to equal their inverses.

\begin{proposition}[Relative inversion trace]\label{abel:fixed-trace}
For the constant magnetic representative with the above Wilson angles,
\begin{equation}
 T(\kappa):=\Tr \mathcal I(P-P_+)
   =-\frac14\sum_{b\in\{0,1\}^4}
      (-1)^{(s+\kappa)\cdot b+\sum_{i<j}\Phi_{ij}b_i b_j}
 \label{abel:trace-formula}
\end{equation}
whenever $\max_{i<j}|F_{ij}|$ is sufficiently small. One bound on these
angles suffices for all periods, spin signs and admitted magnetic sectors.
\end{proposition}

\begin{proof}
Choose an outer plaquette bound giving $H^2\ge g^2>0$ by the gap
estimate of Section~\ref{sec:measure}, on both the cover and the finite
torus. Choose $B>\|H\|$ uniformly, using the finite Wilson stencil. In
the expansion
\[
 \sgn H=\frac{H}{B}\sum_{l\ge0}\frac{\binom{2l}{l}}{4^l}
                   (1-H^2/B^2)^l
\]
the $l$th term has range $2l+1$ and norm at most
$(1-g^2/B^2)^l$. The kernel $K_F$ of $P-P_+$ on the cover and its
polynomial truncations consequently obey
$\|K_F(y,x)\|\le C e^{-\lambda|y-x|_1}$ with common constants.
For each polynomial, lifting its paths gives the finite kernel as the sum
over images with the endpoint multiplier \eqref{abel:deck}.
The same identity holds for $K_F$ by the summable bound. Applied to the
trace of $\mathcal I(P-P_+)$ it gives
\[
 T(\kappa)=\sum_{x\in\prod_j[0,N_j)\,\cap\,\ZZ^4}
     \sum_{n\in\ZZ^4}
 \tr_s\!\left[\gamma_5 u_n(-x)^{-1}K_F(nN-x,x)\right].
\]
For example, the image from $x-nN$ to $-x$ carries $u_{-n}(x)$.
Translating both arguments by $nN$ gives the displayed summand since
$u_n(x-nN)u_{-n}(x)=1$.

Put $c=nN/2$. The gauge change $\psi(y)\mapsto e^{iA(c)\cdot y}\psi(y)$
centres the links at $c$, replacing $A_j(y)$ by $A_j(y-c)$.
In the original kernel the corresponding phase is
$e^{2iA(c)\cdot(x-c)}$. Its product with $u_n(-x)^{-1}$ equals
$u_n(-c)^{-1}=(-1)^{(s+\kappa)\cdot n+\sum_{i<j}\Phi_{ij}n_i n_j}$.
Here the linear potential and its multiplier are defined at $c$ even
when $c$ lies between sites. Write $n=b+2v$. At fixed $b$, summing
over the period cell and over $v\in\ZZ^4$ visits every
$z=x-vN-bN/2\in\ZZ^4-bN/2$ exactly once. Apart from the sign at $c$,
the contribution of this centre is therefore
\[
 \sum_{z\in\ZZ^4-bN/2}\tr_s\bigl[\gamma_5 K_F^{[b]}(-z,z)\bigr],
\]
where $K_F^{[b]}$ is the kernel of the centred potential on the shifted
grid. There are sixteen geometric centres, including when a period is one.

For the free kernel the displacements $-2z$ run through one parity
class in $\ZZ^4$. Summing its Fourier coefficients on this class gives
\[
 \frac1{16}\sum_{d\in\{0,1\}^4}(-1)^{d\cdot(bN)}
      \tr_s\!\left[\gamma_5\bigl(P(\pi d)-P_+\bigr)\right]
     =-\frac14 .
\]
At the Wilson corners $H(\pi d)=(2|d|_1-1)\gamma_5$.
Only $d=0$ contributes, with spin trace $-4$. This calculation also
removes all dependence of the coefficient on the parities of the periods.

We now choose the angular bound. In the sums over all sixteen centres,
the exponential kernel estimate makes the magnetic and free tails
$|z|_1>R$ together arbitrarily small, uniformly in $N$.
For the remaining entries, choose a common polynomial degree to make
the total truncation error arbitrarily small. There are only sixteen
possible shifted grids modulo integral translations. On each of the
resulting finite path balls, the centred links differ from one by at most
$C(R,l)\max|F_{ij}|$. The finite polynomial entries thus approach their
free values uniformly as this maximum decreases. Choose the radius,
degree and inner angular bound in that order so the total error in
\eqref{abel:trace-formula} is strictly below $1/4$.
The restrictions of $\mathcal I$ to the two ranges are involutions, so the left
side is an integer. The proposed value lies in $\frac14\ZZ$. They must agree.
\end{proof}

For a fixed finite spectrum one takes the minimum of the bounds for its
weights. Indeed a sufficiently small plaquette bound in a faithful
representation of the torus confines its plaquettes to one logarithm
chart. In that chart the constant
angle of each coordinate circle in the given sector is the plane average
of its principal plaquette angles. This controls their linear combinations
$F_{ij}$ for all the weights. The flux in \eqref{abel:trace-formula} is the
one obtained from these principal angles. Sampling a continuum flux so
large that a plaquette angle wraps can change that integer.
On a comparison torus bundle from Lemma~\ref{abel:wedge}, even when its
map to $G$ has a kernel, the represented angles of a fixed smooth history
are $O(h^2)$ as the mesh $h$ tends to zero. The required refinement depth may depend
on this history.

For the Wilson winding in factor $a$ and direction $\nu$, take all initial
flat angles zero and vary the fundamental Wilson angle $t$ from $0$ to
$2\pi$. In the uniform-link frame the varying link factor for weight $q$
is $e^{itq_a/N_\nu}$. The temporal connection is zero and the large site
gauge transformation identifies the two ends. Inversion takes
$t$ to $-t$ on the parameter circle and preserves this connection.
At $0$ and $\pi$ its lifts on the line have the traces just computed,
since the change to the deck frame \eqref{abel:deck} conjugates both the
projectors and the endpoint involution. To compute transport in a
time-dependent frame one must transform the temporal connection on both
the projected and the reference spaces.

Let $B_1$ be the first semicircle's relative determinant transport, and
$j_0,j_\pi$ the signs induced by the two involutions on
$\det\im P\otimes(\det\im P_+)^*$. The reversed semicircle has transport
$j_0 B_1^{-1}j_\pi$, including the temporal identification. The full
covariant relative return is therefore $j_0j_\pi$. This computation uses
the unmodified projected and reference connections of Section~\ref{abel:torus}. For a projection $E$
commuting with $\mathcal I$, the negative eigenspace of $\mathcal I$ in $\im E$ has
dimension $(\operatorname{rank}E-\Tr \mathcal I E)/2$. Taking the ratio of the two
endpoint signs cancels the common relative rank and gives
\begin{equation}
 \widehat\TT_{q}=(-1)^{[T(0)-T(q_a e_\nu)]/2},
 \label{abel:sewn-sign}
\end{equation}
where the argument of $T$ is taken modulo two. This includes flux
sectors with nonzero overlap index.

\begin{remark}[A rough magnetic field]
On the periodic $2^4$ torus set $\Phi_{12}=\Phi_{34}=1$, with all other fluxes
and all flat angles zero, for a single unit charge. The two nontrivial
plaquette angles are $\pi/2$ and the maximal defect is $\sqrt2$.
In either magnetic plane the Hermitian part $\Re T_1+\Re T_2$
(using plane coordinates) has two unit bonds, from $(0,0)$ to $(1,0)$
and $(0,1)$, and an isolated site $(1,1)$. Indeed the wrapping phase in
the first direction is $(-1)^{x_2}$ and the links in the second direction
are $i^{x_1}$, so the two directed hoppings cancel on the other bonds
when one takes the Hermitian part. The largest eigenvalue of this
four-site matrix is $\sqrt2$. The two planes act on different tensor
factors. Hence $\Re(W-1)\ge 3-2\sqrt2>0$, where $\Re A=(A+A^*)/2$.
The path $\gamma_5[(1-v)1+v(W-1)]$, $0\le v\le1$, is gapped by this
lower bound and commutes with $\mathcal I$. The traces of $\mathcal I$ on its positive
spaces are therefore constant, giving $\Tr \mathcal I(P-P_+)=0$ exactly.
The right-hand side of \eqref{abel:trace-formula} is $-1$.
Direct diagonalization of the $64\times64$ kernel gives
$\min|H|\simeq0.171573$ and reproduces the zero trace.
\end{remark}

\section{The parent-current route and the twelfth-root ambiguity}\label{app:parent}\label{part:supp}

This appendix records a second proof for the $\mathbf{16}$ of $\Spin(10)$, which uses Craig's results for a special-unitary parent. It is superseded by the direct construction, which does not depend on those results. We include it because it shows concretely why restriction loses information and how that information can be recovered.

\paragraph{Parent and division.} Let $V$ be one half-spinor, $\phi=V^*:\Spin(10)\to\SU(16)$, and $F$ the defining representation of $\SU(16)$. Then
\begin{equation}
 P=\Lambda^2F\oplus12F^*,\qquad P|_{\phi(\Spin(10))}=W\oplus12V,\qquad W\simeq\Lambda^3\CC^{10},
 \label{eq:parent}
\end{equation}
as in Yamatsu's continuum model \cite[\S2]{Yamatsu}. The representation $W$ is real. The parent satisfies (C1) and (C2): its cubic coefficient is $16-4-12=0$, and it has $14+12=26$ two-colour doublets. Craig's construction therefore gives a parent current $\LL^P$ \cite[Prop.~11.1]{Craig}. The pulled-back and divided form
\begin{equation}
 \LL^V=\tfrac1{12}\,\phi^*\LL^P
 \label{eq:divide}
\end{equation}
has the correct divergence and curvature for one spinor, because the real spectator has zero anomaly, zero curvature and unit twist. Its holonomy defect $\chi=\exp(i\oint\LL^V)/\TT_V$ satisfies only $\chi^{12}=1$.

\paragraph{A flat twelfth root can be nontrivial.} Take a rank-one projector $P=EE^*$ with $E=(\cos(\theta/2),e^{2\pi it}\sin(\theta/2))^t$, $0\le\theta\le\pi$, $t\in\RR/\ZZ$. Both boundary projectors are constant with unit twist, but $E^*dE=2\pi i\sin^2(\theta/2)dt$, hence $\int\Omega=-2\pi$. After division by $m$ the exponential is $e^{-2\pi i/m}$. The information lost by exponentiating before dividing is therefore real.

\paragraph{Recovering the phase from real periods.} Fix a loop $\gamma$, let $h=3^{-N}$, and let $I_N^P(u)$ be the real integral around the loop of the first $N$ parent strip forms. On the reconstructed history, deform the parent connection to a $\Spin(10)$-valued one, with parameter $u\in[0,1]$, keeping the physical coarse links fixed. Stokes' theorem in $\RR$, not modulo $2\pi$, gives
\[
 I_N^P(0)=I_N^P(1)+C^P_{1,h},\qquad I_N^P(1)=12\,I_N^V(1),\qquad |C^P_{1,h}|\le C_\gamma h^2 .
\]
A second deformation to a $\Spin(9)$-connection, under which the half-spinor is real, fixes the individual return as in Lemma~\ref{lem:unwind}. The result is the finite identity
\begin{equation}
 \frac{\exp(i I_N^P(0)/12)}{\TT_V(\gamma)}
   =\widehat{\TT}_{\rm aux}^{-1}
        \exp i\big(C_{1,h}^P/12+C_{2,h}^V+\mathcal M_h^V\big),\qquad \widehat{\TT}_{\rm aux}=1,
 \label{eq:central}
\end{equation}
whose corrections tend to zero. Hence $\chi=1$ for the divided current on every loop and every component. The same argument, with $\SU(27)$ and $\Lambda^3F\oplus252F^*$, the real spectator $\mathbf{2925}$ and an $F_4$-reduction, treats one $\mathbf{27}$ of $E_6$. Combined with a calculus of measures on sums, restrictions and tensor products, it yields a second proof of Theorem~\ref{thm:main} for simply connected $G$, conditional on Craig's analytic estimates \cite[App.~A--D]{Craig}. On a common domain the two constructions have the same Wilson phases on all closed loops. We do not assert that the two currents are equal.

\section{Finite-level numerical checks}\label{app:bench}

All computations use $M=1$, Wilson parameter one and splits in the order $1,2,3,4$. Data, programs and error budgets are in the dataset \cite{P1ACode}.

\paragraph{Cancellations in the first rounds.}
\begin{enumerate}
\item For one $\SU(5)$ generation at the first refinement, with periodic fermions, the separate contributions of $\mathbf{10}$ and $\bar{\mathbf5}$ to $B_0$ cancel to the expected order. This holds on gauge variations and on the two links of a winding variation.
\item For one $\Spin(10)$ half-spinor on a weak Cartan field with lattice periods $(2,2,1,1)$, the contraction with a local gauge tangent reverses sign as predicted. This holds both for a marked link and for the full four-split round.
\end{enumerate}
These checks test the cancellations behind Proposition~\ref{prop:locality} at finite level.

\paragraph{A phase test for one $\mathbf{16}$.} On a nonflat four-site periodic field with faithful plaquette defect at most $3\cdot10^{-15}$, consider a complete $2\pi$ gauge rotation. The twist of the original overlap operator has phase angle $1.56987634795\cdot10^{-31}$. The first round, and the first two rounds, of the current give $3.20876429000\cdot10^{-30}$ and $2.09413002445\cdot10^{-31}$, so the discrepancy decreases from $3.1\cdot10^{-30}$ to $5.2\cdot10^{-32}$. Finite-field Taylor errors are bounded by $1.81\cdot10^{-38}$ and $1.45\cdot10^{-36}$. On the one-site torus, a closed path through gauge-inequivalent flat fields gives twist and first-round phases equal to one within $2\cdot10^{-14}$. Both loops are contractible in the full admissible space. A direct comparison on a loop that is noncontractible in that space remains to be done; at the second refinement level a dense terminal matrix would already require about $176$~GB.

\paragraph{Noncontractible loops.} Two further tests use loops that are noncontractible.
\begin{enumerate}
\item \emph{Stabilizer loop.} Take a charge-one $\SU(2)$ field on $T^4$ and the constant site rotation $g_t=\operatorname{diag}(e^{i\pi t},e^{-i\pi t})$, which closes at the central stabilizer $g_1=-1$. In a real occupied frame the induced connection is skew, and the determinant parallel transport ends at $(-1)^{\operatorname{rank}P}=(-1)^\nu$. The doublet, the quartet and their sum therefore have twists $-1$, $+1$ and $-1$. The doublet sign shows that the loop is noncontractible in the space of admissible fields; the path itself lies in a single gauge orbit. An explicit $80^4$ transcript has certified maximal plaquette defects $0.00309$ and $0.00926$ in the two representations. The ranks follow from gapped trisection and the continuum index theorem. On a rough $3^4$ instanton a dense overlap computation reproduces the phases $-1$ and $+1$ to $2\cdot10^{-13}$, outside the small-plaquette regime.
\item \emph{A toron loop for one $\mathbf{16}$.} Take a unit magnetic flux in the $12$ plane and a toron in direction three. This gives a loop that is noncontractible even in the space of gauge orbits: the polar determinant of the three-dimensional slice Wilson operator, a continuous gauge-invariant circle-valued function, winds $25+10+45=80$ times. A certified integer inertia computation at size $1\times1024\times1\times1$, followed by gapped trisections in direction two, places the test at arbitrarily small plaquette bounds. Each charged block has twist $-1$, so the product is $+1$. The reflection of axis four fixes the loop and pairs opposite contributions to the symmetric current, which gives Wilson phase $+1$ analytically.
\end{enumerate}
A numerical comparison of a nontrivial (non-real) Wilson phase with the twist on a provably noncontractible loop for complex matter remains to be done.

\paragraph{Rough-field index thresholds.} Table~\ref{tab:thresholds} gives the first radius, along a family of single discretized $\SU(2)$ instantons of decreasing radius, at which the index of the isospin-$\frac32$ multiplet departs from ten times that of the doublet. Space is periodic and time antiperiodic. The doublet keeps index $-1$ while the quartet changes from $-10$ to $-9$. The absolute index was anchored by spectral flow in the mass. The counts assume completeness of the converged low spectral windows.

\begin{table}[htbp]\centering\small
\caption{First index change of the isospin-$\frac32$ multiplet along a branch of discretized instantons.}\label{tab:thresholds}
\begin{tabular}{@{}cccc@{}}\toprule
Size & Radius at the crossing & Fundamental plaquette defect & Spin-$\frac32$ plaquette defect\\\midrule
$6^4$ & $[2.0012185,\,2.0012190]$ & $0.36836130(33)$ & $1.05510094(94)$\\
$8^4$ & $[1.997728,\,1.997731]$ & $0.36927188(191)$ & $1.05746110(555)$\\
$10^4$ & $[1.9979190,\,1.9979192]$ & $0.36922234(14)$ & $1.05733272(38)$\\
\bottomrule\end{tabular}
\end{table}

\section{Magnetic windings, current comparisons and spin bordism}
\label{supp:general-groups}

\subsection{A magnetic winding for charges \texorpdfstring{$(3,4,5,-6)$}{(3,4,5,-6)}}
\label{supp:general-winding}

Take periods $(N,1,1,1)$, periodic spinors and kernel mass $M=1$.
Set $U_2(x)=\exp(2\pi i x_1/N)$, $U_3(x,t)=\exp(2\pi it)$ and
$U_1=U_4=1$, with $0\le t\le1$. This closed path has flux $m_{12}=1$
and winds the third Wilson line once. For a charge $q$, let $T_j$ be
the charged shifts, $C_j=(T_j+T_j^*)/2$, $S_j=(T_j-T_j^*)/(2i)$,
and $\sigma_j$ the Pauli matrices. Since $T_4=1$, a constant spin basis
puts the Wilson kernel in the form
\begin{align*}
 H&=\begin{pmatrix}0&K^*\\K&0\end{pmatrix},\qquad
 K=K_{12}-\cos\theta+i\sigma_3\sin\theta,\\
 K_{12}&=2-C_1-C_2+i\sigma_1 S_1+i\sigma_2 S_2,\qquad \theta=2\pi qt .
\end{align*}
Here $V=K(K^*K)^{-1/2}$ gives the periodic occupied frame
$E=(1,V)^t/\sqrt2$. Its determinant connection is
$\tr E^*dE=\frac12\tr V^*dV$, so the relative Kato twist is
$(-1)^{\operatorname{wind}\det K}$, since the reference projector is fixed.
Writing $D(c)=\sigma_3(K_{12}-c)$ gives the Hermitian matrix $D(c)$
and $\sigma_3K=D(\cos\theta)+i\sin\theta$.
On the upper semicircle each ordered eigenvalue thus has argument in
$(0,\pi)$, and the lower semicircle retraces its conjugate in reverse.
Counting endpoint negatives $n_-$ gives, when the endpoints are invertible,
\[
 \operatorname{wind}\det K
   =q\{n_-(D(-1))-n_-(D(+1))\}.
\]

At $N=1260$ the largest represented defect is
$2\sin(6\pi/1260)<1/30$, sufficient for the Wilson gap. Diagonalizing
the two $2N$-dimensional endpoint matrices in double precision gives
\[
\begin{array}{c|rrrr}
q&3&4&5&-6\\ \hline
n_-(D(+1))&1257&1256&1255&1266\\
n_-(D(-1))&1260&1260&1260&1260\\
\operatorname{wind}\det K&9&16&25&36\\
\TT_q&-1&+1&-1&+1
\end{array}
\]
The smallest measured endpoint gap exceeds $0.9849$. Independent
determinant phase tracking gives windings $25,36$ for $q=5,-6$ at both
512 and 1024 equal time steps. For $q=-6$ the 256-step calculation gives
20, illustrating the sampling error of phase unwrapping. The endpoint
counts are numerical, without interval certification. The four twists
multiply to $+1$ on this path. For comparison the same computation gives
windings $1,4,1$ at $q=1,-2,-1$, hence unit product for
$8(+1)\oplus(-2)$ and for the vector-like pair $(1,-1)$.
These data measure the original Kato return on one magnetic winding. The
all-loop theorem compares the current's Wilson phase with that return on
its own sufficiently small admissibility domain.

\subsection{Matching the Standard Model and \texorpdfstring{$\SU(5)$}{SU(5)} currents}
\label{supp:general-matching}

Write $C=\SU(3)\times\SU(2)\times U(1)$ and
$c=(e^{2\pi i/3}1_3,-1_2,e^{\pi i/3})$. For each $n=1,2,3,6$ there
is a surjection
\[
 \phi_n:G_n=C/\langle c^{6/n}\rangle\longrightarrow H=S(U(3)\times U(2)),
 \qquad [g,h,z]\longmapsto\operatorname{diag}(z^{-2}g,z^3h).
\]
The kernel has order $6/n$. Write the two defining blocks as $A,B$.
The branching of $\Lambda^2(A\oplus B)\oplus(A\oplus B)^*$ into
$\Lambda^2 A$, $A\otimes B$, $\Lambda^2 B$, $A^*$ and $B^*$ is one
left-handed Standard Model generation. Thus one fixed intertwiner
identifies the represented physical links and overlap projectors on
all four groups, including fields on nonlifting bundles. The block map
and branching are also used in \cite[\S10.1, (10.1)--(10.4)]{Craig}.

To compare \emph{currents}, specify the defining block embedding of $H$
in $U(5)$ and the defining embedding of $\SU(5)$, each with the same
trace metric. Use identical corner weights, path averages, squared-distance
coset mean, inherited frames and directional strip paths. The corner
transports, their polar factors, the corner matrix and its spectral
projection preserve the $3+2$ splitting. So does the preliminary projected
connection. In block frames the transported corner cosets in $U(5)/H$
belong to $L/H$, where $L=U(3)\times U(2)$. Left multiplication by
$D=\operatorname{diag}(1_3,-1_2)\in H$ fixes $L/H$. At each of its points
the $+1$ eigenspace of the differential is precisely $\mathfrak l/\mathfrak h$:
the off-diagonal tangents change sign under conjugation by $D$. Equivariance
of the exponential map identifies the local fixed component with $L/H$.
The unique squared-distance mean in the common convex normal ball is
therefore on that circle. Its map to $U(5)/\SU(5)$ is the determinant-circle
isomorphism. Its differential is isometric, since the two horizontal
lines are both $i\RR1_5$ in the same metric. Short geodesics between the
corner cosets stay in the fixed component by uniqueness, so the two means
have the same determinant phase.

In the resulting common block frames both Lie-algebra projections of the
preliminary connection subtract $\tfrac15\tr(A_{\rm conn})1_5$ from its
block-valued potential $A_{\rm conn}$. Thus all descendant transports agree,
including their variations along physical links. Every strip integral
agrees under the fixed branching intertwiner, and the convergent sums
define the same real measure one-form. For $n<6$ use the block link
data pulled back by $\phi_n$ to specify this matched prescription, and a
faithful plaquette cutoff on $G_n$ small enough to meet both represented
bounds. No lift of a history is needed. With matching coefficients the same
termwise equality holds upon averaging signed orders. Parallel transport
of the two measures with this common one-form makes their ratio constant
on each component. Matching only bare twists would permit the additional
field-dependent factor $\exp(iS(U))$ for a gauge-invariant local $S$.
This comparison uses the directional $\SU(5)$ current with the stated
data. Craig's construction gives a separate measure.

\subsection{Odd absolute charges on large periodic cubes}
\label{supp:general-multiplicity}

For circle charges satisfying $\sum q^3=0$, L\"uscher reconstructs a
prescribed current in the vacuum sector. His all-sector argument assumes
even multiplicity $N_e$ of each odd absolute charge $e$
\cite[(1.1), (5.1), Thm.~5.1, \S10.4]{LuscherU1}.
His hypotheses (a)--(d) include the axial-vector law under lattice
symmetries and differential integrability. The main paper instead imposes
locality, the Ward identity and full-loop integrability in (i)--(iii).
The latter three conditions alone impose no axial-vector transformation law.

Let $u_e$ be a basis indexed by positive odd integers over $\mathbb F_2$,
and $p(R)=\sum_{e\ {\rm odd}}(N_e\bmod2)u_e$. Its coordinate sum
is even because $q^3\equiv q\bmod2$. For each positive odd $m$,
restrict $\Lambda^2\mathbf5\oplus\bar{\mathbf5}$ to the $\SU(5)$ circle
with defining weights $(-1,-1,-1,m,3-m)$, and denote the result by
$S_m$. The pair sums give three charges $-2$, three $m-1$, three $2-m$
and one $3$. The dual gives three $+1$, one $-m$ and one $m-3$.
Consequently
\[
 p(S_m)=u_1+u_3+u_m+u_{|m-2|},\qquad
 p(S_1)=u_1+u_3.
\]
For odd $m\ge3$, $S_m\oplus S_1$ supplies $u_m+u_{m-2}$. Cancelling the
largest nonzero coordinate successively leaves only the coordinate at one,
which then vanishes by even parity. A finite direct sum $S$ of these
restricted generations thus gives $p(R\oplus S)=0$. Each generation has
zero cubic, as does $R\oplus S$. For $(3,4,5,-6)$ the choice $S_5\oplus S_1$
already suffices.

Assume Craig's unrefereed Theorem~4.1 for the mass-one parent, including
its symmetry laws \cite[Thm.~4.1, (8.9)--(8.11)]{Craig}. Pullback along the
circle maps gives a smooth local axial current $j_S$ and a measure in all
sectors of one common faithful circle cutoff. Indeed
$|1-U_p^a|\le |a|\,|\arg U_p|$ for the finite list of weights $a$.
The diagonal maps commute with link conjugation, so the parent conjugation
law also pulls back. If a prescribed $j_R$ meets L\"uscher's (a)--(d), then
$j_R+j_S$ meets them on $R\oplus S$: the Ward source and the projector
curvature add on direct sums. L\"uscher's Theorem~5.1 now provides a
measure with current $j_R+j_S$ in each sector. Tensor its section with
the dual section for $S$ to obtain precisely $j_R$. For existence without
a prescribed current use Theorem~5.4 to supply the current of $R\oplus S$
on sufficiently large periodic cubes and subtract $j_S$. This conditional
deduction retains the cubic, spin, volume and symmetry hypotheses of its
inputs. The direct flat-torus theorem gives its own current for arbitrary
rectangular periods and spin signs.

\subsection{The finite-volume flux index and the rectangle test}
\label{supp:general-flux}

For a unit-charge circle line with sufficiently small principal plaquette
angles, let $m_{ij}=(2\pi)^{-1}\sum_{\text{$ij$ plane}}F_{ij}\in\ZZ$.
In the orientation with positive unit index on $m_{12}=m_{34}=1$,
\[
 \nu=-\tfrac12\Tr\sgn H=\operatorname{Pf}(m)
      =m_{12}m_{34}-m_{13}m_{24}+m_{14}m_{23}.
\]
Indeed, vary the four Bloch boundary phases of the fermion cell. The
plaquettes and gap stay fixed, so the integer index is independent of
these phases. Average its trace over all four angles. For a polynomial
in $H$ the average cancels each path of nonzero winding and equals the
cell sum of the diagonal kernel on the periodic lift to $\ZZ^4$.
Uniform polynomial approximation of $\sgn$ on the gapped spectrum gives
the same identity for the index.

L\"uscher's topological-field theorem for the unit-charge overlap density
gives a universal multiple of the shifted $\epsilon FF$ term plus a
backward divergence of a gauge-invariant local current. Pseudoscalar
symmetry eliminates the constant and linear terms
\cite[(1.4), (6.33)--(6.34), \S7]{LuscherTopField}. Adams's smooth
special-unitary transcript theorem supplies the normalization
\cite[(16)--(18)]{AdamsIndex}.
The divergence on the periodic lift sums to zero over one cell. The
constant flux representative has $F^0_{ij}=2\pi m_{ij}/(L_iL_j)$ within
the same angle bound. The closed real cochain $F^0-F$ has all periods
zero, so it is $dA$ for a periodic real one-cochain. Multiplying the
links by $\exp(itA)$ interpolates between the two curvatures inside the
convex angle bound. At the constant representative the shift in the
quadratic density drops out, and the two complementary plane areas
multiply to the cell volume. This gives a universal multiple of the
displayed Pfaffian. On a fine transcript with unit flux in the $12$ and
$34$ planes, apply Adams's theorem to $L\oplus L^{-1}$, of total index
two. Charge conjugation equates the summand indices, fixing the multiple
to one. For a quotient torus use
$m(w)_{ij}=\langle w,m_{ij}\rangle$ for each genuine weight $w$ and
cocharacter-valued flux $m_{ij}$. The stabilizer weight in a circle $\xi$
is $\pm\sum_w\langle w,\xi\rangle\operatorname{Pf}(m(w))$, with multiplicity
and the chosen determinant-line convention. Covering-group coordinates
can have fractional periods while each $m(w)_{ij}$ is integral.

For the cubic obstruction one may simply use unit flux in complementary
planes of the detecting cocharacter on each rectangle. The angles are
$2\pi/(L_1L_2)$ and $2\pi/(L_3L_4)$, so any proposed faithful cutoff
admits the field when all periods are large, and its stabilizer weight is
$\pm\sum_q q^3$. The spin signs give four particular Bloch phases above.
For the root obstruction, start with one fine cubic Adams transcript
having the desired stabilizer character. Duplicate the $x_\mu=0$ slice,
copying its transverse links and using the identity on the added edge.
All plaquettes are old or trivial. With periodic seams the enlarged axial
shift is $(T_\mu\oplus1)P$, where $P$ exchanges the old and new copies of
the slice. A unitary path from $P$ to $1$ on the two copy indices commutes
with the transverse shifts and the duplicated stabilizer. The shift
commutator bound and hence the Wilson gap persist
\cite[(2.15)--(2.16), App.~C]{HJL}. Stabilizer multiplicities in the
occupied projector are constant along the path. On the decoupled slice
$i\gamma_\mu\gamma_5$ anticommutes with both $H$ and $\gamma_5$ and
commutes with the stabilizer. The occupied and reference multiplicities
thus coincide on that slice. Each insertion preserves the relative
character, and independent continuous flat seam phases give the same
conclusion for all spin signs. Iteration reaches every rectangle whose
shortest side is at least the chosen cubic side.

\subsection{Ordinary spin bordism in the continuum comparison}
\label{supp:general-bordism}

Take spin independently of the internal gauge group. In the homological
Atiyah--Hirzebruch spectral sequence
\[
 E^2_{p,q}=H_p(BG;\Omega_q^{\Spin}),
\]
the coefficients through degree
five are $\ZZ,\mathbb F_2,\mathbb F_2,0,\ZZ,0$. The $d_2$ into the
$q=1$ row is dual to $\mathrm{Sq}^2$ after mod-two reduction on homology.
The $d_2$ out of this row is dual to $\mathrm{Sq}^2$
\cite[\S3 and (4.15)--(4.21)]{DGL}.
For $\SU(N)\times U(1)^k$, integral cohomology is the free polynomial
algebra on $x_a=c_1(L_a)$ and $c_2,\ldots,c_N$ in even degrees.
Only $(4,1)$ can contribute to degree five. The outgoing $d_2$ kills
$(x_a^2)^*$ because $\mathrm{Sq}^2x_a=x_a^2$. For $a<b$ the incoming
$d_2$ kills $(x_ax_b)^*$ because $\mathrm{Sq}^2(x_ax_b)=x_a^2x_b+x_ax_b^2$.
These expressions are independent for distinct pairs.
The splitting principle gives $\mathrm{Sq}^2c_2=c_1c_2+c_3$ by applying
the Cartan formula to products of two Chern roots. For $\SU(N\ge3)$
the class $c_3$ kills $c_2^*$ by the incoming differential. For $\SU(2)$
the class $c_2^*$ survives. There is no higher incoming differential
to $(4,1)$, its outgoing $d_3$ has zero target and its $d_4$ maps torsion
to $E^4_{0,4}=\ZZ$. This target is unchanged since its potential sources
$(2,3)$ and $(3,2)$ vanish. Higher outgoing targets have negative first
index. There is one filtration degree and hence no extension to decide.
The calculation also applies to a pure circle (omit all the $c_j$) and
to several special-unitary factors (each contributes its own $c_j$).

In particular $\Omega^{\Spin}_5(BU(1))=0$
\cite[\S3.3, (3.19)]{GEM}. For the four Standard Model groups above,
Davighi, Gripaios and Lohitsiri give, in order $n=1,2,3,6$,
$\ZZ/2,0,\ZZ/2,0$. Their result for $G_1$ with an independent second
circle, such as $U(1)_{3(B-L)}$, is $\ZZ/2$
\cite[Table~1, \S6.1, (6.7)]{DGL}.
For $G_3\simeq U(3)\times\SU(2)$ and
$G_2\simeq\SU(3)\times U(2)$ the unitary block has
$\mathrm{Sq}^2c_2=c_1c_2+c_3\ne0$, including $U(2)$ where $c_3=0$.
For $G_6=H$ the circle fibration of $BH$ over $BU(3)\times BU(2)$
has Euler class $c_1(E_3)+c_1(E_2)$, the product determinant's Chern
class. Multiplication by this primitive linear polynomial is injective,
so the Gysin sequence gives a polynomial ring modulo this relation and
zero odd cohomology. Put $x=c_1(E_2)=-c_1(E_3)$. The images
$x c_2(E_2)$ and $x c_2(E_3)+c_3(E_3)$ of the two second Chern classes
under $\mathrm{Sq}^2$ are independent, leaving no survivor.

Each surviving $\ZZ/2$ in this list comes from a weak $\SU(2)$ with a
retraction. A unit instanton on $S^4$ times a periodic spin circle
represents the generator. Paired nonzero Dirac modes on this product
leave the sign $(-1)^{T_{\rm weak}(R)}$, with doublet index one.
In $G_2,G_6$ descent gives $(-1)^{q}=(-1)^{2j}$ at integer
hypercharge $q=6Y$ and weak isospin $j$. Since integer isospins
have even index, reduction of the mixed cubic $\sum qT_j=0$ modulo
two gives even total weak index. For each $\SU(N\ge3)$ long root use
$K=\operatorname{diag}(1,-1,0,\ldots)$ and
$J=\operatorname{diag}(1,1,-2,0,\ldots)$ in Hermitian convention.
The two matrices commute, $\exp(i\pi J)$ is the root centre, and the
polarized cubic gives $\frac12\tr_R(JK^2)=0$. Decomposing into
$J$-weights and root isospins yields the same parity argument.
For these groups the continuum criterion consequently adds to the flat
conditions precisely the vanishing of the linear trace on each circle,
as required by the mixed gauge--gravitational polynomial. This degree-five
calculation concerns the displayed groups with ordinary spin.

\begin{lemma}[Restriction to a simply connected derived subgroup]
\label{lem:derived-bordism}
Let $G$ be compact and connected and suppose that $H=[G,G]$ is simply
connected. Then $\Omega^{\mathrm{Spin}}_5(BH)\to\Omega^{\mathrm{Spin}}_5(BG)$
is onto.
\end{lemma}
\begin{proof}
Put $A=G/H$, a torus. The fibration $BH\to BG\to BA$ has a section.
Indeed, for a maximal torus $T_H\subset H$ take $T=Z(G)^0T_H$ in $G$.
Then $T\cap H=T_H$ since $Z(G)^0\cap H\subset Z(H)\subset T_H$.
The surjection $T\to A$ with connected kernel thus splits on integral
cocharacter lattices, giving a homomorphism $A\to T\to G$. The map
$BH\vee BA\to BG$ given by the fibre and this section is 5-connected.
To see this, $BH$ is 3-connected ($\pi_2H=0$) and $BA$ is 1-connected.
Choose based CW models with positive-dimensional cells starting in
degrees four and two. Their product has no cells relative to the wedge
below degree six. Thus through degree four the homotopy groups of the
wedge are the direct sums from both factors. The split homotopy sequence
of the fibration identifies those sums with the homotopy groups of $BG$.
In degree five the factor subgroups still surject onto $\pi_5(BG)$ by the
same sequence. Relative CW approximation for the resulting 5-connected
map gives a model with relative cells only in dimensions at least six.
Connectivity of spin bordism gives a surjection from the wedge in degree five.

For $A=U(1)^k$, $\Omega_5^{\mathrm{Spin}}(BA)=0$. In the spin
Atiyah--Hirzebruch spectral sequence the only candidate is $(4,1)$.
Writing $x_j$ for the degree-two generators, the outgoing $d_2$ removes
the duals of $x_j^2$ by $\mathrm{Sq}^2x_j=x_j^2$.
The incoming $d_2$ removes the duals of $x_ix_j$ ($i<j$), since
$\mathrm{Sq}^2(x_ix_j)=x_i^2x_j+x_ix_j^2$ are independent and integral
homology in degree six reduces onto mod-two homology. The differential
rules are recalled in \cite[\S\S3,4.2]{DGL}. Wedge additivity and
$\Omega_5^{\mathrm{Spin}}(\mathrm{pt})=0$ yield the assertion.
\end{proof}

The same bordism generation statement need not hold for semisimple
quotients. For $G=SO(3)\times SO(3)$ the characteristic number
$\int_Y w_2(E_1)w_3(E_2)$ vanishes on bundles lifting to the spin
cover and on every $T^5$: each degree-two class on $T^5$ lifts
integrally, so $\mathrm{Sq}^1 w_2=w_3=0$ for an oriented bundle.
To see a nonzero number take the spin manifold
$Y=\mathbb{RP}^3\times T^2$ with degree-one generators $a,u,v$
modulo two. For $s=u,v$ take the oriented sum of three sign lines
with first classes $a,s,a+s$. Its second and third classes are
$a^2+as$ and $a^2s$, respectively. For the two triples in this order
the product integrates to $\int_Y a^3uv=1$. This is an obstruction
to generating all bordism classes by the tested backgrounds.
Every irreducible representation of $SO(3)\times SO(3)$ has real type,
so this characteristic number by itself supplies no anomalous Weyl
spectrum. Appendix~\ref{sec:p1e-visibility} computes the quotient by torus histories and gives a Weyl spectrum that detects it for a different central quotient.

\section{Fifth spin bordism of \texorpdfstring{$BPSU(n)$}{BPSU(n)}}\label{supp:psu}

We show $\Omega_5^{\rm Spin}(BPSU(n))=0$ for every $n\ge2$. Write $X=BPU(n)$, using $PU(n)\simeq PSU(n)$. By Gu's presentation of the integral cohomology \cite[Theorem~1.1 and Remark~1.2.1]{Gu}, $H^2(X)=0$, $H^3(X)=\ZZ/n\langle t\rangle$, $H^4(X)=\ZZ$, $H^5(X)=0$, and the torsion of $H^6(X)$ is $\ZZ/\gcd(n,2)\langle t^2\rangle$; for even $n$ the class $t^2$ is not divisible by two. In the spin Atiyah--Hirzebruch spectral sequence the coefficient groups in degrees $0,\ldots,5$ are $\ZZ,\mathbb F_2,\mathbb F_2,0,\ZZ,0$. From the integral row, $d_2$ is reduction modulo two followed by the dual of $Sq^2$; from the row $q=1$ it is the dual of $Sq^2$ \cite[\S3]{DGL}. The universal coefficient theorem and simple connectivity of $X$ give $H_i(X;\ZZ)=0,\ZZ/n,0,\ZZ,\ZZ/\gcd(2,n)$ for $i=1,\ldots,5$, so in total degree five only $(p,q)=(5,0),(4,1),(3,2)$ occur.

\emph{Even $n$.} Let $x$ be the nonzero class of $H^2(X;\mathbb F_2)$ and $y$ the reduction of $t$. The cocharacter $z\mapsto[\operatorname{diag}(z,1,\ldots,1)]$ generates $\pi_1PU(n)$, so $x$ pulls back to the generator of $H^2(BU(1);\mathbb F_2)$ and $Sq^2x=x^2\neq0$; the outgoing $d_2$ kills $E^2_{4,1}$. Since $t^2$ is indivisible, $y^2\neq0$, and $Sq^1Sq^2y=Sq^3y=y^2$ gives $Sq^2y\neq0$; hence $d_2:E^2_{5,1}\to E^2_{3,2}$ is onto. Because $H_4(X;\ZZ)$ is torsion-free, $H_5(X;\ZZ)\to H_5(X;\mathbb F_2)$ is an isomorphism, and $d_2:E^2_{5,0}\to E^2_{3,1}$ is an isomorphism. This exhausts the diagonal.

\emph{Odd $n\ge3$.} The fibration $B\ZZ/n\to B\SU(n)\to X$ is a mod-two equivalence. Integral $H_5(X)$ and mod-two $H_3(X)$ vanish. The remaining $E^2_{4,1}$ is hit by $d_2:E^2_{6,0}\to E^2_{4,1}$, because $Sq^2\bar c_2=\bar c_3\neq0$ on $B\SU(n)$ and integral $H_6(X)$ surjects onto mod-two homology.

Hence every graded piece in degree five vanishes, with no assumption that bundles lift to $\SU(n)$. A genuine $PSU(n)$ spectrum has zero linear trace; if its cubic vanishes, its exponentiated eta invariant is a bordism character and therefore trivial.

\section{Torus histories and the continuum anomaly}\label{sec:p1e-visibility}
Throughout, a spin structure and a principal gauge bundle are independent choices.
We first compute the subgroup represented by histories of a fixed four-torus.
We then evaluate a fermion character on the quotient and give a finite test
for which characters genuine Weyl spectra can realize.

\subsection{The image of torus histories}\label{subsec:p1e-histories}
Write $\Omega_j=\Omega_j^{\Spin}$, $A=\pi_1(G)$ and $G_{\rm sc}$ for the simply
connected cover of $[G,G]$. Let $I$ be the product of one long-root
$\SU(2)$ in each simple factor of $G_{\rm sc}$. The universal covering extension of $G$ with kernel $A$ gives a fibration
\[
 BG_{\rm sc}\longrightarrow BG\xrightarrow{\,b\,}K(A,2).
\]
Indeed the universal covering group is $G_{\rm sc}$ times a real vector space.
The class $b(P)$ is the obstruction to lifting $P$ to that cover.

Let $P$ be any bundle on $X=T^4\times S^1$ with any spin structure.
For a maximal torus $T\subset G$ the cocharacter lattice $\pi_1(T)$
surjects onto $A$. Since $H_1(X;\ZZ)$ and $H_2(X;\ZZ)$ are free,
$b(P)$ lifts to $H^2(X;\pi_1(T))$. This lift specifies all ten fluxes,
including the four involving the time circle. The map of the resulting
torus bundle to $BG$ agrees with $P$ up to homotopy on the three-skeleton:
the third Postnikov stage of $BG$ is $K(A,2)$.

To extend this factorization, take the map $W=BI\vee BT\to BG$ given
separately on the two summands. The first cells of $BI\times BT$
relative to $W$ are in dimension six. Thus $\pi_4(W)\to\pi_4(BG)$ is
an isomorphism and $\pi_5(W)\to\pi_5(BG)$ is onto. Here $BT$ has no
homotopy in these degrees and the long-root connectivity lemma
(Lemma~\ref{lem:connect}) gives precisely these two assertions for $BI\to BG_{\rm sc}$.
It follows that the homotopy fibre of $W\to BG$ has
$\pi_3=\pi_4=0$. After lifting on the three-skeleton as above, these
are the only obstruction groups for the remaining cells. We have
therefore lifted the classifying map of the original clutched bundle
to $W$, even when $b(P)\ne0$.

Reduced bordism of the wedge is the direct sum of its two branches.
The spin coefficients in degrees zero through five are, in order,
$\ZZ,\ZZ/2,\ZZ/2,0,\ZZ,0$. For a torus $T$, the only possible
degree-five entry of the spin Atiyah--Hirzebruch spectral sequence
is $E^2_{4,1}=H_4(BT;\ZZ/2)$. Write $x_i$ for the reductions of
the universal circle classes. By the spin $d_2$ formulas
\cite[(3.14)--(3.16)]{DGL}, the outgoing differential pairs against
$\mathrm{Sq}^2 x_i=x_i^2$. For $i<j$, the incoming integral
differential pairs against
$\mathrm{Sq}^2(x_ix_j)=x_i^2x_j+x_ix_j^2$; a cycle dual to
$x_i^2x_j$ lifts integrally in degree six. Thus $\Omega_5(BT)=0$.
It follows that each torus history lies in the image from $BI$.

The cells of $BI=\prod_i\mathbb{HP}^\infty$ through dimension seven
form $\bigvee_iS^4$. In spin bordism its degree-five generators are
the individual unit instantons on $S^4$ times a circle with periodic
spin structure, by $\widetilde\Omega_5(S^4)=\Omega_1(*)=\ZZ/2$.
Pulling back the instanton by the degree-one collapse $T^4\to S^4$
gives the same class: the inverse image of a regular point, with the
normal framing from the collapse chart, times the periodic circle
represents the generator of $\Omega_1(*)$. Thus all these classes
occur on product five-tori. Since $BI\to BG_{\rm sc}$ is 5-connected by long-root
connectivity, it induces a surjection on $\Omega_5$ by connectivity of
spin bordism. We obtain
\begin{equation}
 \mathcal H_G=\im\bigl(\Omega_5(BI)\to\Omega_5(BG)\bigr)
             =\im\bigl(\Omega_5(BG_{\rm sc})\to\Omega_5(BG)\bigr).
 \label{eq:p1e-history-image}
\end{equation}
When the local polynomial vanishes, the character on the $i$th generator is
$(-1)^{T_i(R)}$: on the instanton product the nonzero Dirac eigenvalues
pair, and the kernel parity is the four-dimensional index modulo two.

\subsection{The quotient by torus histories}\label{subsec:p1e-quotient}
Write $F=BG_{\rm sc}$, $E=BG$, $B=K(A,2)$ and $\Omega_j=\Omega_j^{\Spin}$; all bordism groups use an ordinary spin structure independent of the gauge bundle. The fibration $F\to E\xrightarrow{b}B$ is that of Appendix~\ref{subsec:p1e-histories}, and $\mathcal H_G$ is identified in \eqref{eq:p1e-history-image}.

\paragraph{Relative comparison and the connecting homomorphism.}
Use a based CW model of $B$ with one vertex and no one-cells, and use the
homotopy cofibre $E/F$ for the pair. Filter $E$ by the preimages of the
base skeleta and take homology relative to the fibre over the vertex.
Over each open $p$-cell the fibration is trivial. The cellular groups at
the first page have one copy of $H_q(F;\ZZ)$ per relative $p$-cell,
and their first differential is the cellular boundary with fibre
transport. As $B$ is simply connected this gives
\[
 E^2_{p,q}=H_p(B,*;H_q(F;\ZZ))
       \ \Longrightarrow\ H_{p+q}(E,F;\ZZ).
\]
The columns $p=0,1$ vanish. Since $F$ is 3-connected, its first
possible positive row is $q=4$. Up to total degree five, only the
row $q=0$ occurs. For $p\le6$ a differential out of $(p,0)$ hitting
any positive row would have length at least five and end in column
at most one. No differential enters the bottom row. Projection
$\bar b:E/F\to B$ thus induces the edge isomorphism in degrees
at most five and the edge surjection in degree six. The extra
possible term $(2,4)$ in degree six does not affect this surjection.

The reduced integral homology of the mapping cone of $\bar b$ is
therefore zero through degree six, by the exact sequence of the cone.
The same holds with every constant coefficient group by the universal
coefficient sequence. Since $\Omega_q(*)=0$ for $q<0$, the reduced
Atiyah--Hirzebruch spectral sequence gives zero spin bordism of this
cone through degree six. Its exact sequence then gives an isomorphism
$\Omega_5(E,F)\xrightarrow{\sim}\widetilde\Omega_5(B)$.

The boundary $\partial:\Omega_5(E,F)\to\Omega_4(F)$ has image the
kernel of $\Omega_4(F)\to\Omega_4(E)$. This kernel is zero integrally.
Indeed the point splits off, and the first possible positive term of
the reduced spin sequence of $F$ is $(4,0)$. It has no incoming or
outgoing differential. Thus $\Omega_4(F)=\Omega_4(*)\oplus H_4(F;\ZZ)$,
a free group, since Hurewicz identifies $H_4(F;\ZZ)$ with
$\pi_4(F)=\pi_3(G_{\rm sc})$, free on the simple factors. For the finite central
isogeny $G_{\rm sc}\times T_0\to G$, with $T_0=Z(G)^0$, the fibre on classifying
spaces is the classifying space of the finite kernel. Its positive
rational homology vanishes by transfer. The isogeny is therefore a
rational homology equivalence on classifying spaces and, by comparison
of their rationalised spin spectral sequences, a rational bordism
isomorphism. The inclusion of $BG_{\rm sc}$ in $B(G_{\rm sc}\times T_0)$ has a
retraction. Consequently $\Omega_4(F)\to\Omega_4(E)$ is injective
rationally and hence on its free integral source. The pair sequence
now reads
\begin{equation}
 0\longrightarrow\mathcal H_G\longrightarrow\Omega_5(BG)
   \xrightarrow{b_*}\widetilde\Omega_5(K(A,2))\longrightarrow0 .
 \label{eq:p1e-supp-exact}
\end{equation}
The last arrow is the one induced by the obstruction map, by
naturality of the edge map and of the two cofibre sequences.

\paragraph{Computation of the quotient.}
Choose a decomposition $A=\bigoplus_i A_i$ into free and finite
cyclic summands. Put $X_i=K(A_i,2)$. The two projections retract
the suspended inclusion of $X\vee Y$ into $X\times Y$ (use the
suspension pinch to add the projections). Its cofibre is the suspended
smash. Iterating gives a stable splitting with one summand for each
nonempty smash of distinct $X_i$. Each $X_i$ has positive cells
only in dimensions at least two. Connectivity of spin bordism
therefore excludes smashes of three or more factors from degree five.

For one free factor use $X_i=BU(1)$ and the torus calculation of Appendix~\ref{subsec:p1e-histories}, which gives $\Omega_5(BU(1))=0$. For $X_i=K(\ZZ/n,2)$, $n\ge2$, apply \eqref{eq:p1e-supp-exact} to $G=PSU(n)$, for which $A=\ZZ/n$: the map $\Omega_5(BPSU(n))\to\widetilde\Omega_5(K(\ZZ/n,2))$ is onto. Appendix~\ref{supp:psu} proves $\Omega_5(BPSU(n))=0$ for every $n\ge2$ by a direct Atiyah--Hirzebruch computation from the integral cohomology of $BPU(n)$, which does not use the present subsection. Hence $\widetilde\Omega_5(K(\ZZ/n,2))=0$, and single factors contribute nothing.

For $Z=X_i\wedge X_j$ use reduced groups. Hurewicz gives
$H_2(X_i;\ZZ)=A_i$ and $H_3(X_i;\ZZ)=0$ follows from a Moore-space
construction: start with $S^2$ for a free factor or attach a single
three-cell of degree $n$ for a cyclic factor, then kill higher homotopy
by cells of dimension at least four. The reduced integral K\"unneth
sequence thus gives
\[
 H_4(Z;\ZZ)=A_i\otimes A_j,\qquad
 H_5(Z;\ZZ)=\operatorname{Tor}^{\ZZ}_1(A_i,A_j).
\]
There are no reduced groups in degrees below four. In total degree
five, the integral $(5,0)$ term admits no differential in either
direction. The only other term is
$E^2_{4,1}=(A_i\otimes A_j)\otimes\mathbb F_2$. When nonzero, it is
one-dimensional and its dual is generated by $xy$, the exterior
product of the two nonzero degree-two mod-two classes. The integral
$d_2$ from $(6,0)$ pairs with $\mathrm{Sq}^2$ after reduction of
its homology input \cite[(3.14)--(3.16)]{DGL}. Represent that input
by the image of $\mathbb{CP}^2\times S^2$ under the two maps
$K(\ZZ,2)\to X_i,X_j$ induced by $1\mapsto 1$, followed by passage
to the smash. Its pulled-back classes $u,v$ are reductions of
the integral hyperplane and sphere classes. The Cartan formula gives
\[
 \big\langle \mathrm{Sq}^2(uv),[\mathbb{CP}^2\times S^2]\big\rangle
 =\big\langle u^2v,[\mathbb{CP}^2\times S^2]\big\rangle=1.
\]
Here $\mathrm{Sq}^1u=\mathrm{Sq}^1 v=v^2=0$ on the testing manifold.
No assertion about $\mathrm{Sq}^1x$ or $\mathrm{Sq}^1y$ in $Z$ is
needed. The test uses ordinary integral homology in the row $q=0$.
Thus $(4,1)$ dies and spin bordism of the smash in degree five has
the single graded piece $\operatorname{Tor}^{\ZZ}_1(A_i,A_j)$.
Together with the stable splitting this excludes additive extension
ambiguities in the computation of the quotient. Free--free and
free--finite pairs contribute zero. Two finite summands of orders
$m,n$ contribute $\ZZ/\gcd(m,n)$, by the resolution of $\ZZ/m$
with differential multiplication by $m$. This gives
\[
 Q_G\cong\bigoplus_{1\le i<j\le s}\ZZ/\gcd(n_i,n_j)
\]
for the $s$ finite summands. The map in \eqref{eq:p1e-supp-exact}
is natural, while the displayed coordinates use the chosen cyclic
decomposition. The quotient calculation requires no splitting of that
short exact sequence.

\paragraph{The character on the quotient.}
With $Z=F_{\rm gauge}/(2\pi i)$, the six-form index polynomial is
$\tr_R(dR(Z)^3)/6-p_1(T)\tr_R(dR(Z))/24$.
The full cubic and the linear trace hypotheses make it identically
zero. The Atiyah--Patodi--Singer formula then gives a character on
$\Omega_5(BG)$, in the convention
$\chi_R=\exp[-i\pi(\eta_{\rm spec}+\dim\ker D_5)]$
\cite[Section~2.2]{Witten26}\cite[(2.14), (2.17)--(2.20)]{GEM}.
For a unit root instanton on $S^4$ pulled back to
$S^4\times S^1_{\rm per}$, a nonzero four-dimensional mode of absolute
eigenvalue $\mu$ is paired by chirality. At circle momentum $p$ the
associated five-dimensional eigenvalues are
$\pm\sqrt{\mu^2+p^2}$. On a chiral zero mode the momenta occur in
opposite pairs with only $p=0$ unpaired. Thus $\eta_{\rm spec}=0$ and
$\dim\ker D_5\equiv\operatorname{ind}D_4^+\equiv T_i(R)\pmod2$,
by the index theorem with doublet index one. Even root indices make
$\chi_R$ trivial on $\mathcal H_G$, and exactness gives a unique
character on $Q_G$. Its triviality is equivalent to unit phase on
all closed ordinary-spin five-manifolds with a $G$-bundle.

One can also read off the rank of $\mathcal H_G$. In a presentation
$G=(G_{\rm sc}\times T_0)/\Gamma$, only factors $\Sp(n)$ whose centre is missed
by $\Gamma$ contribute, with $n=1$ including $\SU(2)$. Every non-symplectic
simple Lie type has its long root in an $A_2$ subsystem: use adjacent
roots in the simply laced types of rank at least two, long roots
$e_1-e_2,e_2-e_3$ in $B_{n\ge3}$, the long $\Delta_4$ in $F_4$, and the
long $A_2$ in $G_2$. Its generator factors through $B\SU(3)$, whose
fifth bordism vanishes \cite[\S3.4, (3.25)]{GEM}. For a symplectic
factor hit by $\Gamma$, multiply the first-coordinate root centre
$\operatorname{diag}(-1,1,\ldots,1)$ by an element of $\Gamma$
projecting to $-1$ in this factor. Its class in $G$ now belongs to the
connected commuting image of $\Sp(n-1)$ on the complementary
coordinates times the remaining factors. This element has order at most
two, so in a maximal torus of that image it equals $\lambda(-1)$ for
some cocharacter $\lambda$. The root together with $\lambda$ therefore
extends across $(\SU(2)\times U(1))/\ZZ_2=U(2)$. Here $\Omega_5(BU(2))=0$:
in its sole possible term $(4,1)$ the part dual to $c_1^2$ dies by
the outgoing square of $\bar c_1$, and the part dual to $c_2$ by the
incoming square $\mathrm{Sq}^2\bar c_2=\bar c_1\bar c_2$ from integral
degree six. Finally each symplectic factor missed by $\Gamma$ splits
off from $G$. Its root induces an isomorphism on fifth bordism by the
sphere quotients $\Sp(j)/\Sp(j-1)=S^{4j-1}$, $j\ge2$.
Projection to these direct factors detects and splits all surviving
copies of $\ZZ/2$.

\paragraph{A test manifold for each finite pair.}
For cyclic orders $m,n$ with $g=\gcd(m,n)>1$, take
$Y=L(g,1)\times S^1\times S^1$ with product spin structure; the
lens space is framed by its description as a quotient of $\SU(2)$
by one-sided translations. Let $u,v$ be the two integral circle
classes and let $h_q\in H^1(L(g,1);C_q)$ send a generator to $q/g$
for $q=m,n$. Prescribe the two components of $b(P)$ by
$B_m=h_mu,\ B_n=h_nv$, and all others by zero. The sole possible
lifting obstruction on $Y$ comes from the first Postnikov class in
$H^5(K(A,2);\pi_4BG_{\rm sc})$. This is torsion: $\pi_4BG_{\rm sc}$ is free of finite
rank and $K(A,2)$ has finite type and rational cohomology polynomial on
the degree-two free generators. Its pullback vanishes in the free group
$H^5(Y;\pi_4BG_{\rm sc})$, so a $G$-bundle realizing the prescription exists.
Its class in the quotient is independent of the chosen lift by
\eqref{eq:p1e-supp-exact}.

With $\beta_n$ the integral Bockstein and $\rho_m$ reduction modulo
$m$, consider the characteristic number in $\mathbb Q/\ZZ$ given by
\[
 \frac1m\big\langle B_m\smile\rho_m(\beta_n B_n),[Y]\big\rangle .
\]
On the lens space $\beta_n:H^1(L(g,1);C_n)\to H^2(L(g,1);\ZZ)=C_g$
is an isomorphism by the coefficient sequence and $g\mid n$.
Integrating over the two circles therefore evaluates $h_m/m$ on the
Poincar\'e dual of $\beta_nh_n$, a generator of $C_g$. The result has
exact order $g$. The corresponding characteristic numbers for all
other pairs vanish. These bundles give one generator of each summand,
so after the local and root tests one evaluation per nontrivial pair
suffices for a specified Weyl spectrum.

\paragraph{The adjoint orthogonal group.}
For $PSO(4k)$, $k\ge2$, the two central obstructions give $Q_G=\ZZ/2$.
The long root of type $D_{2k}$ factors through $\SU(3)$, so
$\Omega_5(BPSO(4k))=Q_G$. There is an elementary way to see why every
fermion has unit phase even on its generator. In $SO(4k)$ reflect one
axis in each of the $2k$ rotation planes. The resulting matrix has
determinant one and square one, and its image $n$ in $PSO(4k)$ inverts
the maximal torus. It follows that each irreducible has the same character as its dual,
since every element lies in a maximal torus. For an irreducible let $B$ be its nondegenerate
invariant complex bilinear form. If $v$ spans the highest weight line,
$nv$ spans the opposite line, and $B(v,nv)\ne0$ by the perfect pairing
of opposite weights. Invariance gives $B(nv,v)=B(v,n^2v)=B(v,nv)$,
forcing $B$ to be symmetric by Schur's lemma. Its compact real form
defines an orthogonal representation. Padding it by neutral fermions
reduces its phase to that of the defining vector of $SO(M)$, $M\ge8$,
with zero local polynomial and $\Omega_5(BSO(M))=0$
\cite[(3.68)]{GEM}. Neutral padding has unit phase since $\Omega_5(*)=0$.

For $PSO(8)$ the generating dominant weights are $\omega_2,2\omega_1,
2\omega_3,2\omega_4,\omega_1+\omega_3+\omega_4$: a minimal neutral
word in the three nonzero central characters is an equal pair or the
triple of distinct characters. The corresponding dimensions are
$28,35,35,35,350$ and the root indices are $12,20,20,20,300$.
The orthogonal factorization settles every reduced monomial in the
decision test below. For $k=1$ the two factors of
$PSO(4)=SO(3)\times SO(3)$ have only integer isospin, so their
tensor products are again real.

\subsection{Two spin backgrounds for the trifundamental}\label{subsec:p1e-witnesses}
Write $\chi_V=\exp[-i\pi(\eta_{\rm spec}+h_0)]$, where $\eta_{\rm spec}$
is the APS spectral asymmetry and $h_0$ the complex kernel dimension
\cite[\S2.2]{Witten26}. For the representation
$V=\mathbf2\boxtimes\mathbf2\boxtimes\mathbf2$ of $H=\SU(2)^3/K$,
$K=\{(s_i)\in\{\pm1\}^3:\prod_i s_i=1\}$, the full continuum character is due to
Lee--Ohmori--Tachikawa \cite[\S4.2 and App.~B.3]{LOT2021}.
Brennan and Sheckler also discuss detection on a mapping torus
\cite[\S4.1, following (4.6)]{BS2023}.

\paragraph{Simultaneous conjugation on the two spheres.}
Equip $X=\mathbb{CP}^1\times\mathbb{CP}^1$ with the round product metric.
Simultaneous conjugation $f$ preserves orientation and the unique spin
structure. At a fixed point its derivative reverses two orthogonal tangent
coordinates, so either spin lift squares to $-1$ there and hence everywhere.
Let $Q$ be the product of the unit circle bundles of the two pullbacks of
$\mathcal O(1)$. Extend $Q$ to $H$ along the cocharacters
$h=(1,1,0)/2$, $k=(1,0,1)/2$, whose lifted endpoints lie in $K$.
Conjugation induces $c(qu)=c(q)u^{-1}$ on $Q$, $c^2=1$.
For $w=\left(\begin{smallmatrix}0&1\\-1&0\end{smallmatrix}\right)$ and
$n=[(w,w,w)]$, the map $[q,g]\mapsto[c(q),ng]$ is well defined
because $n$ inverts the Cartan. It preserves the monopole connection and
defines the clutch on $Y_f$. Its square acts on $V$ as $-1$, so the
combined spin and gauge action $U$ squares to $+1$.

The weight $\epsilon=(\epsilon_1,\epsilon_2,\epsilon_3)$, $\epsilon_i=\pm1$,
gives the line $\mathcal O(q,r)$ on $X$, with
$q=(\epsilon_1+\epsilon_2)/2$ and $r=(\epsilon_1+\epsilon_3)/2$.
On a single sphere the two chiral kernels have dimensions
$\max(q,0)$ and $\max(-q,0)$, the dimensions of
$H^0(\mathcal O(q-1))$ and $H^1(\mathcal O(q-1))$.
Since the product Dirac square is the sum of the two squares, the only
fibre zero modes come from $(+++)$ and $(---)$, one of positive
four-dimensional chirality from each. The involution $U$ exchanges
them, leaving a one-dimensional fixed subspace.
For a positive eigenvalue $\mu^2$ of $D_X^2$, the operator $D_X/\mu$
identifies the two chiralities at fixed $U$-eigenvalue. Thus the product
Dirac eigenvalues at temporal momentum $p$ are
$\pm\sqrt{\mu^2+p^2}$. On the fibre kernel the temporal momenta are
integer or half-integer multiples of the circle frequency according to
the $U$-sign. Each set is symmetric, and only the fixed line contains
$p=0$. We obtain $\eta_{\rm spec}=0$, $h_0=1$ and $\chi_V(Y_f)=-1$
for either spin lift.

Independently, unfold each pair of opposite weights to one line on the
twofold cover $X\times S^1$. On the second turn, transport the other
component by $U$. This unitary identification intertwines the Dirac
operators, since the two seam conditions compose to $U^2$. Relative to
the product trivialization, the lifted spin structure on the circle is
bounding (spin lift squared $=-1$) and line holonomy is $-1$ (gauge
lift squared $=-1$). Fill each line problem over $X\times D^2$.
Extend the disk connection to give a normalized curvature form $u$
of integral $1/2$, using a multiple of $i s(\rho)d\theta$ with $s=0$
near the origin and constant on a boundary collar. The product metric
has $p_1=0$ as a form, since the curvature square on each surface
vanishes. For $a,b$ the unit-area sphere forms, APS gives
\[
  \int_{X\times D^2}[\widehat A\,\mathrm{ch}]_6
     =\frac16\int(qa+rb+u)^3=\frac{qr}{2}.
\]
For $\epsilon_1=+1$ the four representatives have bidegrees
$(1,1),(1,0),(0,1),(0,0)$. Exponentiating their sum with $-2\pi i$
gives $-1$ directly from the four fillings.

\paragraph{A product of a lens space and two circles.}
On $Y=\mathbb{RP}^3\times S_s^1\times S_t^1$ take periodic spin along
$t$, and any spin choices on the other factors. Write
$g\in S^3=\SU(2)$ on the universal cover $S^3\times\RR^2$ and let
$\ell(g)=-g$. With $I=i\sigma_z$, $J=i\sigma_x$ the lifted gauge
transitions for $\ell$ and the unit translations in $s,t$ are
\[
 h_\ell=(1,I,I),\qquad h_s(g)=(g,J,1),\qquad h_t=(1,J,J).
\]
The defects in $\ell^2,[\ell,s],[\ell,t],[s,t]$ are respectively
$(+,-,-),(-,-,+),(+,-,-),(+,+,+)$, all in $K$.
The second relation uses $h_s(-g)$, giving the minus sign in the
first component. Thus these data define an $H$-bundle.
Use any connection on the first adjoint bundle over
$X'=\mathbb{RP}^3\times S_s^1$, pulled back to $Y$, and the flat
connections on the other two. They give a connection on the specified
$H$-bundle by the Lie algebra isomorphism with the three adjoint factors.
The parallel time holonomy on $V$ is the involution $1\otimes J\otimes J$.
Only its $+1$ eigenbundle $E_+$ on $X'$ has zero temporal momentum.
The chiral pairing used above consequently gives
$\chi_V(Y)=(-1)^{\operatorname{ind}D^+_{X'}(E_+)}$.

On the double cover $S^3\times S_s^1$ the first doublet is clutched
by the identity $g\mapsto g$ of $\SU(2)$. Its second Chern number is
$\pm1$, since the transgression of $c_2$ is a generator of
$H^3(\SU(2);\ZZ)$ and the clutch has degree one. The transgression
is an isomorphism in these first positive degrees by contractibility of
the universal total space. The positive flavour eigenspace of $J\otimes J$
has dimension two, and the remaining constant $s$-transition on it is
homotopic to the identity in $U(2)$. The pulled-back $E_+$ therefore
has index $\pm2$ by the four-dimensional index theorem ($p_1=0$).
The integral of its index form doubles under the cover, so its index on
$X'$ is $\pm1$. This gives $\chi_V(\mathbb{RP}^3\times T^2)=-1$.

The characteristic number gives a second evaluation on this bundle.
Write $a,s,t$ for the mod-two degree-one generators in factor order.
The four deck relations above determine the coefficients of
$a^2,as,at,st$ in the three adjoint lifting obstructions. They give
\[
  w_2(E_1)=as,\qquad x=w_2(E_2)=a^2+a(s+t),\qquad
  y=w_2(E_3)=a^2+at .
\]
Then $\mathrm{Sq}^1y=a^2t$, because $\mathrm{Sq}^1a=a^2$ and $s,t$
lift integrally. Thus $\langle x\,\mathrm{Sq}^1y,[Y]\rangle
=\langle a^3st,[Y]\rangle=1$.
The Euler-class origin of this sign is the colour--flavour inflow
calculated in \cite[\S3.4.4, (3.60)]{BCD2022}.
For a fixed $H$-bundle one can verify the identification before any
colour gauge-field integration. Enlarge $H$ to
$P=(\SU(2)\times\SU(4))/\langle(-1,-\mathbf1_4)\rangle$
by tensoring the last two doublets. Its cyclic fundamental group leaves
only root generators in fifth spin bordism. The $\SU(4)$ root dies
in $\SU(3)$, and the first root extends through $U(2)$ by
$[(a,z)]\mapsto[(a,\operatorname{diag}(z,z,z^{-1},z^{-1}))]$.
Both classifying spaces have zero fifth spin bordism.
Therefore an extended $P$-bundle bounds. On a filling the index
polynomial of $\mathbf2\otimes\mathbf4$ is $c_3(\mathbf4)$ on local
lifts, equal up to orientation to the Euler polynomial of the
$\mathrm{SO}(6)$ vector $\Lambda^2\mathbf4$. Indeed for roots
$x_i$ with $\sum x_i=0$ its Euler polynomial is
$(x_1+x_2)(x_1+x_3)(x_1+x_4)=c_3(\mathbf4)$, and the sum over
the first doublet cancels all terms involving its Cartan. APS thus
identifies the boundary phase with the differential Euler holonomy
up to inversion. On $H$ the six-vector is $E_2\oplus E_3$ by the
exterior-square identity for a tensor product of two doublets.
Its Euler form vanishes on the two odd-dimensional blocks, and its
integral Euler class is $\beta_{\ZZ}x\,\beta_{\ZZ}y$, since for an
oriented three-plane $e=W_3=\beta_{\ZZ}w_2$. Here $\beta_{\ZZ}$ is
the integral Bockstein. The flat lift to $H^5(B\mathrm{SO}(3)^2;\RR/\ZZ)$
is unique because the real fifth cohomology vanishes. It is the image
of $x\,\mathrm{Sq}^1y$ under $1\mapsto1/2$: the second factor has
integral lift $\beta_{\ZZ}y$, so the connecting map gives the stated
Euler product. Its holonomy is the sign evaluated above.

\paragraph{A split circle and a central identification.}
For five copies of $V$ with charges $q=1,5,-7,-8,9$ under a separate
$U(1)$, the linear and abelian cubic coefficients are $8\sum q$ and
$8\sum q^3$, both zero. Each mixed $U(1)\SU(2)_i^2$ coefficient is
$4\sum q=0$, and the root indices are all $20$. The multiset of
charges differs from its negative. On either of the preceding bundles
with trivial circle field, the five phases multiply to $-1$.

Put $c=[(-1,1,1)]\in Z(H)$ and
$J'=(H\times U(1))/\langle(c,-1)\rangle$. In the universal cover
$\SU(2)^3\times\RR$, the kernel is generated by $K$ at angle zero and
$((-1,1,1),\pi)$ of infinite order, so
$\pi_1(J')=K\oplus\ZZ$. Both $H\times U(1)$ and $J'$ thus have
torus-history quotient $\ZZ_2$. Each root in the embedded $H$ extends
through $U(2)$ by pairing it with a Cartan circle in a second factor
(the two central minus signs belong to $K$). Hence the history subgroup
is zero in both groups. The two projective adjoint bundles extend to
$J'$ since $c$ acts trivially on them. The nonzero pairing just
computed therefore still generates the full fifth group.

For an irrep of $J'$, write $n_i$ for its three highest weights,
$d_i=n_i+1$ and $q$ for its circle charge. Descent requires
$n_1\equiv n_2\equiv n_3\equiv q\bmod2$. For even labels the
representation restricted to $H$ is real and gives unit phase.
For odd labels the opposite-weight calculation on $Y_f$ gives sign
exponent $\prod_i(d_i/2)\bmod2$: sum
$(m_1+m_2)(m_1+m_3)/4$ over $m_1>0$ and all $m_2,m_3$ in the
three weight strings. The symmetric $m_2,m_3$ sums vanish and
$\sum_{m_1>0}m_1^2\equiv d_1/2\bmod2$.
For $T(n)=\binom{n+2}{3}$, the mixed anomaly equation reads
$\sum qT(n_1)d_2d_3=0$, with multiplicities. Divide by four
termwise and reduce modulo two. Even triples contribute zero since
$q$ is even and $T(n_1)=4\sum_{j=1}^{n_1/2}j^2$.
For odd triples $q$ is odd and
$T(n_1)=\sum_{m_1>0}m_1^2\equiv d_1/2\bmod2$, so the resulting
congruence sets the total sign exponent to zero. Every spectrum with
vanishing mixed cubic therefore has unit phase on the derived generator.

\subsection{Central quotients of products of rank-one groups}
\label{subsec:p1e-products}
Let \(G_K=\SU(2)^r/K\) with \(K\subset\mathbb F_2^r\) acting by
central signs. Denote the restricted coordinate functions by
\(u_i\in K^*=\operatorname{Hom}(K,\mathbb F_2)\). For the irrep of
highest weights \(n=(n_1,\ldots,n_r)\), set \(d_i=n_i+1\) and
\(S(n)=\{i:n_i\text{ is odd}\}\). It descends precisely when
\(\sum_{i\in S(n)}u_i=0\), since this sum is its central character in
additive notation. Every descended irrep has zero cubic and linear
traces by weight inversion and semisimplicity.

\begin{proposition}\label{prop:p1e-rank-one}
For a spectrum of descended irreps with multiplicities \(a_n\), the
closed-spin phase is identically one exactly when
\begin{align}
 \sum_n a_n T_i(n)&=0\pmod2\quad(1\le i\le r),
 &T_i(n)&=\binom{n_i+2}{3}\prod_{p\ne i}d_p,
     \label{eq:p1e-rank-one-roots}\\
 B_R&=\sum_{n:\,|S(n)|=3}
 a_n\!\left(\prod_{p\in S(n)}\frac{d_p}{2}\right)b_{S(n)}
       =0\quad\text{in }\bigwedge\nolimits^2 K^* .
     \label{eq:p1e-rank-one-form}
\end{align}
For \(S=\{i,j,h\}\), put \(b_S=u_i\wedge u_j\). Any other pair in
the same triple gives the same form by descent. The group \(G_K\)
therefore admits a Weyl anomaly invisible on all five-tori if and only
if there exist distinct \(i,j,h\) such that \(u_i+u_j+u_h=0\) and
\(u_i,u_j\) are independent.
\end{proposition}

\begin{proof}
The root instantons give \eqref{eq:p1e-rank-one-roots}. To test the
quotient, take \(k,l\in K\) with entries \(0,1\). On
\(X=S^2\times S^2\) give the two spheres fluxes \(k/2,l/2\) in the
quotient torus. The lifted cocharacters close modulo \(K\). Form the
mapping torus of simultaneous complex conjugation and glue by a Weyl
inversion in each factor, as in Appendix~\ref{subsec:p1e-witnesses}.
For \(u\in K^*\), applying \(u\) to the covering obstruction gives
\(x_u\) with fibre value \(u(k)\bar a+u(l)\bar b\), where \(a,b\) are
the two integral unit fluxes and bars mean reduction modulo two. This
determines \(x_u\) since \(H^1(X;\mathbb F_2)=0\). In the Wang sequence
the integral lift of each sphere generator changes by minus twice itself
at the seam. Dividing by two gives
\(\operatorname{Sq}^1\bar a=t\bar a\) and
\(\operatorname{Sq}^1\bar b=t\bar b\) in the mapping-torus filtration,
where \(t\) is the base-circle class. Thus
\[
  \big\langle x_u\operatorname{Sq}^1x_v,[Y_{k,l}]\big\rangle
       =u(k)v(l)+u(l)v(k).
\]
These numbers vanish on product five-tori by integral lifting.
Pairing basis vectors \(k,l\) against dual basis pairs gives the
identity matrix of order \(\binom{\dim K}{2}\). This is the full
dimension of the elementary abelian quotient computed in
Appendix~\ref{subsec:p1e-quotient}, so the \(Y_{k,l}\) generate it
modulo the roots.

If \(|S(n)|\) is even, the tensor product of the invariant antilinear
structures on the factors squares to \(+1\). Its phase is pulled back
from the real vector of an orthogonal group: connectedness ensures
positive determinant, and padding by singlets takes its rank into the
stable range, where \(\Omega^{\Spin}_5(B\mathrm{SO}(N))=0\)
\cite[(3.68)]{GEM}. For odd \(|S(n)|\), all weights \(m\) belong to
pairs \(m,-m\) of distinct weights. Write
\(q=m\cdot k/2,\ p=m\cdot l/2\), both integers by descent. The
gauge lift of conjugation squares to the product of all central minus
signs, hence acts by \(-1\) on this irrep. On the twofold cover each
opposite pair unfolds to a single weight line with bounding spin
circle and holonomy \(-1\). The disk filling in
Appendix~\ref{subsec:p1e-witnesses} gives the APS exponent \(qp/2\)
modulo integers, hence the sign \((-1)^{qp}\). Summing over pairs
gives the total sign \((-1)^{D_n(k,l)}\) with integer exponent
\[
 D_n(k,l)=\frac18\sum_m(m\cdot k)(m\cdot l)
         =\frac14\sum_i k_i l_i T_i(n).
\]
Cross terms vanish by summing opposite single-factor weights. The sum
of their squares on factor \(i\) is \(2\binom{n_i+2}{3}\).

For a factor outside \(S(n)\), the single-factor index is
\(4\sum_{s=1}^{n_i/2}s^2\) and at least one spectator dimension is
even. Thus \(T_i(n)/4\) is even. For singleton support the sole
supported coordinate vanishes on \(K\) by descent. For support of
size at least five, a supported factor has at least four even
spectator dimensions. Its contribution to \(D_n\) is even. For a
triple the two other supported dimensions supply a factor of four.
At odd \(n_i\) one has \(\binom{n_i+2}{3}\equiv d_i/2\bmod2\), by
the binomial formula since \(n_i,n_i+2\) and \(3\) are odd. Hence all
three coefficients \(T_i(n)/4\) have the same parity
\(\prod_{p\in S(n)}(d_p/2)\). Using \(u_h=u_i+u_j\) gives
\(\sum_{p\in S(n)} k_pl_p=k_il_j+k_jl_i\bmod2\). Multiplication
of phases under direct sum yields \eqref{eq:p1e-rank-one-form},
including cancellations between different triples.

An independent coordinate pair in a descended triple realizes its
nonzero form by taking three doublets and all remaining factors trivial.
The three root indices are four. Conversely, in the absence of such a
triple, every \(b_S\) in \eqref{eq:p1e-rank-one-form} vanishes.
\end{proof}

\subsection{Deciding whether a Weyl spectrum detects the quotient}
\label{subsec:p1e-decision}

The input is the root datum of the compact connected group, including its
character lattice, or equivalently the datum together with its standard
compact matrix model over the real algebraic numbers. The following test
decides whether \emph{some} genuine Weyl spectrum has vanishing cubic and
linear traces, even long-root indices, and a nontrivial closed-spin phase.

\begin{enumerate}[label=\arabic*.]
\item Choose irreducibles \(V_1,\ldots,V_s\) generating \(R(G)\) as an
integral algebra. Take the monomials of degree at most three, including
\(1\), in \(v_i=V_i-\dim V_i\). From their weights compute the linear and
cubic trace polynomials on an integral cocharacter basis and the parities
of the long-root indices. Compute an integral basis of the simultaneous
kernel on the free abelian group on these monomials, using Smith normal
form (each evenness condition can be written \(t=2z\)).

\item Expand each basis element as a difference \(P-Q\) of genuine
representations and use the Weyl spectrum \(R=P\oplus\bar Q\). Pad it
with singlets to dimension \(N\ge3\). For a specified spectrum already
passing the trace and root tests, start here with that spectrum.

\item Put \(f=BR:BG\to B\SU(N)\) and let \(C_f\) be its based homotopy
cofiber. Find the rational relative lift \(v_R\in\widetilde H^6(C_f;\mathbb Q)\)
of \(c_3/2\). For generators \(y_j\) of
\(\widetilde\Omega^{\Spin}_6(C_f)\), test
\begin{equation}
       \langle v_R,h(y_j)\rangle\in\ZZ ,
       \qquad h:\widetilde\Omega^{\Spin}_6(C_f)\longrightarrow
                   \widetilde H_6(C_f;\ZZ).
       \label{eq:p1e-integrality}
\end{equation}
Here \(h\) takes the integral fundamental class. A fractional value
identifies a spectrum with an invisible anomaly. If all the values are
integral for every basis spectrum, no such spectrum exists for \(G\).
\end{enumerate}

\paragraph{Why the list suffices.}
The dominant weights are the lattice points of a rational polyhedral
cone. Take a Hilbert basis after dividing by the lineality lattice, lift
it, and add both signs of a basis for that lattice. Tensoring the
irreducibles for these weights produces the irrep of their summed highest
weight once. Every other constituent has the same central weight and
strictly smaller pairing with the sum of the positive coroots. Induction
therefore gives the required algebra generators, including the central
characters of both signs.

A monomial of degree \(d\ge4\) in the \(v_i\) is pulled back from the
external product of \(d\) reduced defining representations on a product
of unitary groups, one group per occurrence. Its Chern character starts
in degree \(2d\), so its full six-form vanishes. The fundamental group
of the product of unitary groups is free, and every long-root restriction
of the external product vanishes because a spectator factor has rank
zero. The cyclic-torsion visibility criterion thus kills its closed
phase on this product and hence on \(G\) by pullback. Its long-root
indices on \(G\) also vanish by the degree-four part of the pulled-back
Chern character. These statements extend to virtual differences by
additivity. Dropping the high-degree monomials preserves all tests.
Relations between the retained monomials can only supply redundant
kernel generators. A vector-like pair \(Q\oplus\bar Q\) has unit phase,
so replacing a virtual difference by the genuine spectrum in step~2
preserves its anomaly. Singlets have zero six-form and
\(\Omega^{\Spin}_5(\mathrm{pt})=0\).

\paragraph{Why the pairing gives the phase.}
The linear trace is the derivative of the determinant character, hence
\(\det R=1\) by connectedness. The cubic test gives
\(f^*(c_3/2)=\operatorname{ch}_3(R)=0\) rationally. Restriction to a
maximal torus is rationally injective: integrating the vertical Euler
class of the flag bundle after pullback multiplies by the Euler
characteristic \(|W_G|\) of its fibre. Hence \(H^5(BG;\mathbb Q)=0\).
The cofiber sequence now gives the existence and uniqueness of \(v_R\).
The boundary from relative spin bordism onto \(\Omega^{\Spin}_5(BG)\)
is surjective because \(\Omega^{\Spin}_5(B\SU(N))=0\) for
\(N\ge3\)~\cite[(3.25)]{GEM}.

A relative cycle carries an \(\SU(N)\) bundle whose boundary reduction
to \(G\) is specified via \(R\). Use a collar connection induced from
this reduction. Its index density is \(c_3/2\), and the boundary
invariant polynomial vanishes identically by the cubic test. Thus the
Chern--Weil cocycle with zero boundary primitive represents the unique
real lift of \(c_3/2\), the image of \(v_R\). The APS formula, with
boundary zero modes included in \(\eta\), gives
\begin{equation}
       \exp(-i\pi\eta_R(\partial y))=
       \exp\!\bigl(-2\pi i\langle v_R,h(y)\rangle\bigr).
       \label{eq:p1e-relative-phase}
\end{equation}
Two lifts of one boundary differ by a closed spin \(\SU(N)\) cycle,
on which the index is integral~\cite[\S2.2]{Witten26}. Surjectivity and
additivity prove the test \eqref{eq:p1e-integrality}.

\paragraph{Computing the integral image.}
For completeness, a finite construction specifies the generators and
pairings in step~3. For \(H=G,\SU(N),\Spin(12)\) use
\(B_{12}H=H^{*12}/H\), the quotient of the twelvefold join by simultaneous
right translation. Connectedness of \(H\) makes the join \(22\)-connected,
so \(B_{12}H\to BH\) is \(23\)-connected. Apply \(R\) in each join
coordinate to model \(f\). The resulting finite cone \(D\to C_f\)
induces an isomorphism on homology through degree seven by the cofiber
sequence, and on spin bordism in degree six by its connective spectral
sequence. The orbit coordinates \(t_i,t_it_jg_ig_j^{-1}\), where
\(\sum_i t_i=1\), separate the right orbits on the support
\(\{i:t_i>0\}\). They realize \(B_{12}H\) as a compact semialgebraic
set. The induced maps and the associated disk and sphere bundles have
semialgebraic descriptions in the same join charts.

Compatible finite triangulations exist~\cite[Theorem~2.2]{OhmotoShiota}.
To find one, enumerate finite complexes and semialgebraic graphs over the
real algebraic numbers and test the homeomorphism and compatibility
conditions by real quantifier elimination. Simplicial approximations to
the maps are obtained by subdivision until the open-star conditions hold.
Thus \(v_R\) can be computed by rational cellular linear algebra.
Normalize \(c_3/2\) by restriction to the circle of weights
\((1,1,-2,0,\ldots,0)\), where it pulls back to \(-x^3\) for the
unit character \(x=c_1\). This fixes its scale because
\(H^6(B\SU(N);\mathbb Q)=\mathbb Q c_3\).

Write \(\xi_{12}\) for the associated spin twelve-plane over
\(B_{12}\Spin(12)\), \(U_{12}\) for its integral Thom class, and
\(Z=\operatorname{Th}(\xi_{12})\wedge D\). Pontryagin--Thom gives
\(\pi_{18}(Z)=\widetilde\Omega^{\Spin}_6(D)\) in this range.
Indeed the rank-\(a\) Thom space smashed with \(D\) is at least
\((a-1)\)-connected, so Freudenthal suspension is an isomorphism in
degree \(a+6\) for \(a\ge12\). The fibre of
\(B\Spin(a)\to B\Spin(a+1)\) is \(S^a\), so the relative cells begin
above degree \(a\). The Thom shift by \(a+1\) puts them above the
required range, and the restricted bundle is \(\xi_a\oplus\mathbf1\).
The finite join model has more than the required connectivity.
The algorithm of Filakovsk\'y, Franek, Wagner and Zhechev
\cite[Theorems~A and~A.1]{FFWZ} returns spherical maps
\(b_j:S^{18}\to Z\) representing generators. Its loop contractions
can be obtained by enumerating disk diagrams for the finitely many
edge generators, since \(Z\) is simply connected.
Orient \(U_{12}\) by evaluation \(+1\) on a fibre. Then
\(\langle b_j^*(U_{12}\times v_R),[S^{18}]\rangle\) is the desired
pairing by the Thom orientation. Every operation terminates on finite
input. The general test establishes decidability, with no efficiency
bound required.

\section{Details for the main text}\label{supp:moved}

\subsection{Proof of the explicit \texorpdfstring{$\Spin(10)$}{Spin(10)} cutoff}\label{supp:spin10}
This is the proof of Corollary~\ref{cor:spin10}.

Use original-spacing units. In Section~\ref{sec:edges} take $\beta(0)=0$ and $\beta'=2{\bf1}_{[1/4,3/4]}*\eta$, where $\eta$ is an even nonnegative smooth probability density supported in $[-1/8,1/8]$. For example, normalize $\exp[-1/(1-64t^2)]$ on $|t|<1/8$ and extend it by zero. Use the tensor corner weights, straight corner transports and weights $\phi_i^2$ in the intrinsic mean on $U(16)/H$, $H=S(\Spin(10))$, with the quotient metric induced by $\langle X,Y\rangle=\operatorname{Re}\tr(X^\dagger Y)$, with unnormalized trace. Project the connection orthogonally in this metric. Split directions $1,2,3,4$ in order with the inherited frames of Section~\ref{sec:current}. For definiteness the rotation can be $C\exp[s\log(C^t\operatorname{diag}(1,-1,-1))]$ using the principal logarithm and the cyclic permutation $C$ of Lemma~\ref{lem:split}.

On the outer domain $\delta\le6\cdot10^{-11}$, \eqref{eq:spatial} bounds the ambient coordinate curvature by $f=311040\pi^2\delta<1/5000$. Conversion to Hilbert--Schmidt norm costs four. Varying a corner ray along one coordinate sweeps total coordinate area at most $\int_0^1 3t\,dt=3/2$. Thus its coset speed is $\le6f$, and coning a word of at most four edges gives diameter $D\le24f$ for the corner cosets.

Here the quotient logarithm has target derivative $\le2$ and half squared distance has base Hessian $\ge I/2$ within $r=1/32$. Indeed the $16\times5$ matrix $M$ of half-spin signs satisfies $M^tM=16I$. Projecting the principal torus eigenangles of a subgroup element by $I-MM^t/16$ gives entries in $(\pi/8)\ZZ$, so an ambient logarithm of Hilbert--Schmidt norm $<\pi/8$ lies in $\mathfrak h$. If horizontal $X,Y$ of norms $\le r$ exponentiate to the same coset, $Z=\log(e^{-X}e^Y)\in\mathfrak h$ has norm $\le4r$. Integrating the differential of $e^Xe^Z$ gives $|X-Y+Z|\le5r(|X-Y|+|Z|)$, forcing equality of $X,Y$ by orthogonality. The horizontal exponential differential differs from identity by $\le r$ in body coordinates, by integrating $\operatorname{Ad}_{e^{-tX}}$. Moving the base adds error $\le2r$ from $\operatorname{Ad}_{e^{-X}}-I$, giving inverse differential norm $\le1/(1-r)$ and Hessian $\ge(1-3r/(1-r))I$.

Each minimizer is within $2D$ of every corner by comparison with a corner and the triangle inequality. Since $6D<r$, strict convexity along a segment joining two minimizers gives uniqueness. The weighted rms distance is $\le D$, so Cauchy--Schwarz bounds the differentiated weights' contribution by $2\pi D$. Write the ambient form in a mean-adapted frame as $A+B$, with $B\perp\mathfrak h$. Differentiating the mean equation gives $|B_\mu|_{\rm HS}\le2(2\pi D+2\cdot6f)\le330f$. Projecting the curvature subtracts $\operatorname{pr}_{\mathfrak h}[B_\mu,B_\nu]$ from the projected ambient curvature. Therefore
\[
 d_0:=a^2\max_{\mu,\nu,x}\|dS(F^A_{\mu\nu})(x)\|_{\rm op}
 \le4f+2(330f)^2\le1189/125000=0.009512.
\]
An exact rational evaluation of the same chain, with $22/7$ as an upper bound for $\pi$, gives the sharper value $d_0<0.00794739$; the cruder bound suffices.
The edge cosets agree under parallel transport. Projection retains the prescribed links, including wrapping edges by deck descent. Lemma~\ref{lem:split} gives gap $\sqrt{1-30\vartheta}-4\vartheta>3/4$ with $\vartheta=h^2d_0$.

For the unrestricted extensions, use a smooth mask in $t_p=\|1-S(U_p)\|_{\rm HS}^2$ equal to one through $(4\cdot10^{-11})^2$ and zero from $(5\cdot10^{-11})^2$. The inequalities $\|1-S(U_p)\|_{\rm op}^2\le t_p\le16\delta^2$ put physical fields on its plateau and its support strictly inside the outer domain, also after reflection. On a short polynomial patch of radius $R=(2M+3)h<1/4$, radial gauge bounds each dressed hop's defect by $3hR d_0/2<1/3200$. Scaling its logarithm changes the free kernel by $<8/1600$, giving the contraction used in Section~\ref{sec:direct}. Longer terms pay their $h^8$ from geometric decay. Thus locality holds for the physical sum on this domain, by the argument of Proposition~\ref{prop:locality}.

The same strips telescope the Ward moment to the physical moment minus an $O(h^4)\|\Xi\|_\infty$ terminal insertion. For each closed loop the actual history reduces to $\Spin(9)$, under which the half-spinor is the real $\mathbf{16}$; alternatively one may use the long-root reduction of Section~\ref{sec:transfer}. Fix its auxiliary cylinder first. Bounded mixed curvature and ancestry length $\le4a$ bound the frame tangents. At sufficiently fine terminal mesh both covariant return determinants are one at the reduced end, and the ordinary curvature and site corrections in \eqref{eq:unwind} are $O_\gamma(h^2)$ and $O_\gamma(h^4)$. The ordinary fine twist tends to one, giving \eqref{eq:loop} with the same physical cutoff.

\subsection{The trifundamental on a mapping torus}\label{supp:trifund-mt}
This completes Example~\ref{ex:p1e-trifundamental}.

For a history with phase $-1$, take the mapping torus $Y_f$ of simultaneous
complex conjugation $f$ on $X=\mathbb{CP}^1\times\mathbb{CP}^1$.
The orientation-preserving $f$ preserves the unique spin structure on $X$.
Give the two spheres unit monopoles along the quotient cocharacters
$(1,1,0)/2$ and $(1,0,1)/2$, in doublet weight units, and glue by a
Weyl reflection in each factor. These reflections compensate the inversion
of both monopoles. If $a,b$ are the integral sphere generators, then
$x|_X=\bar a$ and $y|_X=\bar b$, where bars denote reduction modulo two.
The mismatch of the lift $b$ across the seam is $f^*b-b=-2b$.
Dividing by two and reducing modulo two gives $\mathrm{Sq}^1y$
in the mapping-circle filtration, with fibre coefficient $\bar b$.
Hence $\langle x\,\mathrm{Sq}^1y,[Y_f]\rangle=\langle\bar a\bar b,[X]\rangle=1$.
Appendix~\ref{subsec:p1e-witnesses} gives the Dirac and filling calculations on $Y_f$ and an
explicit bundle on $\mathbb{RP}^3\times T^2$ whose Dirac phase is also $-1$.

For $H\times U(1)$, five trifundamentals of charges $(1,5,-7,-8,9)$
give genuinely complex chiral matter with the same sign on a trivial
circle bundle, since $\sum q=\sum q^3=0$ and there are five copies.
Identifying the remaining central involution of $H$ with $-1\in U(1)$
instead leaves the same invisible $\ZZ_2$ in bordism, but the mixed
$U(1)\SU(2)^2$ anomaly equation forces every qualifying Weyl spectrum
to have phase $+1$ on its generator.

\subsection{Weyl phases of \texorpdfstring{$PSO(4k)$}{PSO(4k)}}\label{supp:pso}
This completes the proof of Proposition~\ref{prop:p1e-simple}.
Yet every genuine irreducible has real type. Indeed $-1$ belongs to the
Weyl group of $D_{2k}$, so every highest weight is self-dual.
Writing $\rho^\vee$ for the half-sum of positive coroots, the
Frobenius--Schur sign is the central character at $\exp(2\pi i\rho^\vee)$
\cite[Lemma~5.2]{AdamsChevalley}. Descent to the adjoint group makes it $+1$. Such a representation factors through the vector of
$SO(M)$, after adding neutral summands to take $M\ge8$. The vector has zero
local polynomial and $\Omega^{\Spin}_5(BSO(M))=0$ \cite[(3.68)]{GEM},
so its pullback has unit phase.

\subsection{Relation to continuum interpolation}\label{supp:interpolation}
Gauge-covariant interpolations of admissible lattice fields go back to L\"uscher's construction of topological sectors \cite{LuscherTop}. Witten builds a principal $G$-bundle by weak-field Yang--Mills Dirichlet extension and a transition cocycle \cite[\S3, (3.1)--(3.2)]{Witten26}. His collar variant, stated after (3.2), preserves every edge transport and uses only the links of each cell. In both constructions all matter connections are induced from one $G$-connection. Here, instead, a spectral colour bundle, a mean in $U(b)/\rho(G)$ and projection onto $d\rho(\mathfrak g)$ give an exact-edge connection without solving a partial differential equation on each cell. Witten obtains $a^2|F|=O(\epsilon)$ with constants that are not tracked. The construction here also controls derivatives with respect to the original links, and gives the quantitative curvature bound \eqref{eq:spatial} needed for the overlap gaps. Craig's prescription retains the input links at the coarsest level \cite[\S6.1]{Craig}.

\section{Convergence of the refinement current}\label{sec:rate}

The current \eqref{eq:direct} is an infinite sum over auxiliary refinements. Its rate of convergence controls the truncation error of any evaluation of the current. It also makes the local mechanism of Section~\ref{sec:intro} quantitative: the representation enters only through the character degree. For groups with abelian factors the linear term of the character difference can be nonzero, and it does not enter the rate. Let $\delta(R)$ be the first odd $j\ge3$ for which $\tr_R(dR(X)^j)$ is not identically zero, with $\delta=\infty$ if there is none. If the linear trace vanishes, $\delta=d$; for $8(+1)\oplus(-2)$, $d=1$ and $\delta=5$. Cubic cancellation gives $\delta\ge5$, and $\delta=\infty$ exactly for self-conjugate spectra. Throughout this section the prescription (order of directions, inherited frames, interpolation profile, Wilson mass) is fixed.

\paragraph{Infinite effective degree.}
Let $R$ be a finite unitary representation of a compact connected $G$,
and let $T$ be a maximal torus of $G$ itself. We prove the assertion about
$\delta=\infty$ at the beginning of this section (and the corresponding statement in Definition~\ref{def:degree}). Write
$dR(X)$ on a weight space as $i\lambda(X)$ for $X\in\operatorname{Lie}(T)$,
using real weights $\lambda\in\mathfrak t^*$. From the finite union of the weights and their negatives
choose one representative $\lambda_j$ of each nonzero pair
$\{\lambda_j,-\lambda_j\}$, $1\le j\le s$. Put
$b_j=\operatorname{mult}(\lambda_j)-\operatorname{mult}(-\lambda_j)$,
counting a missing weight with multiplicity zero. Choose $X$ outside the
kernels of all $\lambda_j$ and $\lambda_j\pm\lambda_k$ with $j\ne k$.
Each excluded set is a proper real hyperplane. Thus $a_j=\lambda_j(X)$
is nonzero and the $a_j^2$ are pairwise distinct. If $\delta=\infty$, the
odd traces of degrees $3,5,\ldots,2s+1$ at this $X$ give
\[
     \sum_{j=1}^s (b_ja_j^3)(a_j^2)^l=0,\qquad 0\le l<s .
\]
The determinant of the coefficient matrix is
$\prod_{j<k}(a_k^2-a_j^2)\ne0$. Hence all $b_j$ vanish. For $s=0$ this
conclusion is immediate. Zero weights are fixed by conjugation, so
$\chi_R=\chi_{\bar R}$ on $T$ and then on $G$, since every group element
is conjugate into $T$. Unitary character orthogonality gives
$R\simeq\bar R$. Conversely, such an equivalence pairs opposite weights,
so every odd trace vanishes, including the linear one. For the direct
current \eqref{eq:direct}, spin conjugation changes the sign of the real
strip form on passing to $\bar R$, and a fixed unitary equivalence
preserves the form. Thus every individual strip form vanishes. The
argument uses the weights of a genuine representation and applies
unchanged in sectors with quotient flux.

\begin{proposition}[Upper bound]\label{prop:round-upper}
Let $R$ be anomaly-free on flat tori, in particular cubic-free, so that $\delta=\delta(R)\ge5$ or $\delta=\infty$, and let the Wilson parameter be one. For a kernel mass $M$, let $B_{n,\mu}$ and $B_n$ be the rounds of the directional current \eqref{eq:direct} built at mass $M$, as in Corollary~\ref{cor:mass}. For each compact $K\subset(0,2)$ of kernel masses there are a sufficiently small faithful plaquette cutoff and $\lambda>0$ such that the following holds uniformly in $M\in K$, $n$, the component, the lattice periods and the boundary signs. If $\delta=\infty$, every $B_{n,\mu}$ vanishes identically. If $\delta<\infty$, put $p=2\delta-4$; then for each $\ell\ge0$
\begin{equation}
 \|B_{n,\mu}\|_{\lambda,\ell}\le C_\ell h^p,\qquad
 \|B_n\|_{\lambda,\ell}\le4C_\ell h^p,\qquad
 \Big\|\sum_{n\ge N}B_n\Big\|_{\lambda,\ell}\le \frac{4C_\ell\,3^{-Np}}{1-3^{-p}} ,
 \label{eq:round-upper}
\end{equation}
\end{proposition}

\begin{proof}[Idea; the complete proof is in Appendix~\ref{prf:rate}]
By Lemma~\ref{lem:ordered} and its induction, all ordered trace differences of lengths two to $\delta-1$ vanish and $\Delta_\delta$ is symmetric; $\Delta_2=0$ by cyclicity even when the linear trace survives. With abelian factors the one-generator term is removed by the reflection of Section~\ref{abel:local}. When the leading term is evaluated with an arbitrary diagonal site $x$ as anchor, its free value $k(x,e)\tr dR(Z_e)$ for the mark $e$ is subtracted at every site before forming jets; this is allowed because the reflection gives $\sum_xk(x,e)=0$. In the paired-trace estimate of Proposition~\ref{prop:locality} a physical variation supplies one Lie generator and leaves at least $\delta-1$ background logarithms of size $h^2$. This gives $h^{2\delta-2}$ per anchor and $h^{2\delta-6}$ after the anchor sum. Two further powers come from the geometry of the refinement. First, the variation of a hop inherited through a common ancestral cube of side $H$ costs $H^2$, which reduces the effective anchor count to $O(h^{-3})$. Second, the leading term with frozen curvature, a symmetric tensor contracted with $\Delta_\delta$, vanishes: a calibration on constant integral abelian fluxes on an auxiliary torus determines its integrated coefficient. There the finite-mesh angle is exponentially close to $\pi\ZZ$ and tends to zero, so its nearest multiple of $\pi$ is zero, and the coefficient of the leading power of $h$ vanishes for all integral fluxes, hence identically. The remaining terms are of order $h^{2\delta-4}$. For $\delta=\infty$ the two colours $R\simeq\bar R$ give opposite real strip traces under spin conjugation, so each strip vanishes exactly. 
\end{proof}

Table~\ref{tab:degree} lists the character degree for several spectra. Craig's estimate for $\mathbf{10}\oplus\bar{\mathbf5}$ corresponds to $h^4$ per level; for the same spectrum Proposition~\ref{prop:round-upper} gives $h^6$.

\begin{table}[htbp]\centering\small
\caption{Degree $\delta(R)$, equal to the character degree $d(R)$ when the linear trace vanishes, and the upper-bound exponent $2\delta-4$ of Proposition~\ref{prop:round-upper} for a complete round. For half-spinors of $\Spin(2m)$, $m$ odd, the Clifford argument of Section~\ref{sec:spin10} gives $d=m$. For the genuine $\SU(3)$ family $R_k$, constructed by cancellations between species, an exact character identity gives $\delta(R_k)=2k+3$, with even long-root indices (Appendix~\ref{supp:proofs01-sharp}). Whether these exponents are attained is not proved; see Observation~\ref{prop:sharp}.}\label{tab:degree}
\begin{tabular}{@{}lcc@{}}\toprule
Spectrum & $\delta$ & upper-bound exponent $2\delta-4$\\\midrule
$\SU(5)$: $\mathbf{10}\oplus\bar{\mathbf5}$ & 5 & 6\\
$\Spin(10)$: $\mathbf{16}$ & 5 & 6\\
$E_6$: $\mathbf{27}$ & 5 & 6\\
$\Spin(14)$: $\mathbf{64}$ & 7 & 10\\
$\Spin(18)$: $\mathbf{256}$ & 9 & 14\\
$\SU(3)$: family $R_k$, $k\ge1$ & $2k+3$ & $4k+2$\\
$U(1)$: $8(+1)\oplus(-2)$ ($d=1$) & 5 & 6\\
self-conjugate $R\simeq\bar R$ & $\infty$ & current $=0$\\
cubic-anomalous & 3 & (outside the theorem)\\
\bottomrule\end{tabular}
\end{table}

\begin{observation}[Mass one]\label{obs:sharp}\label{prop:sharp}
For the one-sided prescription, a test of the complete-round exponent of Proposition~\ref{prop:round-upper} uses ordinary Wilson-site Taylor coefficients on two weak Cartan field planes. At effective degrees $5,7,9,11,13$, deterministic Brillouin-zone quadrature, at $224$-bit precision, of Fourier symbols proposed for these coefficients gives five interval enclosures, including quadrature, alias and rounding errors, all of which exclude zero (Appendix~\ref{supp:proofs01-sharp}; data, evaluator and driver in \cite{P1ACode}). The identification of the integrated symbols with the Taylor coefficients is not proved. These values are consistent with the upper-bound exponents $6,10,14,18,22$ of Table~\ref{tab:degree}. They do not prove that the exponents are attained. Establishing a lower bound at a fixed physical link additionally requires a transfer through the four directional strips and control of the remainder at fixed field amplitude, which is not proved here.
\end{observation}

Individual finite-order Wilson Taylor coefficients are real analytic in the kernel mass on $0<M<2$. A coefficient that is nonzero for some mass can therefore vanish only at isolated masses in this interval. This does not by itself give a lower bound at a common mass for all degrees. The signs of the Wilson integrals refer to $\gamma_5=\gamma_1\gamma_2\gamma_3\gamma_4$ and forward links $\exp(i\int A)$.

\begin{remark}
Observation~\ref{obs:sharp} concerns a particular prescription, not the measure. Whether the exponents of Table~\ref{tab:degree} are attained, by the fixed prescription at $M=1$ or at generic mass, or by the signed mean of Proposition~\ref{prop:symmetric}, is open.
\end{remark}

\begin{remark}[Cubic-anomalous spectra; sketch]\label{rem:d3}
The proof in Appendix~\ref{prf:rate} assumes $\delta\ge5$, and we only sketch the case $\delta=3$. The strip estimates use the anomaly condition only to conclude $\delta\ge5$. For a spectrum with nonvanishing cubic anomaly, $\delta=3$, the weighted count of marked edges gives $O(h^{2(\delta-1)-3})=O(h)$ per strip, which indicates that the series of one-forms still converges; we do not write out the complete estimate. The terminal site moment against a bounded generator, however, is $O(h^{2(\delta-1)-4})=O(1)$ at fixed physical volume. The integer and real-period vanishing arguments used for $\delta\ge5$ therefore give no anomaly cancellation at $\delta=3$. The summed current does not satisfy the Ward identity, and Proposition~\ref{prop:necessity}(i) shows that no current can. In this construction the anomaly thus obstructs gauge invariance; by the count above it is not expected to obstruct convergence.
\end{remark}

\begin{remark}[Truncation]
For a cubic-free spectrum with $5\le\delta<\infty$, if the current is evaluated with the first $N$ rounds, the error in the norm \eqref{eq:local} is at most $4C_\ell3^{-N(2\delta-4)}/(1-3^{-(2\delta-4)})$, and at most $3^{-6N}$ times a constant when $\delta=5$. For a self-conjugate spectrum the tail is zero. The constants $C_\ell$ are only shown to exist; the explicit number in Corollary~\ref{cor:spin10} bounds the plaquette cutoff, not the $C_\ell$.
\end{remark}
\subsection{Proof of Proposition~\ref{prop:round-upper}}\label{prf:rate}
We prove Proposition~\ref{prop:round-upper} for the one-sided inherited
frames of Section~\ref{sec:current}. A strip is the three-piece gapped
path of Lemma~\ref{lem:split}, integrated from fine to coarse in
\eqref{eq:direct}. Write $h=3^{-n}$ and $h_i=a_i h$ for the four
parent spacings during a particular strip, where $a_i\in\{1,1/3\}$.
The order, slot path and aspect ratios are fixed during the proof. There
are only four strips in a round. Below $\partial_{\mathsf J}$ denotes an ordered list of
physical link derivatives as in \eqref{eq:local}. The calibrated coefficients $c_j$ introduced below depend on $M$, the split direction $\mu$, the displacement $j$, the aspect ratios and the profile; the test torus used to determine them is auxiliary, and no admissibility of the test field is used. Further notation: $\delta'=\delta-1$; $\beta$ is an upper bound for the kernel norms; $\tau<1$ is a common contraction bound; $\nu_\ell$ are exponents depending only on $\ell$; $r_*<1/4$ is the radius of the short patches on which radial frames are used, and $r_0$ the fixed radius of the reconstruction halo of a link.

\paragraph{Uniform spectral bounds.}
For a nonempty compact mass band $K\subset(0,2)$ put
$g=1-\max_{M\in K}|1-M|$. Choose the outer reconstruction domain so
the represented commutator defect $\vartheta$ of Lemma~\ref{lem:split} obeys
$34\vartheta<g/2$. On the copy interpolation and slot rotation, its mass-one
gap bound is at least $\sqrt{1-30\vartheta}-4\vartheta$. Shifting $H_1$ by
$(1-M)\gamma_5$ leaves a gap at least $g-34\vartheta$. During spectator
contraction, $\Re W_\perp\ge0$ gives minimum singular value at least
$2-M$ for $2-M+vW_\perp$, $0\le v\le1$, and the active block is an
ordinary coarse kernel. The same gap at zero gauge field holds on the
cover. All rows and columns of these stencils have boundedly many terms
of bounded norm. Choose $\beta>\sup\|H\|$ on the whole band. The expansion
\[
 Q=\sgn H=\sum_{k\ge0}4^{-k}\binom{2k}{k}(H/\beta)(1-H^2/\beta^2)^k
\]
has a common contraction bound strictly below one. On a sufficiently
small fixed complex operator-norm neighbourhood of each free strip the
same statement holds by continuity, including for non-self-adjoint
perturbations of the stencil. Write $\tau<1$ for an upper bound on both
contractions. Constants below may depend on $K$, the fixed representation
and profile.

\paragraph{The physical variation and the colour filtration.}
Let $\mathsf I$ be a unit variation of a single original link. In common parent
frames each positive nonconstant label $u_b(x)$ joins parent sites
$x,x+h_j e_j$, where $b$ specifies the finitely many possible
hop types of displacement $j$. The copy uses the ordinary parent edge
$u_j(x)$. The true transverse child edge goes out on one axial arm,
across, and back on the other. In the split direction only the step
across the last slot has a group label. The rotations act on slots alone.
This follows from the shift $C_s\operatorname{diag}(T_\mu,1,1)$,
the three transverse shifts and their copies in Lemma~\ref{lem:split}.
Set $Z_b=(\partial_{\mathsf I}u_b)u_b^{-1}$ and define $Z_j$ using $u_j$.
Apart from the ordinary edge itself, $u_bu_j^{-1}$ is a short rectangular
holonomy. In based radial gauge its difference from the identity is
$O_\ell(h^2)$, with the same bound after at most $\ell+1$ physical
derivatives. Indeed the radial potential is bounded by the curvature
times the distance $O(h)$, integrated along $O(h)$ of path. The
differentiated transport equation has the same factors. Conjugating back
uses a frame with bounded jets, as its entire ancestry has length at
most four. Differentiating $u_b=(u_bu_j^{-1})u_j$ gives
\begin{equation}
 |\partial_{\mathsf J}(Z_b-Z_j)|\le C_\ell h^2 .                              \label{prf:mark}
\end{equation}
Individual marks can be of order one on an original seam.

Let $\delta\ge5$ be finite, so $\delta'=\delta-1\ge4$. By \eqref{eq:Dk}, reversal
and cyclicity give $\Delta_2=0$. Swapping neighbouring generators in $\Delta_r$
inserts their bracket into $\Delta_{r-1}$. Induction and polarisation of the
diagonal therefore give $\Delta_r=0$ for $2\le r<\delta$, and $\Delta_\delta$
is symmetric. This need not kill $\Delta_1$.

In the full finite trace the curvature is
$(i/8)\Tr Q[Q_s,\partial_{\mathsf I}Q]$. Insert the sign polynomials, expand the one
physical derivative by Leibniz' rule, and group by the sum $k$ of the
three polynomial indices. Centre each trace at its elementary varied
label $(x,b)$, retaining its reverse with the correct sign. This is
cyclicity of the full trace before any choice of diagonal. The mark has
bounded rank. All its other factors lie within distance $L=C(k+1)h$
of $x$. Norms of the remaining factors, including a bounded number
of derivatives, cost $C_\ell(1+k)^{\nu_\ell}\tau^k$. In fact each derivative
of a power opens at most one of its contraction factors, and the
index partitions, placements and remaining lost factors have polynomial
cost at fixed order. We use the same expression with enlarged constants
and exponents below.

For $L<r_*<1/4$, work on the lifted stencil in radial frames based at
the receiving parent $x$, with its inherited frame as the central frame.
Form the physical derivative in the inherited frames \emph{before} this
change, and then conjugate the mark. Write $Y_e$ for the logarithm of
an unmarked positive transport in the radial frames. Introduce
$e^{zY_e}$ and its inverse for the two orientations. A marked occurrence
uses $Z_be^{zY_e}$ or $-e^{-zY_e}Z_b$ in the corresponding representation.
All marks are frozen during differentiation in $z$. The zeroth coefficient
of each complete free marked trace vanishes by the reflection through
the marked hop transverse to the split and hop directions
(Section~\ref{abel:local}). This holds also with the mass shift, which
is proportional to $\gamma_5$. In a description that keeps a diagonal
site $y$, subtract its free value $k_0(y,x,b)\tr dR(Z_b)$ (with $k_0(y,x,b)$ the free marked trace at the diagonal site $y$ per unit colour trace) before taking
jets. Its sum over $y$ is the vanishing full marked trace and changing
the receiving frame leaves the trace of $Z_b$ fixed. For real data spin
conjugation gives the real strip trace as one half of the difference
of its two colour expressions, with the common factor $i$. Continue
these two expressions separately to complex $z$. Every term of Taylor
order $r$ carries the colour difference $\Delta_{r+1}$, since $s$ varies only
spin and slot coefficients. The first possible order is $\delta'$.

\paragraph{Local expansion at one marked parent.}
Write $F_A(x)$ for curvature in the six oriented coordinate planes
in the chosen frame. For each unmarked path let $L_{e,A}$ be the integral
of the unit-plane linear radial potential along that path in coordinates
$(y-x)/h$, using the sign of the forward transport. Then
\[
 Y_e=h^2\sum_A L_{e,A}F_A(x)+E_e,\qquad
 |\partial_{\mathsf J} E_e|\le C_\ell(1+k)^{\nu_\ell}h^3 .
\]
Indeed the radial potential at displacement $v$ is the integral of
$t v^i F_{ij}(x+tv)$ for $0\le t\le1$, in radial frames. Replacing the
curvature by its value at the centre costs $O_\ell(|v|^2)$ in the
potential. Here $|v|\le C(k+1)h$ and path length is $O(h)$.
The second iterated integral and the logarithm remainder are
$O_\ell((1+k)^{\nu_\ell}h^4)$. The bounded spatial and input derivatives
used here are given by the reconstruction in Appendix~\ref{app:locality}.

Here and below $w_x$ is an upper bound up to constants for the mark and
its jets, specified geometrically below. At the central frame the
following expansion holds for the contribution of type $b$, polynomial
index $k$, integrated over one strip:
\begin{align}
 B_{x,b,k}(I)
 &=h^{2\delta'}\sum_{A_1,\dots,A_{\delta'}} c_{b,k}^{A_1\cdots A_{\delta'}}
    \Delta_\delta(Z_j(x),F_{A_1}(x),\ldots,F_{A_{\delta'}}(x)) + R_{x,b,k},\nonumber\\
 |\partial_{\mathsf J} R_{x,b,k}|&\le C_\ell(1+k)^{\nu_\ell}\tau^k
                    \big(h^{2\delta'+1}w_x+h^{2\delta'+2}\big).        \label{prf:frozen}
\end{align}
The plane indices on $c_{b,k}$ are symmetrised. These scalar coefficients
are defined by the free finite-range polynomial on the cover, at every
$k$, and are independent of $x$ by parent-grid translation.

For the estimate, the undifferentiated logs are bounded by
$C(k+1)h^2$. Extend their array by zero outside the polynomial
neighbourhood, retaining the full paths through $H^2$. On
$|z|\le c/((k+1)h^2)$ all hops remain close in operator norm to the
free hops by choosing $c>0$ fixed and small. The bounded row and column
multiplicities then give the required operator-norm perturbation by the
Schur bound. This disc has radius at
least two on the short patches for sufficiently small $h$. Each fixed
input derivative of $zY_e$ costs a polynomial in $k+1$ on the disc.
Cauchy's estimate for the terms above degree $\delta'$ gives
$C_\ell(1+k)^{\nu_\ell}\tau^kh^{2\delta'+2}w_x$. The degree-$\delta'$ coefficient is
a $\delta'$-linear form on log arrays after polarisation. On unit arrays
its norm is bounded by $C(1+k)^{\nu}\tau^k$ times the mark norm, by the same
Cauchy estimate on a fixed small disc for the free stencil, then
polarisation. Replacing each array in succession by its linear radial
part costs $O_\ell((1+k)^{\nu_\ell}\tau^kh^{2\delta'+1}w_x)$, with all ordered jets
by Leibniz' rule. Replacing the mark by $Z_j$ costs the second term in
\eqref{prf:frozen} by \eqref{prf:mark}. Every length-$\delta$ colour
word has the same symmetric tensor. The remaining spin and geometry
coefficients give $c_{b,k}$. Their absolute values are bounded by
$C(1+k)^{\nu}\tau^k$: test along a single colour with
$\Delta_\delta(X,\ldots,X)\ne0$ and polarise in the six scalar plane
variables, whose arrays have polynomial size in $k$.

\paragraph{A test that determines the entire frozen tensor.}
For a fixed $M$, aspect ratio and displacement $j$ set
$c_j=\sum_{b:\,j(b)=j}\sum_{k\ge0}c_{b,k}$. This converges absolutely.
Choose a cocharacter $X$ of a maximal torus of the physical group with
$\Delta_\delta(X,\ldots,X)\ne0$ and $\exp(2\pi X)=1$. Such an $X$ exists
since the diagonal is nonzero on the Cartan algebra and its cocharacter
lattice is polynomially dense. On the unit four-torus choose arbitrary
$f_{il}\in2\pi\ZZ$, $i<l$. Use the following circle connection on its
cover. There are $N_i=1/(a_i h)\in\{3^n,3^{n+1}\}$ parent sites in
direction $i$, and the split triples $N_\mu$. The family for
$0\le t\le6\pi$ is
\[
 A_t=X\left(\sum_{i<l} f_{il}y_i\,dy_l+\frac{t}{h_j}\,dy_j\right).
\]
For a deck translation $p\in\ZZ^4$ the compensating change of frame
is generated, up to the transport convention, by
$X\sum_{i<l}f_{il}p_i y_l$. The discrepancy in the cocycle law is an
integral multiple of $2\pi X$, hence exponentiates to one. Use static
parent frames and the actual child arms of this single strip. The test
transports satisfy the strip gap for sufficiently small $h$ at each
fixed $f$. No realisation on a coarse reconstruction is needed to
test a polynomial coefficient of the fine stencils.

All positive labels of displacement $j$ have $t$-mark $\sigma X$,
$\sigma=\pm1$, as their net displacement is $h_je_j$; the others
have mark zero. In radial gauge the constant flat term drops out and
the commuting logarithms equal their linear radial parts exactly.
Thus there is no log or mark replacement error in this test. With
$h^{-4}/\prod_i a_i$ parent sites, the expansion gives the real angle, where $B^{\rm test}_{n,\mu}$ is the strip form \eqref{eq:direct} of the test family,
\begin{equation}
 I_h:=\int_0^{6\pi} B^{\rm test}_{n,\mu}(\partial_t)\,dt
 = \frac{6\pi\sigma}{\prod_i a_i}h^{2\delta'-4}
       \Delta_\delta(X,\ldots,X)c_j(f,\ldots,f)+O_f(h^{2\delta'-2}).
 \label{prf:calibration}
\end{equation}
The analytic Taylor remainder above is uniform in $t$ since the radial
curvature and mark are independent of it. Orders with $C(k+1)h\ge r_*$
are exponentially small even after the site sum. This also justifies use
of the full sum defining $c_j$.

We give a second estimate for $I_h$. In static site frames on both
ordinary endpoint grids the Wilson kernels are exactly $6\pi$-periodic:
a $j$ step has length $h_j$ or $h_j/3$. The map
$(y,t)\mapsto(-y,-t)$ preserves the connection by pullback. Its lift
respects the deck law because $(-p_i)(-y_l)=p_i y_l$ and each spin sign
equals its inverse. On spinors multiply by $\gamma_5$ to compensate for
reversal of the four forward shifts. This gives a time-independent
unitary carrying the projector at $t$ to that at $-t$. The Kato return
is the unitary transport defined in Definition~\ref{def:current}.
Reversal inverts its determinant and unitary conjugation preserves it, so
each static endpoint twist is a sign.

At the fine endpoint the frame inherited from the parent has an extra
periodic matrix $V(t)$ with $t$-dependent factor
$\exp(\pm \iota t\,dR(X)/3)$ at child slot $\iota=0,1,2$ when $j=\mu$;
when $j\ne\mu$ the frame change is static. In the convention
$P'=V^{-1}PV$, a periodic orthonormal range frame $E$ changes to
$V^{-1}E$. Since the twist is $\exp(-\oint\tr E^*dE)$, the change
multiplies it by $\exp(\oint\Tr P\,dV V^{-1})$. The part containing
$P_+$ in this integral exponentiates to one, since it integrates the
logarithmic derivative of the determinant of the periodic unitary
$V|_{\im P_+}$. This includes spectra with nonzero linear trace.

To bound the remainder, set
$u(y)=i\tr_{s,c}[(P-P_+)(y,y)dR(X)]$ in the static frame on the
ordinary fine endpoint. Its sum is the integer
$-\sum_q q\big(\operatorname{rank}P_q-\operatorname{rank}P_{+,q}\big)$,
where $q$ runs through the distinct charges and each rank includes the
whole multiplicity of that charge. Each $u(y)$ is
$O_f(h^{2\delta'})$. For this one site insertion the free odd polynomials
have zero spin trace by reflection through $y$, including the
reference $\gamma_5$ term. The following coefficients through degree
$\delta'-1$ vanish by the same colour filtration, and the short radial
logarithms are $O_f((1+k)h^2)$. The polynomial tail is exponentially
small. The integer sum is therefore $O_f(h^{2\delta'-4})$ uniformly in $t$
and is exactly zero for sufficiently small $h$. Any two $u(y)$ agree
up to $C_f e^{-c_f/h}$: on every patch of diameter less than the
injectivity radius their finite-range terms agree by translation
followed by a local abelian gauge transformation, since the translated
potential differs by a constant one-form. All longer terms have
geometric tails. Subtracting the zero spatial average gives the same
exponential bound on each $u(y)$. The slot weights $\iota/3$ are bounded,
so their weighted sum, also after the time integral, is exponentially
small with a smaller positive exponent.

The coarse numerical endpoint is the ordinary static projector plus
constant spectators. Cylinder Stokes in Section~\ref{sec:telescope}
now gives $\operatorname{dist}(I_h,\pi\ZZ)\le C_fe^{-c'_f/h}$: the
static determinant ratio is a sign and the extra fine frame angle has
the bound just proved modulo $2\pi$. Independently,
\eqref{prf:calibration} gives $|I_h|<\pi/2$ for small $h$, because
$2\delta'-4>0$. Its nearest multiple of $\pi$ is zero. Divide the resulting
bound on $|I_h|$ by $h^{2\delta'-4}$ in \eqref{prf:calibration} and pass to
the limit. This proves $c_j(f,\ldots,f)=0$ for every integral flux
matrix. Applying the univariate polynomial root bound successively in
the six entries of $f$ and polarising gives $c_j=0$. This is an exact
identity for the integrated coefficient. It holds at each $M\in K$,
and the remainder constants in \eqref{prf:frozen} are uniform on $K$.
The same scalar plane tensor multiplies the symmetric $\Delta_\delta$ for
arbitrary noncommuting insertions, which proves the required frozen
cancellation for general $G$.

\paragraph{Return to the physical norm.}
In the fixed reconstruction halo of $I$ a short marked stencil has
weight $w_x=H^2$ if it lies in a common original descendant cube whose
smallest common ternary scale is $H\in\{h,3h,\ldots,1\}$, and weight
one across an original boundary. Indeed all the parent-frame
ancestries of that cube start at the same corner frame. Their suffixes
have length at most $4H$. Hence the label in these frames is a loop
of length $O(H)$ at this corner. In based radial gauge its holonomy
minus one and its jets are $O_\ell(H^2)$ by the transport argument for
\eqref{prf:mark}. Changing the common frame conjugates that difference
and retains the bound. For $H$ above the fixed radial-chart size the
bounded-jet estimate suffices after increasing the constant.
A site crossing an original seam is within $C(k+1)h$ of one of boundedly
many original grid planes in the halo. There are $O((1+k)h^{-3})$
such sites. If the smallest common scale is $H>h$, the stencil crosses
an $H/3$ grid plane. There are $O(1/H)$ such planes in each coordinate
in this box, and the same layer count per plane. The count at $H=h$
is at most $C h^{-4}$. Thus
\[
 \sum_x w_x\le C(1+k)h^{-3}
       \left(1+\sum_{H=h,3h,\dots,1}H\right)
       \le C'(1+k)h^{-3}.
\]
Counting on lifted patches includes short and wrapping physical periods.
All constants are uniform since the intermediate mesh spacings lie
between $h/3$ and $h$.

At each $x,j$ subtract the displayed frozen term of \eqref{prf:frozen}
at \emph{every} polynomial order, with the same central $F(x)$ and
$Z_j(x)$. The sum of these subtractions is exactly zero by $c_j=0$.
On short patches \eqref{prf:frozen} and the weighted count give
$C_\ell(1+k)^{\nu_\ell}\tau^kh^{2\delta'-2}$ after summing, since the second
term requires only the unweighted $O(h^{-4})$ count. On long patches
the physical polynomial and its subtraction have the grouped geometric
bound. For $\tau<\tau_1<1$ the factor $(\tau/\tau_1)^k$ supplies $h^{2\delta'+2}$
when $C(k+1)h\ge r_*$. This pays for the entire unweighted site count
there, including any additional polynomial growth in $1+(k+1)h$.
The finitely many coarser levels at which the short-patch Cauchy disc
was too small are bounded by the gap expansion with a larger $C_\ell$.

The residual estimates \eqref{prf:frozen} and the bound on $\sum_xw_x$ hold on the outer (mask-support) domain, not only on the physical one, because all their inputs (the reconstruction curvature and jets and the strip gap) are outer-domain estimates. For each residual use one box of original radius $r_0+C(k+1)h$ that
includes the polynomial and the reconstruction halo of its subtraction.
Apply Appendix~\ref{app:locality}'s independent-input extension to
the difference: keep wrapped directions with their spin signs, reflect
cut directions, multiply by the common smooth plaquette masks, and
extend by zero. The protected interior has precisely the original
ancestries of the two terms. Derivatives hitting the masks multiply
lower-order residuals satisfying the same powers of $h$. For each fixed
order the number of differentiated labels in the box is polynomial
in $k+1$. Choose $\lambda>0$ with $\tau_1 e^{C\lambda}<1$ and sum the
weighted bounds of these extensions. This gives
$\|B_{n,\mu}\|_{\lambda,\ell}\le C_\ell h^{2\delta'-2}$. Four strips and
the geometric series in $n$ give \eqref{eq:round-upper}. For
$\delta=\infty$ the self-conjugacy criterion makes the two paired colour
traces identical at real fields, so the real strip form vanishes
identically.\hfill$\square$

\paragraph{The half-spin cutoff.}
For the $\Spin(10)$ half-spinor at $M=1$, the estimates just proved
apply on the whole domain of Corollary~\ref{cor:spin10}.
Indeed Appendix~\ref{supp:spin10} gives the gap and the curvature
bounds on an outer neighbourhood of faithful defect at most
$6\cdot 10^{-11}$; there $g=1$ and the curvature bound $d_0\le0.009512$ of that section gives $34\cdot0.009512<1/2=g/2$, as required in the first paragraph. Its Hilbert--Schmidt masks are one on the physical
operator-norm domain $\max_p\|1-S(U_p)\|<10^{-11}$ and are supported at
Hilbert--Schmidt defect at most $5\cdot 10^{-11}$. This strict margin
bounds the ordered derivatives of the reconstruction at each fixed order
on the finitely many links of each original patch. The complex Taylor
disc above is obtained by reducing its constant $c$ and taking $h$
sufficiently small on short patches. These choices require no further
restriction on the physical links. The finitely many larger levels
are absorbed into $C_\ell$ by the outer spectral gap. Since $\delta=5$
for this spinor, \eqref{eq:round-upper} gives $O_\ell(h^6)$ for
a complete round at the stated cutoff.

\subsection{The degree table and the numerical observation}
\label{supp:proofs01-sharp}

\paragraph{An honest family of arbitrary effective degree.}
Let $F=\mathbf3$ of $\SU(3)$ and $W=F\oplus\bar F$. Starting with $R_0=F$, put
\[
 R_{k+1}=(R_k\otimes W)\oplus6\bar R_k,\qquad k\ge0 .
\]
These are actual representations. Set $\Delta\chi_V=\chi_V-\chi_{\bar V}$.
Since $W\simeq\bar W$ and characters multiply under tensor product,
\[
 \Delta\chi_{R_k}=(\chi_F-\chi_{\bar F})(\chi_W-6)^k .
\]
On any exponential line $e^{tX}$ the two factors on the right start in
orders at least three and two respectively, by tracelessness in $F$ and
the parity under $t\mapsto-t$. Taking
$X=i\operatorname{diag}(1,1,-2)$ gives
\begin{gather*}
 \chi_F-\chi_{\bar F}=4i\sin t-2i\sin(2t)=2it^3+O(t^5),\\
 \chi_W-6=4\cos t+2\cos(2t)-6=-6t^2+O(t^4).
\end{gather*}
The coefficient $2i(-6)^k$ proves $\delta(R_k)=2k+3$ for every $k$.
For $k\ge1$ the cubic vanishes. On a long-root $\SU(2)$ the index of a
tensor product is $T(V)\dim W+\dim V\,T(W)$, by taking the trace
of the squared diagonal generator and using tracelessness on each factor.
Here $T(W)=2$, so $T(R_{k+1})=12T(R_k)+2\dim R_k$ is even. This proves
the representation-theoretic row of Table~\ref{tab:degree}, including
its anomaly hypothesis for every $k\ge1$. The associated upper-bound
exponent in Proposition~\ref{prop:round-upper} is $4k+2$.

For completeness the other finite-degree rows have short checks as well.
For $\Spin(2m)$ with $m$ odd the half-spinors are conjugate. Subtracting
the sums over the two parities of the signs of their weights gives the
character difference $\prod_{j=1}^m(e^{ix_j/2}-e^{-ix_j/2})$, up to
sign. It starts in degree $m$ on the Cartan. For the $\SU(5)$
generation on $\operatorname{diag}(1,1,1,1,-4)$, the charges of
$\Lambda^2F\oplus\bar F$ give fifth moment
$6(2^5)+4(-3)^5+4(-1)^5+4^5=240$.
For the cubic-free $E_6$ fundamental the Cartan branching in
Section~\ref{sec:e6worked} gives fifth moment
$10(2^5)+5(-4)^5+10(-1)^5+2(5^5)=1440$.
The circle spectrum $8(+1)\oplus(-2)$ has cubic zero and fifth
moment $-24$, even though its linear trace is six. Thus the exponent
six for the $\Spin(10)$ spinor, in particular, follows as an
\emph{upper bound} from Proposition~\ref{prop:round-upper}.

\paragraph{Numerical observation at mass one.}
Fix the one-sided order of the four directional refinements and write
$d=\delta(R)$ for the effective odd degree. A proposed test
of the order $h^{2d-4}$ of their sum uses two Taylor coefficients of
the ordinary unit-charge Wilson sign at one site. In mesh units take
$A_2=Bx_1+b x_1^3/6$, $A_4=Cx_3+z x_3^3/6$, with the other components
zero. In the origin spin trace take the coefficients of $B^{d-3}bC$
and $B^{d-2}z$, denoted by $I_{d-2,1}$ and $J_{d-2,1}$, respectively.
The integrated objects are the supplied rational cosine numerators (symbols) proposed for these coefficients; their identification with the Taylor coefficients $I_{d-2,1}$ and $J_{d-2,1}$ is not proved here. The symbols, the evaluator and the driver are part of the deposited data package \cite{P1ACode}. Their integrals give the
following quadrature results. The errors include rounding and the error
from replacing the Brillouin integral by a finite grid.
\[
\begin{array}{c|c|c|c}
 d & \text{channel} & N \text{ per axis} & \text{integral of supplied symbol}\\ \hline
 5&I_{3,1}&112&-0.0217453568\ \pm 4.08\,10^{-11}\\
 7&I_{5,1}&144&\phantom{-}0.187590402\ \pm 8.56\,10^{-10}\\
 9&I_{7,1}&176&-3.5683021\ \pm 4.84\,10^{-8}\\
 11&J_{9,1}&200&\phantom{-}2.63051\ \pm 2.06\,10^{-6}\\
 13&J_{11,1}&232&-92.188\ \pm 5.48\,10^{-4}
\end{array}
\]
Here the input function is $A(p)/E(p)^{4d-3}$, with
$A(p)=\sum_k a_k\prod_j\cos(k_jp_j)$ and
$E(p)^2=1+2\sum_{i<j}(1-\cos p_i)(1-\cos p_j)$.
The measure is $d^4p/(2\pi)^4$. To verify the error bound, set
$r=9/5$, $a=5-2(r+r^{-1})>0$, $S=\sum_k|a_k|$ and
$m=\max_{k,j}|k_j|$. With one variable complex, write
$E^2=b+D(1-\cos p)$, where
$b=1+2\sum_{i<j}x_ix_j$, $D=2\sum_i x_i$ for the other three
real variables $x_i=1-\cos p_i\in[0,2]$.
The multi-affine $b-D/4$ is nonnegative at the vertices, since
with $s$ entries equal to two its value is $1-s+8\binom{s}{2}$.
Interpolation gives $D\le4b$ throughout the cube, so
$\Re E^2\ge ab\ge a$ on $|\Im p|\le\log r$.
The supremum of the absolute integrand there is at most
$L=Sr^m a^{-\lceil(4d-3)/2\rceil}$.
Shifting the one-variable Fourier contour bounds coefficient $l$ by
$Lr^{-|l|}$. The shifted $N$-point trapezoidal average differs from the
circle integral only at nonzero multiples of $N$, with phases of modulus
one. Telescoping the four averages gives total error at most
$8L/(r^N-1)$. The table adds this bound to the 224-bit interval evaluation
on the midpoint grids. For the displayed inputs all five enclosures
exclude zero.

These values are consistent with the upper-bound exponents $6$, $10$, $14$, $18$ and $22$ of Table~\ref{tab:degree}; they give no lower bound. Attainment of these exponents by the physical complete round is not established in any degree, at $M=1$ or at other masses, nor for the signed mean.
The quadrature tests an ordinary projector in a Cartan field. A lower
bound for a fixed varied physical link would additionally require proving
that its coefficient survives summation over the four strips and all
inherited frames, with an asymptotic remainder uniform as $h\to0$ at
a fixed small nonzero field amplitude.

\paragraph{Dependence on the Wilson mass.}
At fixed Taylor order the corresponding Wilson coefficient is real
analytic in $M\in(0,2)$. Indeed, apply the free kernel to plane waves
times polynomials in the coordinates, keeping only the required powers
of $B,C,b,z$ in the link phases. To see that this is a finite triangular system, observe that
the coefficient of field multi-degree $(u,v,s,t)$ has spatial polynomial
degree at most $u+v+3s+3t$. A forward or backward shift translates that
polynomial, whose difference from itself has smaller spatial degree.
An insertion from a link phase raises field degree. Order first by
increasing field degree, then by decreasing spatial degree within each
field block. The diagonal of the resulting matrix $H$ consists of the
free Wilson spin block at $p$. Its square is
\[
 E_M(p)^2=\sum_j\sin^2p_j+
              \left(\sum_j(1-\cos p_j)-M\right)^2 .
\]
Consequently $Q=H^2-E_M^2$ is strictly triangular in the polynomial
blocks. For a number of blocks $D$ one has
$H(H^2)^{-1/2}=H\sum_{j=0}^{D-1}\binom{-1/2}{j}
 Q^j(E_M^2)^{-j-1/2}$. This identity is the Taylor formula for the
matrix function at a scalar plus a nilpotent. It also gives the finite-order
coefficient obtained by differentiating the gapped free sign series
at zero field. In a term of polynomial order $n$ the
origin sees $O(n)$ sites in each direction, so each differentiated
polynomial link phase costs at most a fixed power of $1+n$. The
undifferentiated stretches of the sign series give a geometric tail, uniformly
on compact mass subintervals. The termwise origin calculation therefore
agrees with the finite jet. The free gap is positive there because a zero
would require $p$ at a corner and $M$ even. Compactness in $p$ keeps
$\Re E_M^2$ positive in a small complex neighbourhood of each such
mass interval. The finite sum is holomorphic and uniformly bounded on
a smaller neighbourhood, so its Brillouin integral is holomorphic there.

Thus a coefficient with a verified nonzero value at some mass has at
most countably many zeros in $(0,2)$, by the identity theorem on each
compact interior subinterval. To deduce a common generic mass for
\emph{all} odd degrees one needs a nonidentically zero coefficient at
each degree and a transfer to the physical complete round at that
mass. The five displayed mass-one enclosures address finitely many
degrees and do not supply these two inputs.

\section{Lattice symmetries of the averaged current}\label{supp:symmetries}

The current \eqref{eq:direct} is gauge covariant and translation covariant (Section~\ref{sec:symmetries}). This section restores the hypercubic symmetry by averaging and treats CP. Proposition~\ref{prop:symmetric} is proved in Appendix~\ref{proofs:signed-periods} for every compact connected group of Theorem~\ref{thm:main}; for simply connected $G$ the equality of the real periods is also formalized \cite{P1ACode}.

\paragraph{Hypercubic symmetry.} The fixed order and orientation of the directional splits break the hypercubic rotations. They are restored by averaging over the signed permutations $\sigma$ of the four axes. Such a $\sigma$ maps a field $U$ to a field $\sigma\cdot U$ on the torus with correspondingly permuted periods and boundary signs; on a link whose orientation is reversed the variation $\eta$ becomes $-\mathrm{Ad}(U_\ell^{-1})\eta$. Let $\LL$ be the fixed-order current \eqref{eq:direct}, built with the same reflection-complementary corner profile on each axis, equal weights for all shortest words and the common shortest slot rotation of Lemma~\ref{lem:split}. Define the \emph{signed prescriptions} and their mean by
\begin{equation}
 \LL_\sigma(U)=(\det\sigma)\,\sigma^*\LL(\sigma\cdot U),\qquad
 \LL_{\rm sym}=\frac1{2^4\,4!}\sum_\sigma\LL_\sigma .
 \label{eq:Lsym}
\end{equation}
Up to a constant spin rotation, $\sigma$ sends $H_R$ to $(\det\sigma)H_R$, so for improper $\sigma$ it exchanges both chiral projectors with their complements; the factor $\det\sigma$ compensates, and each $\LL_\sigma$ is again an admissible measure current. Locality, the Ward identity and $d\LL=\Omega$ are linear and pass to the mean. Integrability does not pass to the mean automatically, since \eqref{eq:loop} fixes each real period only modulo $2\pi$. If on a loop the real periods of the $384$ prescriptions differ from a fixed one by $2\pi n_\sigma$, the mean reproduces the twist if and only if $\sum_\sigma n_\sigma\equiv0\pmod{384}$. Equality of the real periods, proved below, is therefore sufficient; it is the key step. Since pullbacks compose, it suffices to compare $\LL$ with $\LL_\sigma$ for the three adjacent transpositions and the four reversals of one axis, which generate the signed permutations.
\begin{itemize}
\item \emph{Order.} For an adjacent transposition of two split directions, a gapped two-parameter filling shows that the real periods coincide.
\item \emph{Orientation.} Reversing one split changes the child coordinates by $Q=\operatorname{diag}(1,T,T)\Pi$. In common coordinates the axial rotations agree and the transverse Wilson terms differ by at most $6\vartheta$. The relative filling therefore has gap at least $\sqrt{1-30\vartheta}-10\vartheta$. Its frame change, including the site gauge from the change of anchoring corner, telescopes to a single terminal site moment of order $h^4$. For groups with abelian factors the inherited frame velocities can have nonzero trace; subtracting the reference projector at both ends of the changed strip removes the spectator contributions, and for an adjacent transposition the reference determinant has zero real winding.
\end{itemize}
Together with the uniformly summable tails (Lemma~\ref{proofs:uniform-strips}), all $384$ prescriptions have identical real periods on every closed loop; Appendix~\ref{proofs:signed-periods} gives the proof. The domain is described by the hypotheses (D0)--(D2) of Proposition~\ref{prop:symmetric}; for example $\vartheta<10^{-6}$ together with (D2) suffices. For the calibrated $\Spin(10)$ reconstruction, the physical bound $10^{-11}$ of Corollary~\ref{cor:spin10} gives $\vartheta<3.24\cdot10^{-4}$, which satisfies (D1) and (D2).

\begin{proposition}[Symmetric measure term]\label{prop:symmetric}
Let $G$, $\rho$ and $R$ be as in Theorem~\ref{thm:main}, with $R$ anomaly-free on flat tori, at kernel mass and Wilson parameter one. Build $\LL$ with the reflection-complementary corner profile, equal weights for all shortest corner words, the intrinsic coset mean and the shortest slot rotation. Let $\vartheta=a^2\max_{x,i<j,S\in\{\rho,R\}}\|dS(F_{ij}(x))\|_{\rm op}$ for the reconstructed connection, and let $b>0$ be the logarithm-chart constant of Appendix~\ref{proofs:signed-periods}. Assume
\begin{enumerate}[label=(D\arabic*),start=0]
\item the plaquette cutoff lies in the domain of Theorem~\ref{thm:main};
\item $\sqrt{1-30\vartheta}-200\vartheta>0$;
\item $4\vartheta/9<b$ (alternatively, every rectangle holonomy used in Appendix~\ref{proofs:signed-periods} has principal logarithms in the chart, induced from the same Lie logarithm for $\rho$ and $R$).
\end{enumerate}
Then $\LL_{\rm sym}$ is an admissible measure current. It is translation covariant and satisfies $r^*\LL_{\rm sym}=(\det r)\,\LL_{\rm sym}$ for every signed permutation $r$ of the axes, with lattice periods and boundary signs transformed accordingly. Proper transformations, including the full inversion, preserve chirality and are symmetries of the measure, up to one constant phase per component. Improper transformations exchange the two chiralities.
\end{proposition}

With the definition \eqref{eq:Lsym}, the law $r^*\LL_{\rm sym}=(\det r)\,\LL_{\rm sym}$ follows by reindexing the average, and translation covariance is inherited from that of $\LL$. The content of Proposition~\ref{prop:symmetric} lies in the equality of the real periods, which makes the mean integrable.

\paragraph{CP.} Let $p$ be spatial parity, a signed permutation with $\det p=-1$. Let charge conjugation replace the colour representation by its complex conjugate on the reflected links. On the domain of Proposition~\ref{prop:symmetric}, $(\mathrm{CP})^*\LL_{{\rm sym},\bar R}=\LL_{{\rm sym},R}$ as real one-forms. Indeed, a fixed antiunitary on spin and colour maps each strip projector of $R$ to the corresponding projector of $\bar R$, and complex conjugation reverses the sign of the real projector curvature, so charge conjugation maps $\LL_{\sigma,\bar R}$ to $-\LL_{\sigma,R}$ for every $\sigma$. Parity contributes the factor $\det p=-1$ of Proposition~\ref{prop:symmetric}, which comes from complementation of the chiral projectors. The two signs cancel. The usual Grassmann CP operation interchanges the column and row projectors of the Ginsparg--Wilson pair, and exterior product identifies the two determinant lines with their connections. The reconstructed measures therefore agree up to a constant phase on each component. For a group with abelian factors or a central quotient, a Chevalley involution of $G_{\rm sc}$ combined with inversion on the central torus preserves $\Gamma$ and carries every representation of $G$ to its conjugate (next paragraph), so the same comparison applies. The finite-spacing chiral action and external-line propagator retain the CP dependence that is inherent in Ginsparg--Wilson formulations of chiral gauge theories \cite{FIS}.

\paragraph{Descent of charge conjugation.}
Fix a maximal torus $T_{\rm sc}$ of $G_{\rm sc}$ and choose a
Chevalley basis of $\mathfrak g_{\rm sc}\otimes\CC$ relative to $\mathfrak t_{\rm sc}\otimes\CC$. On the complexified algebra the assignments
$H_i\mapsto-H_i$, $E_i\mapsto-F_i$, $F_i\mapsto-E_i$ preserve the
Cartan and Serre relations and square to the identity. They commute with
compact conjugation (the same assignments with complex conjugation of
scalars), so integrate on the simply connected compact group to an
involution $c$ whose restriction to $T_{\rm sc}$ is inversion. Every
central element lies in $T_{\rm sc}$, since it is conjugate into this
torus and its conjugacy class is a point. On the covering product put
$C(g,z)=(c(g),z^{-1})$. For every $\gamma\in\Gamma$ one has
$C(\gamma)=\gamma^{-1}$. Thus $C$ preserves the whole subgroup, including
a diagonally embedded one, and induces an involution on $G$. The image
of $T_{\rm sc}\times U(1)^k$ in the quotient is a maximal torus. On it
$\chi_{R\circ C}(t)=\chi_R(t^{-1})=\overline{\chi_R(t)}$ by unitarity.
Conjugacy into this torus and character orthogonality give
$R\circ C\simeq\bar R$ for each genuine $R$. This supplies the internal
group action used in the CP paragraph above.

\subsection{Proof of Proposition~\ref{prop:symmetric}}\label{proofs:signed-periods}

We prove Proposition~\ref{prop:symmetric} for the compact connected groups
of Theorem~\ref{thm:main}. The following working terms are used. The three children of a parent
in a split direction are its \emph{slots}; after the slot rotation one of them
carries the coarse operator (the \emph{active} slot) and the two others
(\emph{inactive}) are contracted to $\gamma_5$, after which they are
\emph{spectator blocks}; when two directions are split the slot with both labels
active is \emph{doubly active}. The first leg of a strip, which replaces the true transverse
hops affinely by copies of the parent hops (\emph{copied shifts}), is its
\emph{affine-copy leg}. A \emph{native} signed prescription is the
fixed-order construction performed directly in the signed coordinates. A
\emph{switch} is a single change of order or orientation at one round
between two schedules. The \emph{terminal generator} is the site gauge
generator left at the finest level of a telescope. A \emph{genuine}
spectrum is a representation of $G$ itself. The \emph{padded neighbourhood}
is a fixed neighbourhood of the physical links containing all ancestry paths,
and the \emph{folded extension} is the extension to independent group-valued
inputs of Appendix~\ref{app:locality}. The \emph{calibrated half-spin
example} is the $\mathbf{16}$ of $\Spin(10)$ with the reconstruction of
Appendix~\ref{supp:spin10}. Fix a genuine spectrum $R$ satisfying the cubic
and long-root conditions of that theorem, a faithful unitary representation
$\rho$, and kernel mass and Wilson parameter one. All spatial tori below
are rectangular and periodic, with a common choice of spin signs for the
fermions. A signed permutation transports these signs and the four periods.

\paragraph{Domain and prescription.}
Use the common reconstructed spatial connection of
Section~\ref{sec:reconstructed}, the same reflection-complementary profile
$\beta(1-u)=1-\beta(u)$ on each axis, equal weights for all shortest corner
words, the intrinsic coset mean for an invariant metric, and the shortest
slot rotation in Lemma~\ref{lem:split}. Start in the admissible domain
of Theorem~\ref{thm:main}, where the locality and endpoint estimates of
Section~\ref{abel:local} hold. The further hypotheses (D1), (D2) of
Proposition~\ref{prop:symmetric} use the following quantities. For original edge length $a$, put
\[
 \vartheta=a^2\max_{x,i<j,\,S\in\{\rho,R\}}\|dS(F_{ij}(x))\|_{\rm op}.
\]
Choose an invariant Euclidean norm on $\mathfrak g$, and $\varrho>0$ such that
$\exp_G$ is a diffeomorphism on $B_{2\varrho}(0)$ and
$\|dS(Z)\|_{\rm op}<\pi$ there for both $S$. Choose $b>0$ so that
$\|1-\rho(g)\|_{\rm op}<b$ implies $g\in\exp_G B_\varrho(0)$.
For instance take half the minimum of this defect on the compact
complement of $\exp_G B_\varrho(0)$, or take $b=1$ if the complement is empty.
Condition (D1) is $\sqrt{1-30\vartheta}-200\vartheta>0$ and (D2) is $4\vartheta/9<b$; for example $\vartheta<10^{-6}$ together with (D2) suffices. Alternatively, for the logarithm step
it suffices that the rectangle holonomies specified below belong to this
chart with both principal matrix logarithms induced from the same Lie
logarithm. The disks below are needed only on physical loops; the larger masked outer domain is needed only for locality. The inequalities hold throughout a single sufficiently small
faithful plaquette domain, since the reconstruction gives $\vartheta=O(\epsilon)$
with constants independent of periods, signs and sector. They impose no
bound on the original links or noncontractible Wilson lines.

A strip, directed from fine to coarse, is the three-leg kernel path of
Lemma~\ref{lem:split}: first replace the true transverse hops affinely by
copies of the parent hops, then rotate the three axial slots, then contract
the two inactive slots to $\gamma_5$. Four distinct axis splits form a
complete round. At a finite stopping depth embed successive strips in a
common Hilbert space by adding constant $\gamma_5$ blocks. For a closed loop
$U(t)$ the real period of a strip is the integral over its cylinder of
$\Omega(P)=i\Tr(P\,dP\wedge dP)$, with orientation $ds\wedge dt$, where
$P=(1+\sgn H)/2$. All arguments can be performed on the spatial cover using
the given spin equivariance. Piecewise smooth paths can be reparametrised
to be stationary at the joins.

\paragraph{Two elementary identities.}
The two-form $\Omega$ is closed, since $dP$ is off diagonal in
$\im P\oplus\ker P$, so that $\Tr((dP)^{\wedge3})=0$. A disk of gapped paths over
the entire loop time therefore gives an equality of real integrals by
Stokes on $D^2\times S^1$. If $Q(t)$ is a periodic spin-independent unitary
from one set of numerical frames to the other, let $X=Q^*\dot Q$. Then
\begin{equation}
 \int\bigl(\Omega(QPQ^*)-\Omega(P)\bigr)
 =i\int_{S^1}\Tr\bigl[(P(1,t)-P_+)X-(P(0,t)-P_+)X\bigr]dt .
 \label{proofs:real-frame}
\end{equation}
Indeed choose a periodic orthonormal range frame $E$ along $s=0$
(a unitary mismatch is connected to the identity), and extend it by
parallel transport in $s$. Then $i\,\vartheta\tr(E^*dE)=\Omega(P)$, and using
$QE$ adds $\Tr(PQ^*dQ)$ to the connection trace. The equal reference
terms can be subtracted at the two ends. This identity holds even if
$\tr X$ has nonzero integral.

\paragraph{Interchanging two axes.}
Change one adjacent pair of positively oriented axes $i,j$ at a
prescribed finite refinement depth.
Use the parent mesh before either refinement and keep permanent labels
$(k_i,k_j)\in\{0,1,2\}^2$ for the final nine slots. The two child
frames are obtained by transporting from the same parent in the two
different orders. Their comparison $g$ at a child is the transport round
the rectangle with sides at most $2a/3$. Its defect in each representation
is bounded by $4\vartheta/9$. This follows by sweeping the rectangle by parallel
segments and integrating the curvature conjugated by unitary transports.
The same formula applies to a rectangle crossing a seam on the cover.
The doubly active slot has $g=1$; more generally $g=1$ whenever $k_i=0$ or $k_j=0$. In the chart above the bridge
$g_u=\exp_G(u\log_G g)$ is periodic in $t$, and
$\|S(g_u)-1\|_{\rm op}\le 4\vartheta/9$ by the principal eigenangles.
All the $g$'s act as site multipliers, after a time-independent relabelling.

We describe a disk for the two paths, including this bridge at their fine
ends. In the model nine-slot space write $T_k$ for the parent forward
unitary shifts, seam signs included,
$\Theta_k=\operatorname{diag}(T_k,1,1)$ on slot index $k$, and
$\mathcal S_k(v)=O_k(v)\Theta_k$ for $k=i,j$. Here $O_k$ rotates the cyclic permutation
$C(v_0,v_1,v_2)=(v_1,v_2,v_0)$ along the shortest real rotation to
$\Theta_0=\operatorname{diag}(1,-1,-1)$ and acts trivially on the other slot
index. Use the copied $T_\ell$ in the other directions. In particular at
$v=0$ transport is the identity for a hop staying at one parent and the
parent edge upon crossing. Consider the mass-one Wilson kernel
\[
 H(v,w)=\gamma_5\bigl(W(\mathcal S_i(v),\mathcal S_j(w),T_\perp)-1\bigr),
 \qquad 0\le v,w\le1 .
\]
For distinct axes every forward commutator has norm at most $\vartheta$.
The numerical rotations on distinct digits commute with each other and
with the other digit's $\Theta$. The resulting $[\Theta_i,\Theta_j]$ has only the
doubly active block $[T_i,T_j]$, bounded by the parent rectangle estimate.
The transverse cases are the same, and multiplying by unitaries gives
the adjoint commutator bounds. The shift-algebra inequality in
Lemma~\ref{lem:split} gives gap $\sqrt{1-30\vartheta}$ on this square.

At $v=1$ each inactive $i$-slot has shift $-1$ in direction $i$.
Hence $\operatorname{Re}(\gamma_5 H)\ge1$ on it throughout the $j$ rotation:
that axial Wilson term gives two before subtraction of the mass, and all
other real Wilson terms are positive semidefinite. The Hermitian kernels
satisfying this inequality form a convex set, all of gap at least one.
Append to the common last corner of the square a straight contraction
of every block having an inactive digit to $\gamma_5$. On the side
$v=1$ this gives the same path on the active $i$-block as first freezing
the inactive $i$-slots and then performing the $j$ split, after insertion
of constant waits. On the other blocks interpolate the two paths
pointwise in that convex set, keeping the endpoints fixed. The side
$w=1$ admits the same construction with $i,j$ exchanged. Each ordering's
initial affine-copy legs are constant in the model. The square with these
side homotopies fills the two complete model paths.

To compare the actual boundary with this model, an edge coefficient in
parent frames follows at most two straight child segments, the edge and
two reverse child segments. Close it with the reverse of the model edge,
whose length is at most $a$. The polygon on the cover closes also for
a hop crossing the period seam. It has at most six axis segments of length
$\le a$. Cone each segment to the first vertex. The sum of the absolute
coordinate areas of these triangles is bounded by
$6(6a)a/2=18a^2$, since the radial vector has $\ell^1$ norm at most $6a$.
Curvature integration on these triangles and the triangle inequality
give norm error $18\vartheta$ on each coefficient. It also bounds an intermediate
copy or an active parent coefficient, whose path is shorter. Site
permutations preserve this bound on the whole shift and multiplying by
a numerical slot rotation preserves it too. The eight Wilson hop
coefficients each have norm at most one, so the kernel error is at most
$144\vartheta$. The same estimate holds along the affine and contraction legs by
convexity and direct sums. The fine-end bridge conjugates one actual
kernel by $R(g_u)$ and costs at most $2(4\vartheta/9)13$ additionally, using
$\|H\|\le13$. Thus every point of the actual closed boundary, including
the fine bridge and the common coarse endpoint, is within $200\vartheta$ of the
corresponding model boundary. Interpolating these boundaries linearly
is a gapped annulus because $\sqrt{1-30\vartheta}-200\vartheta>0$. The boundary and
the model disk vary periodically in $t$. This proves the required real
Stokes identity with the fine bridge included.

Use identical subsequent splits in the two schedules. The frame change
$g$ at a switched child is simply copied along its later descendants,
because the two frames are subsequently transported on identical geometric
segments. The same copying rule extends the bridge $g_u$. Conjugate each
later strip by this bridge to extend the disk. On the coarse face of each
strip the active block reproduces the earlier face, and the constant
spectator projectors commute with $g_u$. The only uncancelled boundary
is the terminal bridge. On this conjugation cylinder the curvature integral
is, up to its boundary orientation,
$i\int\Tr((P_h-P_+)R(g)^*\partial_tR(g))\,dt$. To see the subtraction
here, trivialise the range at $u=0$ periodically and transport the frame
by $R(g_u)$. The reference term is $i\int\Tr(P_+ R(g)^*\partial_tR(g))dt$;
it is zero since each site loop $g$ contracts via the periodic $g_u$,
so the winding of its reference determinant is zero. This uses no
trace-free condition on $dR(\mathfrak g)$. The terminal generator is
bounded on the loop independently of $h$, being copied from a fixed
finite set of switches. The relative site estimate
\eqref{eq:fixed} with Section~\ref{abel:local} bounds this integral by
$O_{\gamma,\mathrm{switch}}(h^4)$.

\paragraph{Reversing one split.}
Compare the positive and negative descriptions of the three children of
one parent in direction $i$. A child at positive offset $1/3$ or $2/3$
is at negative offset $-2/3$ or $-1/3$ of the next parent. The two
collinear transport paths give precisely the full parent edge between
their frames. With $T=T_i$ and $\Pi$ interchanging slots one and two,
the change from negative to positive coordinates is
$Q=\operatorname{diag}(1,T,T)\Pi$. It fixes the active slot. The
permutation and seam signs in $T$ are independent of $t$, so $Q^*\dot Q$
is a site multiplier with entries in $dR(\mathfrak g)$. The norm of $T-1$
may be large even for zero curvature.

Set $\Theta(T)=\operatorname{diag}(T,1,1)$. In positive coordinates the
rotated axial shift is $O(v)\Theta(T)$. In negative coordinates the negative
shift is $O(v)\Theta(T^*)$, so the positive shift is its adjoint.
Since $Q=(1_3\otimes T)\Theta(T)^*\Pi$, moving this adjoint into positive
coordinates gives
\[
 Q\Theta(T)O(v)^tQ^*=\Pi O(v)^t\Pi\Theta(T)=O(v)\Theta(T).
\]
The isometry $A\mapsto\Pi A^t\Pi$ fixes both endpoints of the
shortest rotation. They differ by a rotation through $2\pi/3<\pi$,
so uniqueness of the constant-speed shortest geodesic gives the last
equality pointwise. On the two nonvertex slots a copied transverse
shift changes from $U$ to $TUT^*$, at distance $\|[T,U]\|\le \vartheta$.
The true fine endpoints coincide after this alignment and so do the
coarse endpoints $H_{\rm parent}\oplus\gamma_5\oplus\gamma_5$. The
affine-copy legs, the rotation and the spectator contractions differ
in common coordinates by at most $6\vartheta$ from the three transverse pairs
of hops. The ordinary strip gap is $\sqrt{1-30\vartheta}-4\vartheta$ by
Lemma~\ref{lem:split}. Straight interpolation therefore gives
a disk relative to the endpoints with gap $\sqrt{1-30\vartheta}-10\vartheta$.
This compares the positive path to the \emph{conjugated} negative path.

Apply \eqref{proofs:real-frame} to return to the native negative
coordinates. At the coarse endpoint the active slot has $X=0$ and
each spectator has $P=P_+$. At subsequent splits $Q$ is copied from
the parent, up to a fixed site relabelling, so it intertwines the
whole subsequent strip, including the numerical slot rotation.
Equation~\eqref{proofs:real-frame} telescopes the relative endpoint
terms, leaving just the terminal $P_h-P_+$ insertion. Its generator is
again copied from the finite switched mesh and its integral is
$O_{\gamma,\mathrm{switch}}(h^4)$. Subtracting the same reference at
both endpoints is essential here, since no determinant-winding or small
logarithm assertion about $T$ is available. Thus each single finite
reversal, like each adjacent interchange, leaves the infinite real period
unchanged. Interchanges with prescribed negative directions can equally
be made in the corresponding signed coordinates, or by first undoing
the two signs and then restoring them after the interchange.

\paragraph{Infinite schedules and covariance.}
\begin{lemma}[Uniform strip bounds]\label{proofs:uniform-strips}
The strip bounds \eqref{abel:strip-bound} hold with constants independent of the order and orientations of the splits, also when these are chosen afresh at each round. In particular, after round $N$ the complete tail of a schedule has real integral bounded by $C_\gamma3^{-4N}/(1-3^{-4})$ on every closed loop $\gamma$, uniformly in those choices.
\end{lemma}
\begin{proof}
The
per-round stencils are signed relabellings of finitely many stencils.
The only dependence on earlier choices in the local bound is transport
along the ancestry: its total absolute length per axis is at most
$a\sum_{k\ge0}(2/3)3^{-k}=a$. All paths and their original-link
derivatives thus lie in a fixed padded neighbourhood, with uniform
fixed-order bounds by the transport differential equation, as in
Appendix~\ref{app:locality}. Reflection of the marked free stencil
in Section~\ref{abel:local} still uses a direction transverse to its
split and hop. The spin-sign and folded-extension estimates use the
same graph distances. Consequently the complete tail after round $N$
has real integral bounded by $C_\gamma3^{-4N}/(1-3^{-4})$ uniformly in
those choices; the locality estimates of Appendix~\ref{app:locality} apply verbatim.
\end{proof}
This lemma is used both for the tails and for the hybrid schedules below. Match a second schedule on its first $N$ rounds and the
first schedule thereafter. This changes only finitely many switches
and leaves the infinite period of the first schedule unchanged.
Comparing the two remaining tails and sending $N$ to infinity proves
equality of the two real periods.

Finally the signed prescriptions just compared give the pullbacks in
\eqref{eq:Lsym}. Corner weights are carried into one another by the
complementary profile, shortest words are permuted, and unitary polar
factors, spectral projections, the unique coset mean and projection of
the connection commute with these relabellings. The isomorphism carries
each original vertex frame to its relabelled physical frame. Parallel
transport then carries each inherited frame to the frame for the
transformed signed schedule. If local chart anchors change, their
endpoint frame maps cancel in composing transport along the same
geometric segments. The constant spin lift of a signed permutation
$\sigma$ implements its action on the $\gamma_j$ and multiplies
$\gamma_5$ by $\det\sigma$. Hence an improper transformation complements
each occupied projector and its reference, including the spectator slots.
Since $\Omega(1-P)=-\Omega(P)$, the factor $\det\sigma$ in \eqref{eq:Lsym}
gives exactly the native signed period. The mean of the $384$ currents
therefore has the same period on every loop as the fixed prescription
and inherits its Wilson equation. The statement of Proposition~\ref{prop:symmetric} about the measure uses the uniqueness of the reconstructed measure up to one constant phase per component (Proposition~\ref{prop:reconstruction}): a proper transformation maps the measure of $\LL_{\rm sym}$ to a measure with the same current. Each native signed prescription satisfies
the same endpoint Ward and curvature identities by the strip telescope.
These identities are linear and the locality seminorm is convex. Reindexing gives the signed transformation law, and
translations commute with every step. Only signed permutations preserving
the periods and spin signs act internally on a specified torus.

For the calibrated half-spin example we check (D1) and (D2) directly; the threshold $10^{-6}$ is not needed. With physical plaquette defect $e<10^{-11}$ let
$f=311040\pi^2 e$. The mean derivative estimate in
Appendix~\ref{supp:spin10}, using its $D\le24f$ before rounding, gives
$\vartheta\le4f+2[(96\pi+24)f]^2<3.24\cdot10^{-4}$ (use $\pi<22/7$). Both displayed disk gaps are
positive at this value, so (D1) holds. The represented logarithm of a rectangle there
has Hilbert--Schmidt norm $\le 8(4\vartheta/9)<\pi/8$ and lies in the half-spin
Lie algebra by that same calculation, so (D2) holds in its alternative form. The larger masked domain used
for locality need only satisfy the single-strip bounds proved there.

\section{Reduction and separation for non-liftable flux}\label{supp:history}

This section gives the complete proofs of Lemmas~\ref{abel:wedge} and~\ref{abel:branch-returns}.

\label{supp:proofs-history}

Fix a closed history $\gamma$ after the physical cutoff of
Theorem~\ref{thm:main} has been chosen. Reparametrising each smooth
piece to be flat at its ends preserves parallel transport. The
reconstruction of Section~\ref{sec:edges} then gives a smooth principal
$G$-bundle $E$ over $X=T^4\times S^1$, with the actual identification at the
ends of the time interval. All distances below use the flat product metric
with time circumference one and spatial circumferences $L_j$. We give the
details of Lemmas~\ref{abel:wedge} and~\ref{abel:branch-returns}.

\paragraph{The lift through the wedge.}
Write $I=\SU(2)^s$ and choose the long-root map $I\to G$. There is also
a torus map $T\to G$ inducing a surjection $\Lambda=\pi_1T\to A=\pi_1G$.
For instance take a maximal torus of $G$. In the universal cover
$G_{\rm sc}\times\RR^k$, every deck element is central and belongs to
the product of a maximal torus of $G_{\rm sc}$ with $\RR^k$. A path
from the identity to this element in that product projects to the
required loop. Put $r=\dim T$. The two homomorphisms induce a based map
$f:W=BI\vee BT\to BG$. No commutation between their images is required.

In the product cell structure, every cell of $(BI\times BT,W)$ has
dimension at least six. Indeed $B\SU(2)=\mathbb HP^\infty$ has first
positive cell of dimension four and $BU(1)=\mathbb CP^\infty$ of dimension
two. Relative cellular approximation makes $W\to BI\times BT$ an
isomorphism on $\pi_j$ for $j\le4$ and a surjection for $j=5$.
The long-root connectivity lemma, Lemma~\ref{lem:connect}, makes
$I\to G$ an isomorphism on $\pi_3$ and a surjection on $\pi_4$:
the covering map of $G$ preserves these groups and its vector factor
is contractible. Thus $\pi_4 f$ is an isomorphism, and $\pi_5 f$ is
onto already on the $BI$ arm. Both spaces are simply connected, both
have $\pi_3=0$, and $\pi_2 f$ is $\Lambda\to A$. The homotopy
sequence of the homotopy fibre $F_f$ gives
\[
 \pi_1 F_f=0,\qquad \pi_2F_f=\ker(\Lambda\to A),\qquad
 \pi_3 F_f=\pi_4 F_f=0 .
\]
Let $g:X\to BG$ classify $E$. Since the three-type of $BG$ is
$K(A,2)$, $g$ gives a primary class $\theta\in H^2(X;A)$.
By the universal coefficient theorem $H^2(X;A)\simeq A^{10}$ and
$H^2(X;\Lambda)\simeq\Lambda^{10}$ naturally: $H_1$ and $H_2$ are
free and the ten coordinate two-tori are a basis of $H_2$.
Arbitrarily lift the six magnetic and four temporal periods of $\theta$ to
$\Lambda$. The resulting class is represented by $b:X\to BT$.
On $X^{(3)}$ the maps $fb$ (using the torus inclusion) and $g$ are
homotopic, since their primary classes agree there and the fibre of
$BG\to K(A,2)$ is 3-connected. This homotopy gives a section over
$X^{(3)}$ of the pullback by $g$ of the mapping-path fibration for $f$.
Its obstruction on each four-cell, respectively five-cell, lies in
$\pi_3 F_f$, respectively $\pi_4 F_f$. Extending one skeleton at a
time gives a map $u:X\to W$ together with $fu\simeq g$.
The torus component of $u$ still has the specified class, since
restriction in degree two to the three-skeleton is injective.
This constructs the reduction on the clutched bundle even when $\theta$
does not lift to the indicated covering group of $G$. The only possibly nonzero obstruction group, $H^3(X;\ker(\Lambda\to A))$ for a lift on the three-skeleton, never arises: the lift on $X^{(3)}$ is chosen explicitly from a torus bundle with the lifted periods, and $[X^{(3)},BG]=H^2(X^{(3)};A)$.

\paragraph{Smooth branches with a common product frame.}
Take $u$ cellular. Its image lies in the wedge of the finite models
$Y_I=(\mathbb HP^1)^s$ and $Y_T=(\mathbb CP^2)^r$, since the next
factor cells have dimensions eight and six. Let $u_j:X\to Y_j$ be its
two components under the inclusion of the wedge in the product, and
let $o_j$ denote their basepoints. Choose a normal ball of radius
$4b_j$ about $o_j$ in each nontrivial model. In these coordinates
multiply the radial vector by a smooth function equal to zero for
radius $\le b_j$ and to one for radius $\ge 2b_j$, extended by the
identity outside. Linear interpolation of the multiplier gives a
basepoint-preserving homotopy. After this operation the support of
$u_j-o_j$ (the closure of $\{u_j\ne o_j\}$) lies in the original
closed set $K_j^0=\{d(u_j^{\rm orig},o_j)\ge b_j\}$. These two
closed sets are disjoint because the original map goes to the wedge.

Here is a relative smoothing which keeps that separation. Realise each
projective factor as the orthogonal rank-one projectors in the corresponding
complex or quaternionic Hermitian matrices. Periodically convolve these
continuous projector entries on $X$ with a nonnegative smooth mollifier
of integral one supported in a ball of radius $\varepsilon$. Take
$\varepsilon$ less than one tenth of both the injectivity radius of $X$
and the distance between the two $K_j^0$ (use $+\infty$ if one is empty),
and small enough
that the uniform convolution error per projector is $<1/4$. Uniform
continuity on $X$ gives such an $\varepsilon$. Project each convolution
back to its eigenspace above $1/2$ by spectral calculus. The resulting
maps $w_j$ are smooth, and constant off the closed $\varepsilon$-neighbourhood
$K_j$ of $K_j^0$. Applying the same spectral projection along the straight
interpolation from the original flattened projector to its convolution
gives a homotopy constant off $K_j$. The $K_j$ are disjoint throughout,
so these homotopies take values in the wedge.

Before gluing we fix the geometry. Write $K_I,K_T$ for the two closed sets just obtained ($K_j$ for the arm $j$); they are disjoint. If both are nonempty set
\[
 \kappa=\tfrac1{40}\min\{1,\operatorname{inj}X, d_X(K_I,K_T)\}>0 .
\]
Convolving $d_X(\cdot,K_T)$ with a smooth mollifier of radius $\kappa/2$
gives a smooth 1-Lipschitz function $p$ with uniform error at most
$\kappa/2$. Put $U=\{p<7\kappa\}$ and $V=\{p>5\kappa\}$. Thus $U$ contains $K_T$, $V$ contains $K_I$, and both branches
will have their product frames for $4\kappa<p<12\kappa$.

Pull back the products of quaternionic and complex Hopf frame bundles
with their projected connections by $w_I,w_T$. They give smooth $I$-
and $T$-bundles $E_I^0,E_T^0$. Each has a specified flat product frame
off its own $K_j$, obtained by fixing one frame of its base-point fibre.
Extend by the two homomorphisms to $G$. Glue the two extended bundles,
the torus branch over $U$ and the root branch over $V$, by identifying the
base-point frames on the overlap $U\cap V$, which lies in the common exterior. Their connections agree there
and define $A_{\rm sep}$ on the glued bundle. This is the pullback of
the extension on the wedge obtained by identifying its two base fibres,
hence has class $fu\simeq g$. A continuous isomorphism to $E$ may
be taken smooth: in a faithful unitary embedding approximate its frame
matrix locally by smooth sections of the matrix-homomorphism bundle
and patch using a partition of unity. Orthogonal tubular retraction
onto the fibre of $G$-isomorphisms is defined for uniformly small
error. It is equivariant under the left and right frame actions, which
preserve the matrix metric, and so gives a global smooth isomorphism.
Transfer $A_{\rm sep}$ using it. If an arm is constant, its connection
is product-flat everywhere and the determinant factorisation below
already holds exactly. We treat two nonempty supports from now on.

\paragraph{The comparison cylinder.}
Write $E_I,E_T,E_{\rm sep}$ for the associated rank-$n_R$ colour bundles,
$n_R=\dim R$, with the connections just described, and use the cover $U,V$ and the function $p$ fixed above.

Over $[0,1]_v\times U$ take $E_T\oplus\CC^{n_R}$, and over
$[0,1]_v\times V$ take $E_I\oplus\CC^{n_R}$. Use the given connections
in all $X$ directions. Identify inner with outer fibre coordinates
in the overlap by the matrix
\[
 L(v)=\begin{pmatrix}\cos(\pi v/2)&-\sin(\pi v/2)\\
             \sin(\pi v/2)&\cos(\pi v/2)\end{pmatrix}\otimes 1_{n_R} .
\]
At zero this is $E_{\rm sep}\oplus\CC^{n_R}$. At one it identifies the
nontrivial inner block with the exterior product block and the exterior
nontrivial block with the inner product block, up to constant signs.
It therefore gives $E_I\oplus E_T$ with its direct-sum connection.
This construction takes place on $X$, including all time transition maps.
Choose any smooth $\chi:\RR\to[0,1]$ equal to one on $(-\infty,8\kappa]$ and
zero on $[10\kappa,\infty)$. The $v$-potential is zero on $U$ and
$-\chi(p)L'L^{-1}$ in the exterior frame on $V$, extended by zero for
$p\ge10\kappa$. On the overlap this is exactly the transformed zero
potential. The mixed curvature $F_{v\alpha}$, $\alpha=t,1,\ldots,4$,
is supported in $\Sigma=\{8\kappa\le p\le10\kappa\}$, since the spatial and temporal
potentials are zero there in the product frame and independent of $v$
away from it. The curvature $F_{tj}$ is supported in $K=K_I\cup K_T$.
The Lipschitz bound on $p$ gives $d_X(\Sigma,K)>6\kappa$.

\paragraph{Two localised traces.}
At spatial spacing $h=3^{-N}$, a transcript means parallel transport
along the spatial edges at fixed $(v,t)$. Write $H$ for its dimensionless
mass-one Wilson kernel, $P=(1+\sgn H)/2$, $P_+=(1+\gamma_5)/2$.
Let $\nabla_v,\nabla_t$ denote the induced site covariant derivatives. Define
$W_h$ as the determinant of parallel transport for $P\nabla_t$ divided by
the reference determinant for $P_+\nabla_t$, with the same time identification.
Squaring the projected connection in the two parameter directions gives
$P F_{vt}^{\rm sites}P+P[[\nabla_v,P],[\nabla_t,P]]P$ on its range. This follows
by the product rule and $P[\nabla_\alpha,P]P=0$. Subtracting the reference
curvature, with $[\nabla_\alpha,P_+]=0$, gives the scalar curvature
\[
 \mathcal F_{vt}=
 \Tr P[[\nabla_v,P],[\nabla_t,P]]
       +\Tr((P-P_+)F_{vt}^{\rm sites}).
\]
The second trace is needed even in a sector of nonzero index.

Put $\beta=20$, which exceeds $\|H\|$ by the Wilson stencil and unitarity
of all eight shifts. On this fixed smooth compact cylinder let
$F_*=1+\max_{i,j}\sup\|dR(F_{ij})\|$, measured in $R$ on the rank-$2n_R$ doubled bundle; the spatial curvature of the doubled connection does not depend on $v$, so the bounds below hold on the whole cylinder. The plaquette defect is at most
$h^2 F_*$ by differentiating transport across the plaquette and integrating
the conjugated curvature. Take $h$ so small that $h^2 F_*<1/60$.
The gap estimate in Section~\ref{sec:measure} gives $H^2\ge1/2$.
Set $\tau=1-1/(2\beta^2)<1$. With $S=1-H^2/\beta^2$ one has $0\le S\le \tau$, and
\[
 P_m=\tfrac12+\tfrac{H}{2\beta}\sum_{j=0}^{m}4^{-j}\binom{2j}{j}S^j .
\]
The omitted tail has norm $\le \tau^{m+1}/(2(1-\tau))$. For a directed edge
$e$ the covariant derivative of its parallel transport is, up to the
edge orientation, the integral of $F_{\alpha j}$ along it with a unitary
transport on each side. This follows by differentiating its transport
ODE with both endpoint covariant derivatives. In particular
$[\nabla_\alpha,H]$ has range one, is supported on edges meeting
$\operatorname{supp}F_{\alpha j}$, and has norm bounded by
$8h\max_j\sup\|F_{\alpha j}\|$ for $\alpha=v,t$.
Differentiating the series gives, for a cylinder-dependent $C$,
\[
 \|[\nabla_\alpha,P-P_m]\|\le C(m+2)\tau^m .
\]
Indeed the derivative of $S^j$ has at most $j$ terms bounded by
$\tau^{j-1}2\|[\nabla_\alpha,H]\|/\beta$.
All these estimates hold for every boundary sign.

Take $h<\kappa/16$ and $m=\lfloor \kappa/(16h)\rfloor$. Every term in
$P_m[[\nabla_v,P_m],[\nabla_t,P_m]]$ has a path of total length
$\le 3(2m+1)h<\kappa$, with one differentiated edge of each type.
A nonzero trace would have to visit both $\Sigma$ and $K$ at the same time,
which their distance forbids. For the site trace at a point of $\Sigma$ all
paths in $P_m-P_+$ stay in a spatial ball of radius $\kappa$, in the flat
frame and within the injectivity radius. A local spin frame there
removes any seam sign. Its diagonal is the free-lattice diagonal.
The spin trace of the constant subtraction $1/2-P_+$ is zero.
In the free Fourier symbol $H(p)^2$ is scalar by the Clifford relations,
and $H(p)$ is a combination of the traceless matrices $\gamma_5$ and
$\gamma_5\gamma_j$. Hence the diagonal of every $HS^j$ has zero
spin trace, also after multiplication by the site colour matrix.
Both truncated traces vanish exactly.

The site Hilbert space has dimension
$8n_R(\prod_i L_i)h^{-4}$. Submultiplicativity and
$|\Tr A|\le\dim(\mathcal H)\|A\|$, applied to the differences of the
truncated and complete traces, bound $|\mathcal F_{vt}|$ by
$C_Xh^{-4}(m+2)\tau^m$. In particular, with
$c=\kappa|\log \tau|/32$ this is $O_X(e^{-c/h})$ uniformly on the unit
parameter cylinder. The relative determinant line is trivial as a line
bundle on that cylinder since $H^2([0,1]\times S^1;\ZZ)=0$.
In a unit frame Stokes's theorem compares its parallel returns by
the exponential of minus its integrated curvature. At one end the
added product-flat bundle has unit relative return, and at the other
the two determinants multiply. The resulting estimate is
\[
 W_h(E_{\rm sep})=W_h(E_I)W_h(E_T)\bigl(1+O_X(e^{-c/h})\bigr).
\]

\paragraph{Returning to the physical history.}
There are two other cylinders in the application. First interpolate
affinely on the original $G$-bundle between its reconstructed connection
and $A_{\rm sep}$. Keep the inherited site frames fixed in the
interpolation parameter. Their time velocities are bounded by the
initial velocity and the mixed curvature integrated along the ancestral
paths, whose total length is bounded as in Section~\ref{sec:unwind}.
In these frames an edge velocity is the sum of bounded endpoint terms
and an $O_X(h)$ mixed-curvature integral. Hence
\eqref{eq:fixed}, in the form established in Section~\ref{abel:local},
and Lemma~\ref{lem:unwind} give the phase ratio
$\TT_R(F_h\gamma)/W_h(E_{\rm sep})=\exp[-i(C_h+\mathcal M_h)]$ with
$C_h=O_X(h^2)$, $\mathcal M_h=O_X(h^4)$. Here one uses the cubic of the
full group throughout the interpolation.

Next, on the torus branch choose the constant magnetic field and
concatenated Wilson windings of Section~\ref{abel:torus}. Their
$T$-bundle agrees with $E_T^0$ since all ten torus periods agree and
$BT=K(\Lambda,2)$; a smooth isomorphism is produced as in the smoothing paragraph above. An affine interpolation of full torus connections
on this bundle has covariant edge velocities $O_X(h)$ and bounded site
$F_{vt}$. Applying the same two fixed-cylinder estimates to the two
traces of $\mathcal F_{vt}$ for $R|_T$, with \eqref{eq:fixed} for $R|_T$ and its restricted cubic, shows that the ratio of the
two covariant torus returns tends to one. The root and canonical torus
returns can now be evaluated separately as in Section~\ref{abel:torus}.
This comparison uses only the fine-mesh limit for the chosen clutched
history. The physical plaquette cutoff precedes every choice of $\kappa$,
$F_*$ and refinement depth made here.

\section{Kernel masses}\label{supp:mass}

\label{supp:proofs-mass}
This is the proof of Corollary~\ref{cor:mass}. Necessity uses the same mass-one index input as Theorem~\ref{thm:main}. Two currents realise condition (b): the current $\LL_M=\LL_1+B_{1M}$ of \eqref{supp:eq-physical-mass-strip} below, on the \emph{band cutoff} $\epsilon_K$ defined in the first paragraph of the proof, and the directional current \eqref{eq:direct} built at mass $M$ in every strip, on the smaller cutoff of the last paragraph, which also requires $a^2\max_{i,j}\|dR(F_{ij})\|<g/100$ for the reconstructed connection.

\begin{proof}
Write $\bar K$ for the closed interval spanned by $K\cup\{1\}$ and
$g=1-\max_{m\in \bar K}|m-1|>0$. Set $H_m=\gamma_5(W-m)$ and
$P_m=(1+\sgn H_m)/2$. At mass one the plaquette estimate
\cite[(2.15)--(2.16), Appendix C]{HJL} bounds $H_1^2$ below by
$1-30e$ if $\|1-R(U_p)\|\le e$. It holds with arbitrary period and spin
sign since each plaquette bounds the commutators of the four unitary
shifts and their inverses. Take an outer faithful cutoff $\epsilon_o$ (a bound on $\|1-\rho(U_p)\|_{\rm op}$, larger than the physical cutoff)
so that $e<g/100$. Such a cutoff exists by compactness of $G$ and
faithfulness of $\rho$. For $m\in \bar K$ the triangle inequality on each
unit vector, together with $\sqrt{1-x}\ge1-x$ on $[0,1]$, gives
\[
 \sigma_{\min}(H_m)\ge\sqrt{1-30e}-|m-1|\ge g-30e>g/2 .
\]
The eight hopping terms in $W$ each have norm at most one when their
spin coefficients are written as $(1\pm\gamma_\mu)/2$.
Thus $\|H_m\|\le |4-m|+8<12$ throughout $\bar K$.

Let $\LL_1$ be the current of the theorem on its admissible domain.
Intersect that domain with the smaller physical cutoff specified below; the resulting physical cutoff $\epsilon_K=\min\{\epsilon_{G,R,\rho},\epsilon_o/(4\sqrt{\dim\rho})\}$ is the band cutoff.
For a tangent vector $\eta$ in link space define, with the signed
orientation of the interval even when $M<1$,
\begin{equation}
 B_{1M}(\eta)=\int_1^M i\Tr P_m[\partial_m P_m,\delta_\eta P_m]\,dm,
 \qquad \LL_M=\LL_1+B_{1M}.
 \label{supp:eq-physical-mass-strip}
\end{equation}
All factors transform by the same site conjugation, so the one-form is
gauge covariant in link components. We first prove its uniform locality,
then its exact identities.

\emph{Locality on independent links.}
Put $\beta=16$, $A_m=1-H_m^2/\beta^2$, and $\tau=1-(g/(2\beta))^2$. The sign has the
norm-convergent expansion
\[
 Q_m=\sgn H_m=\frac{H_m}{\beta}\sum_{j\ge0}
       4^{-j}\binom{2j}{j}A_m^j,\qquad \|A_m\|\le \tau<1 .
\]
In the full trace the curvature integrand equals
$i\Tr Q_m[\partial_m Q_m,\delta_\eta Q_m]/8$, since the trace of the
omitted commutator is zero. For the component at one link $I$, expand
the three factors to total order $k$ in the powers of $A_m$.
There are $\binom{k+2}{2}$ index triples. Resolving the single
$\delta_I H_m$ insertion marks that link, including its reverse
orientation. Cyclically place this insertion first. It has rank bounded
by $8\dim R$, and the rest of the product has propagation at most
$2k+3$ lattice steps; we call these the \emph{marked polynomial paths}. These assertions also hold for a length-one
circle where the endpoints coincide.

For any fixed ordered list of $\ell$ further link derivatives, Leibniz'
rule gives $O_\ell((k+1)^{\ell+2})$ placements per triple. At most
$\ell+2$ of the $k$ contractions $A_m$ are differentiated.
Derivatives of $H_m$ and $H_m^2$ of each fixed order are bounded in
operator norm by the finite stencil and compactness of the group.
The marked insertion, including its derivatives, has bounded trace norm.
Each trace is consequently bounded by
$C_\ell(k+1)^{\nu_\ell}\tau^k$ after summing placements and triples, absorbing
$\tau^{-\ell-2}$ in $C_\ell$. This estimate uses the full powers of $A_m$
as contractions before taking absolute values.

Here are extensions realising the supremum in \eqref{eq:local}.
Take a coordinate box containing every path of length $2k+3$ meeting the
mark and a further two layers. Retain a full circle in each direction
where this box would meet itself. Each other coordinate interval of $n$
edges is doubled by the walk $0,1,\ldots,n,n-1,\ldots,0$.
Pull back each link, using its inverse on the return part.
Every doubled plaquette is conjugate to an input square or its inverse.
Wrapped directions keep their spin signs. On a cut interval a fixed
site sign moves the seam outside the marked polynomial paths.
On the doubled box evaluate the same marked trace, inserting
$\delta_I H_m$ only at the original copy of the mark. Finite propagation
gives its original value on physical data. Multiply by the product over
box plaquettes of smooth functions of $\|1-\rho(U_p)\|_{\rm HS}^2$ taking
values in $[0,1]$, equal to one below $\epsilon_o^2/16$ and zero above
$\epsilon_o^2/4$. On the support the doubled Wilson kernel obeys the
outer gap. For $\epsilon\le\epsilon_o/(4\sqrt{\dim\rho})$ the masks are
identically one on the physical domain. The masked polynomials are
smooth functions of unrestricted links. Each box has at most
$C(k+1)^4$ links and squares. Derivatives of the product of masks and
the sum over ordered derivative labels in that box cost only powers
of $k+1$ at each fixed $\ell$. Repeated folded variables have a bounded
number of copies per stencil row. The same trace-norm bound thus holds
on all independent inputs with a possibly larger $\nu_\ell$.
The graph radius (the graph distance from the output link to the farthest input link on which the term depends) is at most $c(k+1)$ for a fixed numerical $c$.
Grouping by that radius and taking
$0<\lambda< -\log(\tau)/c$ makes the weighted sum converge at every order.
Integration in $m$ costs at most one. Take the smaller of this exponent
and the mass-one exponent. This proves (i) with one expansion on all
components and gives smoothness by convergence in every derivative norm.

\emph{Ward identity and all periods.}
Write $\Omega=i\Tr P\,dP\wedge dP$ on the product of $\bar K$ with link
space. Since $dP$ is off diagonal for the splitting by $P$, the trace
of its exterior cube is zero. Hence $d\Omega=0$ and interval
integration gives $d B_{1M}=\Omega_M-\Omega_1$. For a site gauge
generator acting by a skew matrix $\Xi$, $\delta_\Xi P=[\Xi,P]$.
Multiplying the two off-diagonal blocks gives
\[
 \Tr P[\partial_mP,[\Xi,P]]=\Tr((\partial_mP)\Xi),
 \qquad
 B_{1M}(\delta_\Xi)= i\Tr((P_M-P_1)\Xi).
\]
The right side is the difference of the relative Ward moments
$i\Tr((P_m-P_+)\Xi)$. Taking a generator supported at each individual
site proves \eqref{eq:ward} at the new mass.

For any closed piecewise smooth loop of links, its Kato return is the
determinant of parallel transport in the occupied space as defined in
\eqref{eq:loop}. Choose an orthonormal range frame periodic along the
loop at mass one (join its unitary endpoint mismatch to the identity),
and extend it by Kato transport in $m$. The determinant connection form
$a=\tr E^*dE$ in this frame satisfies $da=-i\Omega$ and its return is
$\exp(-\oint a)$. Stokes' theorem with orientation $dm\wedge dt$ gives
\[
   \frac{\TT_M(\gamma)}{\TT_1(\gamma)}
         =\exp\!\left(i\oint_\gamma B_{1M}\right).
\]
The reference space is constant. This proves (iii) for the one-form in
\eqref{supp:eq-physical-mass-strip} on every loop and hence (b) and
(c) under (a), by Proposition~\ref{prop:reconstruction}.

Conversely, Kato transport along $m$ at fixed links is smooth in
the links and intertwines their site gauge actions because its generator
$[\partial_mP_m,P_m]$ does. Tensor its determinant with the identity on
the dual reference determinant. This gives an equivariant isometry of
the relative lines at masses $1$ and $M$ on the same gapped domain.
A purported nonzero equivariant section at $M$ therefore pulls back to
one at mass one on the intersection of its cutoff with the band cutoff.
Equivalently, the mass-one obstructing fields of Section~\ref{sec:necessity} at that smaller cutoff keep their nontrivial stabiliser characters for every $M\in K$: for an odd long-root index the field of Proposition~\ref{prop:necessity}(ii), on which the central element $-1$ of $I_i$ acts by $-1$; for a nonvanishing cubic the magnetic field of the paragraph ``General compact connected groups'' of Section~\ref{sec:necessity}, on which a constant circle acts on the relative line with the nonzero weight $\pm\sum_qm_qq^3$. The obstruction
uses no regularity of a current attached to the purported section.
\end{proof}

\paragraph{The fixed directional prescription.}
The same corollary also allows the current \eqref{eq:direct} to be built
with the chosen mass in every strip. We give the changes to its proof
to distinguish this prescription from \eqref{supp:eq-physical-mass-strip}.
On the outer reconstruction domain shrink the faithful cutoff so that
$\vartheta=a^2\max_{i,j}\|dR(F_{ij})\|<g/100$ on every block, where $a$ is
the original mesh size. Section~\ref{sec:reconstructed} gives this
bound uniformly from the faithful plaquettes. Shift the full Hermitian
operator on every directional comparison by $(1-m)\gamma_5$, including
the spectator slots. In the fine-to-copied and active rotation pieces
Lemma~\ref{lem:split} gives a mass-one lower bound at least
$\sqrt{1-30\vartheta}-4\vartheta$. Subtracting $|1-m|$ leaves at least $g-34\vartheta>g/2$.
The contracting spectator Wilson block is $2-m+vW_\perp$, $0\le v\le1$.
Its Hermitian part is at least $2-m\ge g$, and its endpoint occupied
projector is $P_+$. Consequently all strip endpoint identities hold at
mass $m$.

The added term is on-site, colour scalar and independent of the link and
strip variables. The polynomial and marked-link estimates in
Appendix~\ref{app:locality} and Section~\ref{abel:local} thus apply
with the uniform strip gap $g/2$ and a common upper norm bound. In the
short-patch radial Taylor family the perturbed kernel differs from its
flat model by $O((k+1)h^2)$ at total polynomial order $k$ and mesh $h$.
Choose the short-patch radius so this bound is below $g/2$ (decreasing
it by a fixed factor if needed). The flat model has gap at least $g$.
The transverse reflection through a marked hop changes the sign of the
added $\gamma_5$ term. Hence the free one-mark cancellation persists
also when the linear charge trace is nonzero. Each of the next three
coefficients vanishes by the same colour differences $\Delta_2,\Delta_3,\Delta_4$.
Four radial logarithms give $h^8$ before the $O(h^{-4})$ sum over sites,
uniformly on $\bar K$. The site-moment estimate has the same count and the
same reflection through the insertion site. These estimates prove
convergence, locality and the physical Ward identity for the shifted
directional series.

For clarity, compare its terminal loop directly between masses.
On the fine transcript of a fixed smooth physical history (the fine
edge transports in inherited site frames), apply the physical mass-strip
identity to that loop. The curvature integrand at its fine end has one
link variation in the time direction and one mass variation
$\partial_m H_m=-\gamma_5$ with no colour insertion. The time variation
is a sum of hop insertions with bounded Lie generators, including the
endpoint frame velocities: differentiating a sampled transport gives the
integral of the connection variation along the edge and the two endpoint
terms; the inherited paths have bounded total length as in
Section~\ref{sec:unwind}. The same free transverse reflection reverses
$H_m$, its mass derivative and the chosen hop derivative. Thus the full
trace of three odd polynomial factors vanishes at zero background for
each mark. Orders one to three vanish by $\Delta_2,\Delta_3,\Delta_4$, as above. On
this fixed history summing the remaining four radial gains over all
marks gives $O_\gamma(h^4)$, uniformly for $m\in \bar K$. The integrated mass
correction to the terminal Wilson phase therefore tends to zero. The
mass-one terminal twist tends to one by Theorem~\ref{thm:main}'s
integrability proof in Section~\ref{abel:torus}, so the fine twist at
$M$ does too. The finite telescope \eqref{eq:telescope} gives the exact
physical Wilson equation for the shifted series. All auxiliary
entry meshes here may depend on the fixed history. The physical
cutoff, gap, locality exponent and derivative prefactors depend on $K$
through its distance from $0,2$ and are uniform in $M\in K$. At either
endpoint a free periodic mode is gapless, at zero momentum for $m=0$
and at a corner with exactly one $\pi$ for $m=2$ on an even period.

\IfFileExists{JHEP.bst}{\bibliographystyle{JHEP}}{\bibliographystyle{unsrt}}
\bibliography{references}
\end{document}